\documentclass[%
reprint,
amsmath,
amssymb,
aps,
prc,
floatfix,
]{revtex4-2}
\usepackage{graphicx}
\usepackage{epstopdf}
\usepackage{dcolumn}
\usepackage{bm}
\usepackage[colorlinks=true, urlcolor=blue, linkcolor=blue,citecolor=blue]{hyperref}
\usepackage[mathlines]{lineno}
\usepackage{longtable}
\usepackage{amsmath}
\usepackage{natbib}
\usepackage{float}
\usepackage{booktabs}
\usepackage{etoolbox}
\usepackage{blindtext}
\usepackage{gensymb}
\usepackage{placeins}
\usepackage{xcolor}
\usepackage[T1]{fontenc}
\makeatletter
\newif\ifLT@nocaption
\preto\longtable{\LT@nocaptiontrue}
\appto\endlongtable{%
\ifLT@nocaption
\addtocounter{table}{\m@ne}%
\fi}
\preto\LT@caption{%
\noalign{\global\LT@nocaptionfalse}}
\makeatother
\DeclareUnicodeCharacter{212B}{\AA}
\newcommand{\rev}[1]{#1}
\begin{document}
\preprint{APS/123-QED}

\title{A Geometric Model for Complete Fusion Probability and Its Application to the Synthesis of Superheavy Nuclei with Z=119 and 120}

\author{R. Zargini}
\email{reza.zargini@pnu.ac.ir,reza.zargini@gmail.com}
\affiliation{%
 Department of Physics, Payame Noor University (PNU), P.O. Box 19395-4697, Tehran, Iran}%
\author{S. A. Seyyedi}%
\email{a.seyyedi@pnu.ac.ir
}
\affiliation{%
Department of Physics, Payame Noor University (PNU), P.O. Box 19395-4697, Tehran, Iran}%




\date{\today}
\begin{abstract}
A geometric analysis of the interaction potential as a function of internuclear distance is performed, and a new analytical model for calculating the complete fusion probability $P_{CN}$ in heavy-ion collisions is developed. \rev{A geometrical quantity, termed the fusion rectangle and defined as \(S_{rB}=B_{qf}\Delta r\), is introduced to characterize the depth and radial extent of the entrance-channel potential pocket. Motivated by the established relevance of the potential-pocket characteristics to the competition between complete fusion and quasifission, \(S_{rB}\) is employed as a phenomenological geometrical descriptor in a new analytical parametrization of the complete fusion probability \(P_{CN}\).} \rev{Separate parameter sets for cold- and hot-fusion reactions are calibrated to complete-fusion probabilities extracted from measured evaporation-residue cross sections using
calculated capture cross sections and survival probabilities.} The calculated evaporation-residue cross sections are in satisfactory agreement with available experimental data. \rev{The model is further applied to predict evaporation-residue cross sections for the synthesis of elements $Z=119$ and $120$. For $Z=119$, the predicted $3n$ cross sections peak at $69.03$, $60.60$, and $81.62$~fb for $^{50}$Ti+$^{247}$Bk, $^{50}$Ti+$^{249}$Bk, and $^{54}$Cr+$^{243}$Am at $E_{\mathrm{c.m.}}=224.4$, $222.2$, and $238.3$~MeV, respectively.
For $^{50}$Ti+$^{249}$Cf and $^{50}$Ti+$^{251}$Cf ($Z=120$), the corresponding peaks are $158.39$ and $188.27$~fb at $227.3$ and $224.7$~MeV, respectively. These predictions use the hot-fusion parameter set without further adjustment.}
\end{abstract}
\maketitle

\section{INTRODUCTION}

Heavy-ion fusion reactions provide an important route to the synthesis of superheavy nuclei (SHN). The predicted island of stability in the superheavy region and the effort to extend the nuclear chart have motivated extensive research on SHN synthesis \cite{RN532,RN455,RN456,RN457,RN569,RN579,RN603,RN178,RN605,RN338,RN343,RN344,RN354,RN364,RN365,RN382,RN383,RN384,RN389,RN450,RN458,RN459,RN461,RN464,RN467,RN471,RN491,RN567,RN568,RN521,RN528,RN541,RN562,RN563,RN564,RN587,RN590,RN591,RN592,RN593,RN594,RN601,RN355}. SHN synthesis is performed using heavy-ion accelerators. The most prominent facilities include JINR in Dubna, Russia; Lawrence Berkeley National Laboratory (LBNL) in Berkeley, California; GSI in Darmstadt, Germany; and RIKEN in Saitama, Japan. Because accelerator experiments, including beam and target
preparation, are costly and time-consuming, theoretical studies are important for guiding experimental searches. Pb- and Bi-based cold-fusion reactions played an important role in the synthesis of superheavy elements up to \(Z=113\), whereas elements \(Z=112-118\) were also produced in hot-fusion reactions using \(^{48}\mathrm{Ca}\) projectiles and actinide targets \cite{RN195,RN573,RN580,RN191,RN207,RN576,RN598,RN599,RN600,RN577,RN582,RN578,RN581,RN604,RN186,RN472,RN473,RN474,RN475,RN476,RN477,RN478,RN479,RN480,RN481,RN482,RN483,RN484,RN485,RN486,RN487,RN561,RN565,RN566,RN595}. In low-energy heavy-ion collisions, three stages are identified: capture, in which the projectile and target overcome the total potential barrier; formation of an excited compound nucleus (CN); and de-excitation, in which the CN evaporates one or more neutrons before other decay modes become dominant.
The evaporation-residue cross section is calculated as
$\sigma_{\mathrm{ER}}=\sigma_{\mathrm{cap}}P_{\mathrm{CN}}W_{\mathrm{sur}}$, where $\sigma_{ER}$ is the evaporation-residue cross section, $\sigma_{cap}$ is the capture cross section, $P_{CN}$ is the complete fusion probability, and $W_{sur}$ is the survival probability. $\sigma_{cap}$ is calculated using different models, including the Wong model \cite{RN494}, Empirical Coupled Channels \cite{RN605}, and the Empirical Barrier Distribution model \cite{RN602}. $W_{sur}$ is obtained via statistical models \cite{RN465}. Several models for $P_{CN}$ have been developed by different groups \cite{RN456,RN569,RN579,RN587,RN588,RN528,RN354,RN585,RN560,RN583,RN383,RN605,RN464,RN564,RN606,RN607}.
Despite significant progress in modeling the capture and survival stages, the complete fusion probability $P_{CN}$ remains one of the largest sources of uncertainty in predicting evaporation-residue cross sections for superheavy nuclei \cite{RN274,RN602}.
\rev{Phenomenological parametrizations provide an established approach to estimating the complete-fusion probability without explicitly following the time evolution of all collective degrees of freedom. Wang et al.~\cite{RN383} used the entrance-channel pocket depth, \(B_{qf}\), in an empirical expression for \(P_{CN}\). Zhu et al.~\cite{RN564} introduced the radial pocket extent, \(\Delta r=r_B-r_m\), together with mass-asymmetry, excitation-energy, and empirical orientation dependences. Lv et al.~\cite{RN354} subsequently proposed a logistic parametrization involving \(B_{qf}\), mass asymmetry, and excitation energy, and applied a common parameter set to both cold- and hot-fusion reactions. These approaches describe compound-nucleus formation at an effective level, without explicitly calculating the full dynamical evolution from capture to fusion or reseparation.
The present work follows this phenomenological approach and investigates the combined geometrical descriptor \(S_{rB}=B_{qf}\Delta r\). The present parametrization uses the product of the pocket
depth and radial extent as its geometrical variable. The motivation is to retain information about both characteristics within a single descriptor of the static entrance-channel potential. The proposed expression is an empirical parametrization; \(S_{rB}\) is not interpreted as a dynamical trajectory or as a microscopic calculation of the fusion--quasifission competition.
The applicability of the parametrization is examined using evaporation-residue excitation functions for both
cold- and hot-fusion reactions. The same functional form is retained for both reaction classes, while separate parameter sets are calibrated to the corresponding
extracted complete-fusion probabilities. The reaction systems used for calibration are distinguished from
additional systems evaluated with the parameter set of the corresponding reaction class, without further
adjustment. The hot-fusion parameter set is then used to predict evaporation-residue excitation functions
for selected reactions leading to elements with $Z=119$ and $Z=120$.}  

\section{\label{Section2} MODEL AND THEORY}

\subsection{Total Interaction Potential}

The total interaction potential, averaged over the initial orientations of the projectile and target nuclei, is given by
\begin{eqnarray}
\overline{V}_{\rm Total}(r)&=&\frac{\displaystyle\int_{0}^{\pi/2}\!\!\int_{0}^{\pi/2}V_{\rm Total}(r,\theta_1,\theta_2)
\prod_{i=1}^{2}\left[\sin(\theta_i)\,d\theta_i\right]
}{\displaystyle\int_{0}^{\pi/2}\!\!\int_{0}^{\pi/2}\prod_{i=1}^{2}\left[\sin(\theta_i)\,d\theta_i\right]},\nonumber\\
\quad i=1,2,\label{eq:1}	
\end{eqnarray}
where $i=1$ and $2$ denote the projectile and target nuclei, 
respectively, and $\theta_i$ is the angle between the symmetry 
axis of nucleus $i$ and the collision axis.
\begin{eqnarray}
V_{\rm Total}(r,\theta_i)&=&V_C(r,\theta_i)+V_N(r,\theta_i)+V_l(r),\nonumber\\\qquad i=1,2,\label{eq:2}
\end{eqnarray}
where $V_C\left(r,\theta_i\right)$ is the Coulomb potential, $V_N\left(r,\theta_i\right)$ is the nuclear potential, and $V_l$ is the rotational potential. The Coulomb potential, accounting for multipole deformations, is written as \cite{RN494}:
\begin{eqnarray}
V_C\left(r,\theta_i\right) &=& \frac{Z_1Z_2e^2}{r} + \left(\frac{9}{20\pi}\right)^{1/2}\left(\frac{Z_1Z_2e^2}{r^3}\right)\nonumber\\
&&\times\sum_{i=1}^{2}R_i^2\beta_{2i}P_2\left(\cos\theta_i\right)+ \left(\frac{3}{7\pi}\right)\left(\frac{Z_1Z_2e^2}{r^3}\right)\nonumber\\
&&\times\sum_{i=1}^{2}R_i^2\left[\beta_{2i}P_2\left(\cos\theta_i\right)\right]^2.\label{eq:3}
\end{eqnarray}
In Eq.~(\ref{eq:3}), $Z_1Z_2$ is the Coulomb factor of the projectile and target, $r$ is the distance between the centers of the two nuclei, $R_i$ is the radius of nucleus $i$, $\beta_{2i}$ is its quadrupole deformation parameter, and $\theta_i$ is the angle between the symmetry axis of each nucleus and the collision axis.
The proximity potential is employed to calculate the nuclear potential \cite{RN499}:
\begin{eqnarray}
V_N\left(r,\theta_i\right)=4\pi\gamma bR\phi(\frac{z}{b}).\label{eq:4}
\end{eqnarray}
In Eq.~(\ref{eq:4}), $b\approx0.99\ fm$, $R=\frac{C_1{.C}_2}{C_1+C_2}$, and $C_i={R_i\left(1-\left(\frac{b}{R_i}\right)^2\right)}_{i=1,2}$ are the Süssmann central radii of the projectile and target, respectively. $\phi(\frac{z}{b})$ is the universal function, where $\xi=\frac{z}{b}=\frac{r-C_1-C_2}{b}$ and $z$ is the minimum distance between the projectile and target during the collision. The surface energy coefficient $\gamma$ is obtained from \cite{RN491}:
\begin{eqnarray}
\gamma=\gamma_0[1-\kappa_s\frac{\left(N-Z\right)^2}{A^2}].\label{eq:5}
\end{eqnarray}
In Eq.~(\ref{eq:5}), $\gamma_0$ and $\kappa_s$ are the surface energy coefficient and surface asymmetry coefficient, respectively. $N$, $Z$, and $A$ are the neutron number, proton number, and mass number of the compound nucleus, respectively.
The radii of the projectile and target in Eqs.~(\ref{eq:2}) and (\ref{eq:3}), accounting for nuclear deformations, are calculated from the following relation \cite{RN494}:
\begin{eqnarray}
R_i\left(\theta_i\right)=R_{0i}\left[1+\beta_{2i}\sqrt{\frac{5}{4\pi}}P_2\left(\cos\theta_i\right)\right],\quad i=1,2,\label{eq:6}
\end{eqnarray}
The orientation-averaged radii of the projectile and target are given by
\begin{eqnarray}
\bar{R}_i=\left[\int_{0}^{\pi/2}R_i\left(\theta_i\right)\sin(\theta_i)\,d\theta_i\right],\quad i=1,2,\label{eq:7}
\end{eqnarray}
where $R_{0i}=\left(1.28{A_i}^\frac{1}{3}-0.76+0.8{A_i}^{-\frac{1}{3}}\right),\quad i=1,2$.
\rev{The angular averaging employed here accounts for the dependence of the static entrance-channel potential on the initial orientations of the colliding nuclei. It does not describe the dynamical reorientation or alignment that may occur during the collision. Such effects require an explicit treatment of the time evolution of the nuclear degrees of freedom and are beyond the scope of the present phenomenological model \cite{RN609,RN610}.}
The rotational potential is given by \cite{RN601}:
\begin{eqnarray}
V_l=\frac{\hbar^2l(l+1)}{2I_{NS}},\label{eq:8}
\end{eqnarray}
In Eq.~(\ref{eq:8}), the moment of inertia is defined as $I_{NS}=\ \mu r^2$. \rev{In the present calculations, \(l=10\) is adopted as a representative low partial wave so that the centrifugal contribution to the entrance-channel potential is retained. For reactions leading to superheavy nuclei, the angular momenta contributing appreciably to the evaporation-residue cross section are restricted to relatively low values, and the dependence of the nucleus-nucleus potential on angular momentum has been shown to be weak in the low-\(l\) region owing to the large moment of inertia of the massive system \cite{RN455,RN456}. At larger angular momenta, however, the centrifugal contribution progressively reduces the depth of the entrance-channel potential pocket, which approaches zero near the limiting angular momentum \cite{RN601}. Thus, \(l=10\) is used here as a representative low-angular-momentum value rather than as a fitted parameter or a unique dominant partial wave.}

\subsection{Capture cross section}

The capture cross section is calculated using the empirical barrier distribution model \cite{RN602}:  
\begin{eqnarray}
\sigma_{cap} &=& \sqrt{\frac{\pi}{2}}\frac{\left(R_1+R_2\right)^2\upsilon}{E_{cm}}\nonumber\\
&&\times\left\{\sqrt{\pi}\,X\left[1+\text{erf}\left(X\right)\right]+\exp\left(-X^2\right)\right\},\label{eq:9}
\end{eqnarray}
where 
\begin{eqnarray}
X=\frac{E_{cm}-B_0}{\upsilon\sqrt2}.\label{eq:10}
\end{eqnarray}
In Eq. ~(\ref{eq:10}), $B_0$ and $\upsilon$ are defined as:
\begin{eqnarray}
B_0=0.853\ 315\tau+0.001169\tau^2-0.000001544\tau^3\,\label{eq:11}
\end{eqnarray}
\begin{eqnarray}
\upsilon=DB_0\sqrt{\delta_1^2+\delta_2^2+\delta_0^2},\label{eq:12}
\end{eqnarray}
In Eqs. ~(\ref{eq:11}) and (\ref{eq:12}), the values of $\tau$ and  $\delta_i^2$  ($i=1,2$) are calculated as:
\begin{eqnarray}
\tau=\frac{Z_1Z_2}{A_1^{1/3}A_2^{1/3}},\label{eq:13}
\end{eqnarray}
\begin{eqnarray}
\delta_i^2=\frac{R_i^2\beta_{2i}^2}{4\pi}.\label{eq:14}
\end{eqnarray}
In Eq.~(\ref{eq:12}), $D=0.0421\ \text{fm}^{-1}$ and $\delta_0=0.531\ \text{fm}$.
 
\subsection{The evaporation-residue cross section}

The evaporation-residue cross section is calculated as:
\begin{eqnarray}
\sigma_{ER}^{xn}=\sigma_{cap}P_{CN}(E_{cm},l)W_{sur}^{xn}(E^\ast,l),\label{eq:15}
\end{eqnarray}
\rev{Here, \(P_{CN}\) denotes the conditional probability that a captured system forms an equilibrated compound nucleus. It therefore represents the reduction of the compound-nucleus formation yield by competing processes, including quasifission. In the present approach, this competition is represented through a phenomenological parametrization of \(P_{CN}\), rather than through an explicit calculation of the time-dependent fusion and quasifission rates. The geometrical dependence of the parametrization is specified in Sec.~\ref{Section2}D.
}
In Eq.~(\ref{eq:15}), $W_{sur}^{xn}(E^\ast,l)$ is the survival probability, obtained as \cite{RN465}: 
\begin{eqnarray}
W_\mathrm{sur}^{xn}(E_{CN}^\ast,l)=P_{xn}(E_{CN}^\ast)\prod_{i=1}^{i_{max}=x}{(\frac{\mathrm{\Gamma}_n}{\mathrm{\Gamma}_n+\mathrm{\Gamma}_f})}_{i,E_{CN}^\ast}.\nonumber\\\label{eq:16}
\end{eqnarray}
In Eq.~(\ref{eq:16}), $\mathrm{\Gamma}_n$ is the partial neutron emission width and $\mathrm{\Gamma}_f$ is the partial fission width. The ratio $\frac{\mathrm{\Gamma}_n}{\mathrm{\Gamma}_f}$ is given by \cite{RN456,RN465}:
\begin{eqnarray}
&&\frac{\mathrm{\Gamma}_n}{\mathrm{\Gamma}_f}=\frac{4A^\frac{2}{3}a_f\left(E_{CN}^*-B_n\right)}{K_0a_n[2a_f^{\frac{1}{2}}\left[\left(E_{CN}^\ast-B_f\right)\right]^\frac{1}{2}-1)]}\nonumber\\&&\times \mathrm{exp}\left[2a_n^{1/2}\left(E_{CN}^*-B_n\right)^\frac{1}{2}-2a_f^{1/2}\left(E_{CN}^*-B_f\right)^\frac{1}{2}\right].\nonumber\\\label{eq:17}
\end{eqnarray}
In Eq.~(\ref{eq:17}), $A$ is the mass number, $E_{CN}^\ast$ is the excitation energy, $B_n$ is the neutron separation energy of the compound nucleus, $B_f$ is the fission barrier, and $K_0=9.8$~MeV. The level density parameters are taken as $a_n=A/12$ and $a_f=1.1a_n$. The fission barrier is given by \cite{RN455}:
\begin{eqnarray}
B_f\left(E_{CN}^\ast\right)=B_f^{LD}+S\mathrm{exp}{\left(\frac{-E_{CN}^\ast}{E_D}\right)},\label{eq:18}
\end{eqnarray}
where $B_f^{LD}$ is the liquid-drop fission barrier (macroscopic) \cite{RN586} and S is the shell correction term \cite{RN500}.
\begin{eqnarray}
E_D=\frac{5.48A^\frac{1}{3}}{1+1.3A^{-\frac{1}{3}}}.\label{eq:19}
\end{eqnarray}
The neutron emission probability $P_{xn}(E_{CN}^\ast)$, representing the probability of emitting exactly x neutrons from the compound nucleus, is evaluated using the statistical formulas of Jackson \cite{RN503}.

\subsection{Fusion probability}

\subsubsection{Geometrical investigation of the total potential}
The probability of compound-nucleus formation is a key ingredient in calculations of superheavy-nucleus production. Its uncertainty motivates the present investigation of a phenomenological parametrization based on entrance-channel pocket geometry. Various models have been proposed to calculate the fusion probability \cite{RN274}.
In this section, a geometric parameter referred to as the fusion rectangle is introduced and investigated. The total potential as a function of the internuclear distance for the reaction ${^{48}}\mathrm{Ca}+{^{244}}\mathrm{Pu}$ is shown in Figure~\ref{fig:fig1}, \rev{where \(\Delta r=r_B-r_m\), with \(r_B\) denoting the position of the potential barrier and \(r_m\) the position of the minimum of the inner potential pocket, and \(B_{qf}=V_B-V_m\)}.
\rev{The solid circle marks the geometrical reference distance \(R_{\mathrm{touch}}=\langle R_1\rangle+\langle R_2\rangle\), defined using the orientation-averaged radii. This reference does not specify the onset of density overlap or neck formation. Similarly, \(r_m\) denotes the position of the minimum of the adopted static entrance-channel potential and is used to define the pocket geometry; it does not identify a configuration at which complete fusion occurs.	
During the actual collision, Pauli repulsion, dynamical shape polarization, shape rearrangement, neck formation, nucleon exchange, and energy dissipation can modify the interaction and the subsequent evolution of the captured system~\cite{RN611,RN612,RN613,RN614}. These effects are not explicitly calculated in the present model. In particular, the continuation of the two-nucleus potential into the overlap region is used here to construct an empirical descriptor and should not be interpreted as a microscopic potential along the full fusion path. The role of this descriptor is to provide a static entrance-channel variable for the phenomenological parametrization of \(P_{CN}\).}
\rev{For the reaction systems considered here, the entrance-channel potential pocket generally becomes shallower as the compound-nucleus charge increases and may eventually disappear. Within the present static description, this trend is interpreted only as an indication of less favorable entrance-channel trapping conditions for compound-nucleus formation.} The effects of mass asymmetry $\eta$, the quasifission barrier $B_{qf}$, the projectile and target radii, and the difference between the positions of the potential maximum and minimum on the fusion probability have been studied previously \cite{RN569,RN579,RN383,RN560,RN564,RN354}. \rev{In the present work, the depth and radial extent of the entrance-channel pocket are combined into a single geometrical quantity, \(S_{rB}\), in order to characterize the trapping conditions relevant to compound-nucleus formation.} As shown in Figure~\ref{fig:fig1}, the area of the fusion rectangle is given by:
\begin{figure}[htpb]
\includegraphics[width=\columnwidth]{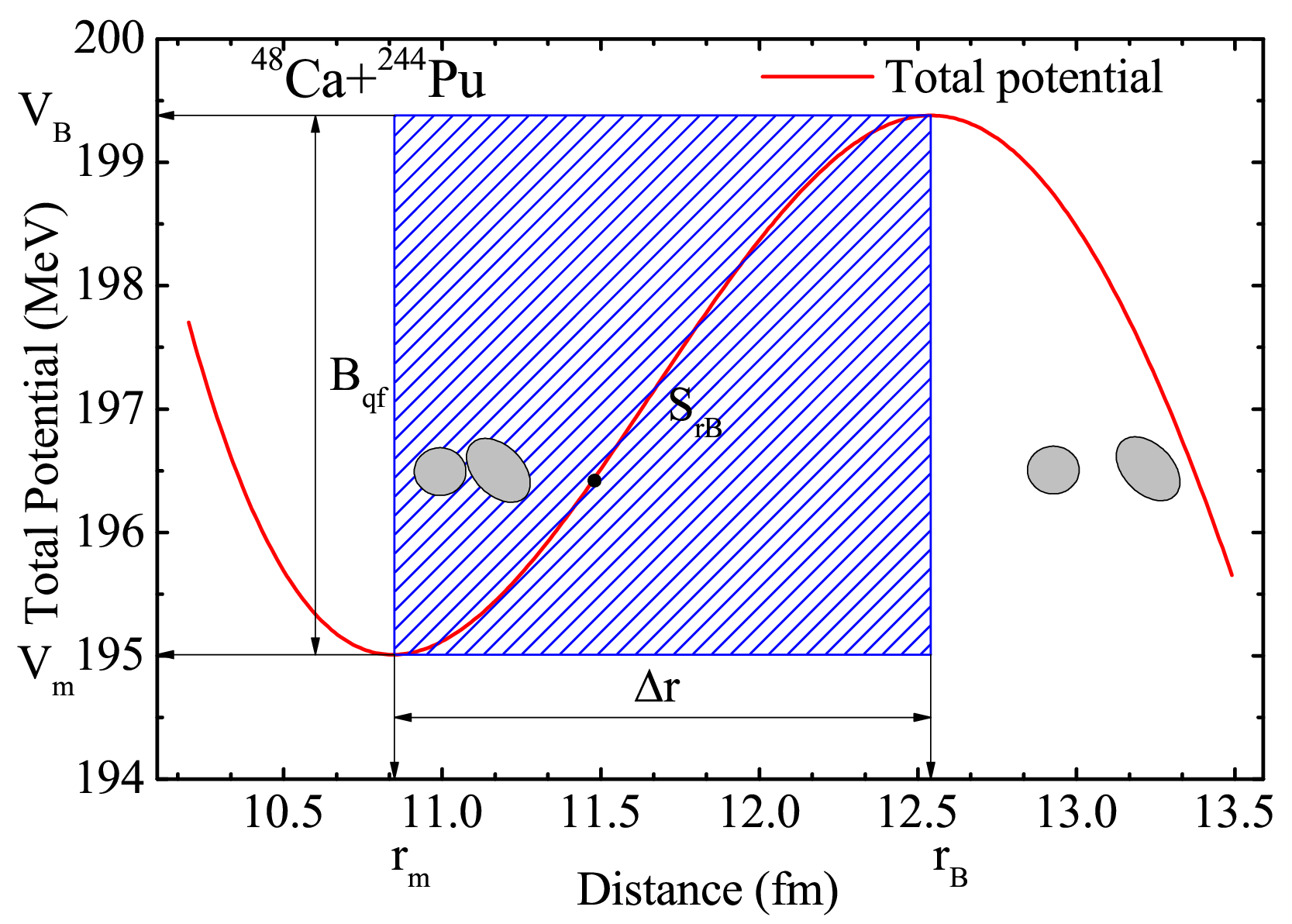}
\caption{\label{fig:fig1} \rev{Static entrance-channel potential for the \(^{48}\mathrm{Ca}+{}^{244}\mathrm{Pu}\) system, calculated with the adopted interaction model. The hatched rectangle defines \(S_{rB}=B_{qf}(r_B-r_m)\), where \(B_{qf}=V_B-V_m\). The solid circle marks the geometrical reference distance \(R_{\mathrm{touch}}=\langle R_1\rangle+\langle R_2\rangle\), not the onset of neck formation. The nuclear shapes are schematic and do not represent the dynamical evolution of the system.
}}
\end{figure}
\begin{eqnarray}
\rev{S_{rB}=\Delta r. B_{qf}\quad (\text{MeV}\cdot\text{fm}).}\label{eq:20}
\end{eqnarray} 
\rev{A larger \(B_{qf}\) corresponds to a deeper entrance-channel potential pocket. In dinuclear-system descriptions, \(B_{qf}\) enters the quasifission decay rate and therefore affects the lifetime of the captured dinuclear configuration \cite{RN608}. A larger $\Delta r$ corresponds to a wider entrance-channel
potential pocket. Previous studies have shown that the existence and depth of such pockets are important for capture and fusion \cite{RN587}, while the radial quantity \(\Delta r=r_B-r_m\) has been used phenomenologically as a measure of the potential-pocket size in fusion-probability systematics \cite{RN564}. These considerations motivate the use of \(S_{rB}=B_{qf}\Delta r\) as a combined descriptor of the pocket geometry. For a given pocket depth, this quantity distinguishes pockets with different radial extents; conversely, for a given radial extent, it distinguishes pockets with different depths. The product is introduced as an empirical choice, rather than as a quantity derived from a quasifission decay-rate expression. Its usefulness is assessed through the performance of the resulting \(P_{CN}\) parametrization across the reaction systems considered.}
Figure~\ref{fig:fig2} shows the variation of $S_{rB}$ for different collision orientations $\theta$ . It is observed that $S_{rB}$ is strongly dependent on the collision angle: the maximum value of $S_{rB}$ occurs for polar collisions ($\theta=0$) and the minimum for equatorial collisions ($\theta=\frac{\pi}{2}$).
\begin{figure}[htpb]
\includegraphics[width=\columnwidth]{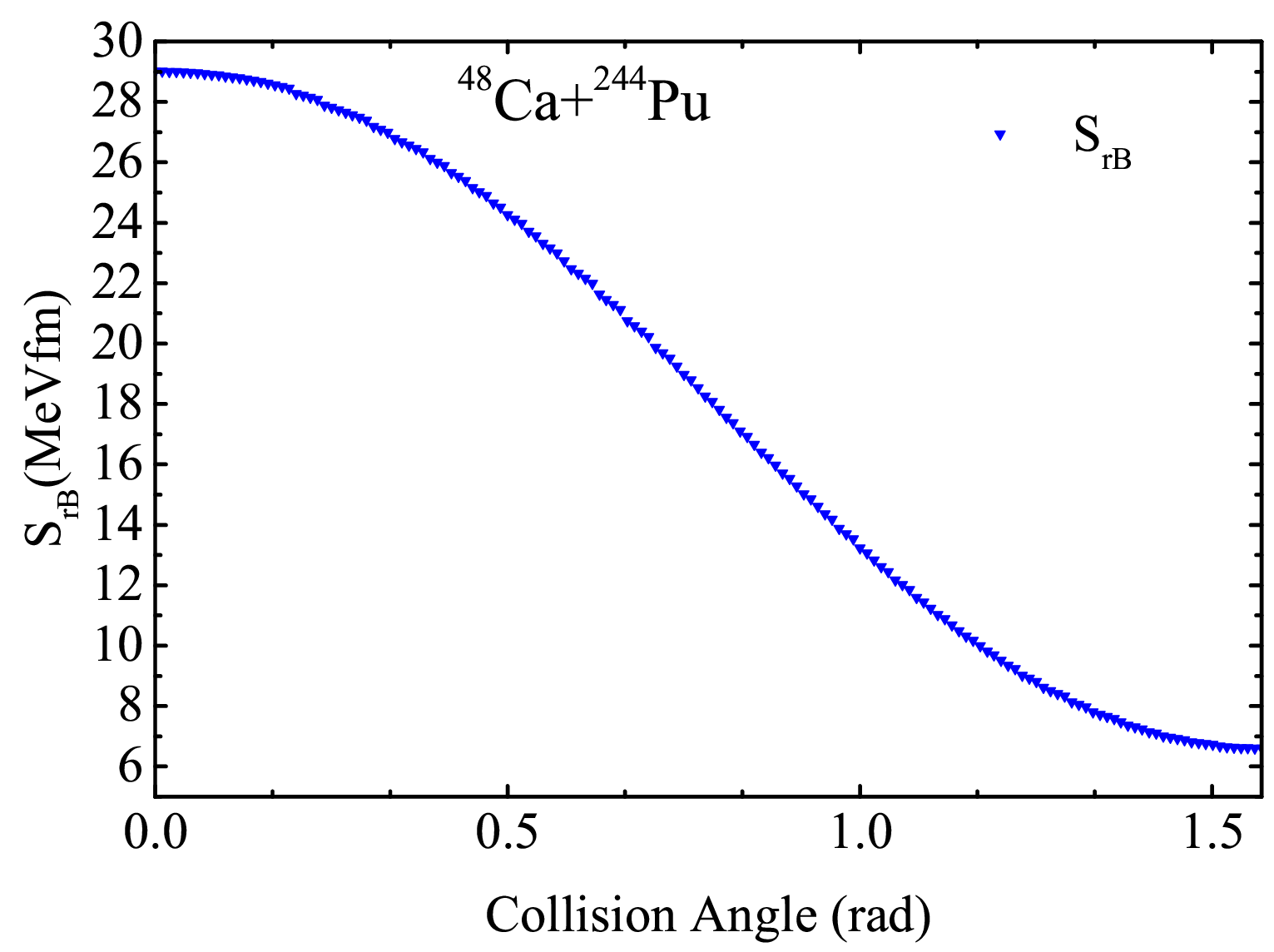}
\caption{\label{fig:fig2} \rev{Fusion rectangle \(S_{rB}\) as a function of the collision angle for the \(^{48}\mathrm{Ca}+^{244}\mathrm{Pu}\) system.}}
\end{figure}
The variation of $S_{rB}$ as a function of the atomic number of the compound nucleus $Z_{CN}$ for both cold and hot fusion reactions is shown in Figure~\ref{fig:fig3}. As $Z_{CN}$ increases, $S_{rB}$ decreases for both reaction types.Furthermore, previous studies have shown that both the maximum evaporation-residue cross section in the $1n$ channel and $P_{\mathrm{CN}}$ decrease exponentially with increasing $Z_{\mathrm{CN}}$. \cite{RN585}. It has also been established that $P_{CN}$ increases exponentially with increasing $\frac{1}{\eta}$ and $E_{CN}^\ast$ \cite{RN607,RN579,RN560}. \rev{In the present phenomenological parametrization,
$P_{\mathrm{CN}}$ is assumed to increase with increasing $S_{rB}$ at fixed mass asymmetry, compound-nucleus charge, and excitation energy, reflecting more favorable entrance-channel trapping conditions. The parametrization combines these dependences with $S_{rB}$ as a geometrical
descriptor incorporating both the depth and radial extent of the entrance-channel potential pocket. It also ensures that $P_{\mathrm{CN}}$ approaches zero as $S_{rB}\to0^{+}$.}
\begin{figure}[htpb]
\includegraphics[width=\columnwidth]{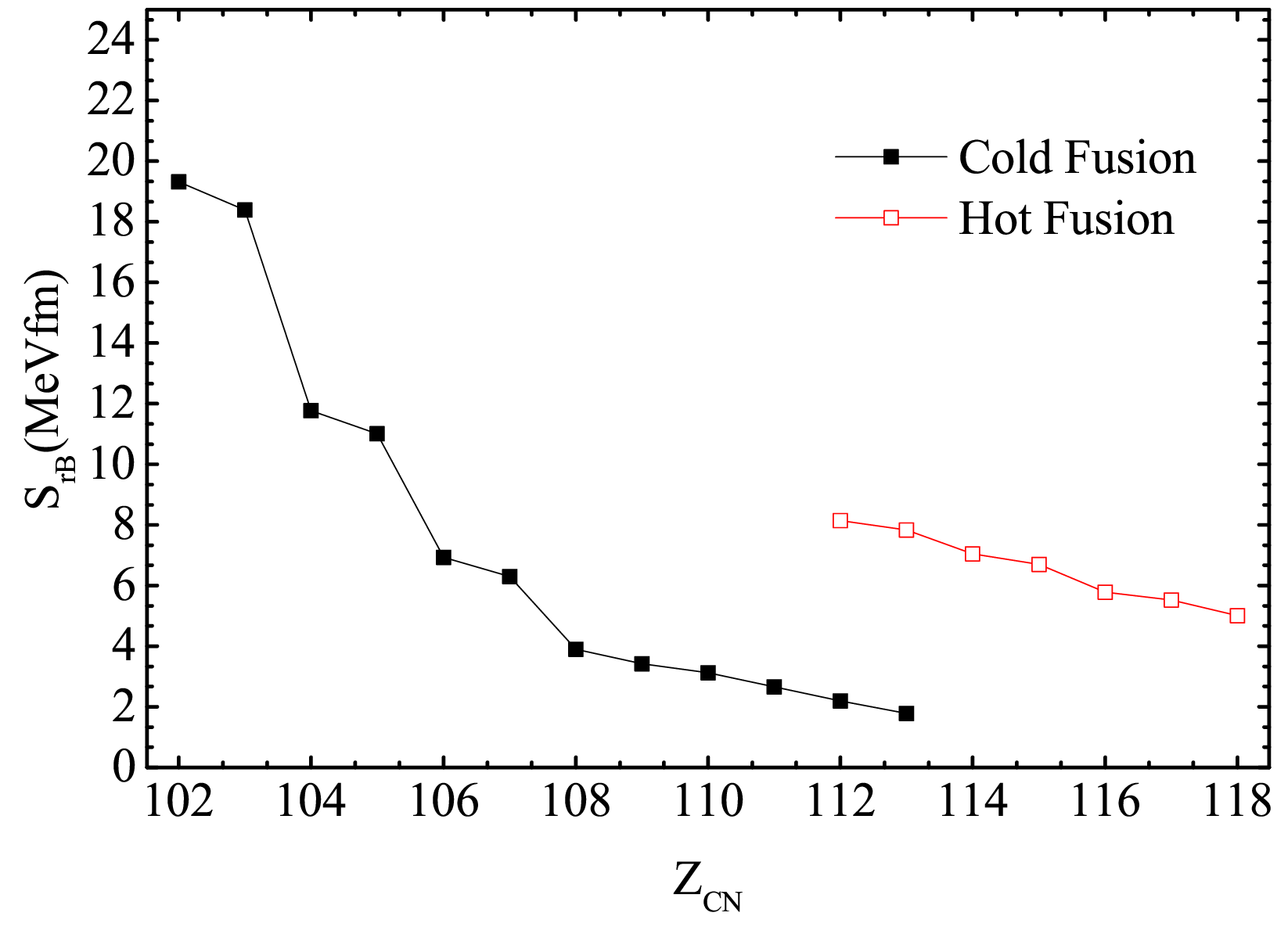}
\caption{\label{fig:fig3} The variation of fusion rectangle $S_{rB}$ against the atomic number of the compound nucleus $Z_{CN}$ for cold and hot fusion reactions.}
\end{figure}
\begin{eqnarray}
\rev{P_{CN}=\frac{1}{1+\exp\left[C_0\exp\left(\frac{C_1}{S_{rB}}\right)\eta Z_{CN}-C_2S_{rB}-C_3E_{CN}^{*}\right]}},\nonumber\\\label{eq:21}
\end{eqnarray}
\rev{Here, $\eta=(A_2-A_1)/(A_2+A_1)$ is the mass
asymmetry and $E_{\mathrm{CN}}^*$ is the compound-nucleus excitation energy. Separate parameter sets are adopted for cold- and hot-fusion reactions using the same functional form. For cold fusion, the fitted coefficients are $C_0=0.07677404$, $C_1=3.14718235$~MeV\,fm, and $C_2=0.20651163$~(MeV\,fm)$^{-1}$. For hot fusion, fixing $C_1=0.01$~MeV\,fm to retain the vanishing-pocket limit yields $C_0=0.21007592$ and $C_2=0$. In both cases, $C_3=0.05$~MeV$^{-1}$ is fixed. These parameter sets are used without further adjustment for the additional reactions considered in each class.}

\section{\label{Section3} RESULTS AND DISCUSSION}
\subsection{\label{Section3-1}Comparison with Experimental Data: Calibration and Additional Test Reactions}

\begin{figure}[!htb]
	\includegraphics[width=0.90\columnwidth]{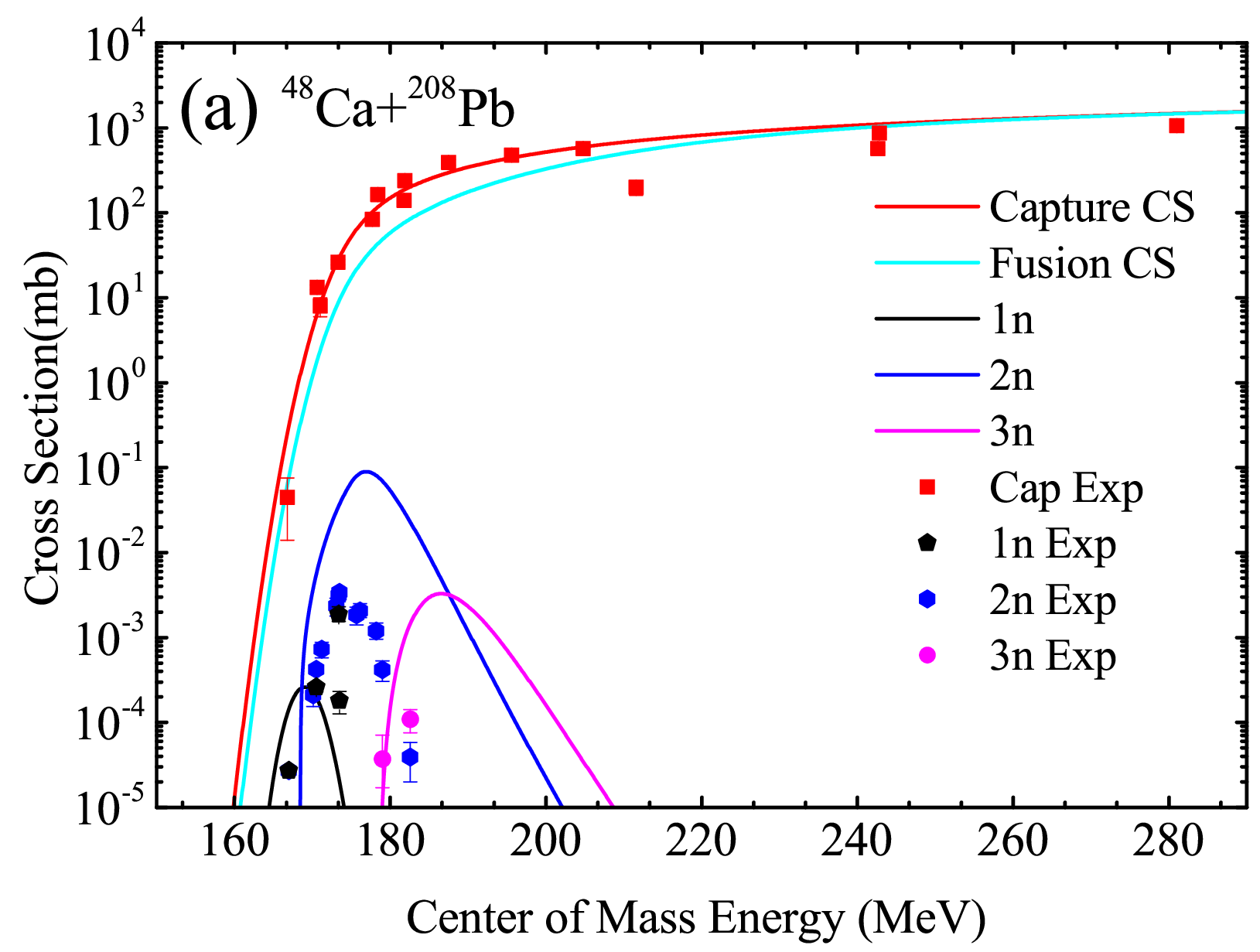}
	\includegraphics[width=0.90\columnwidth]{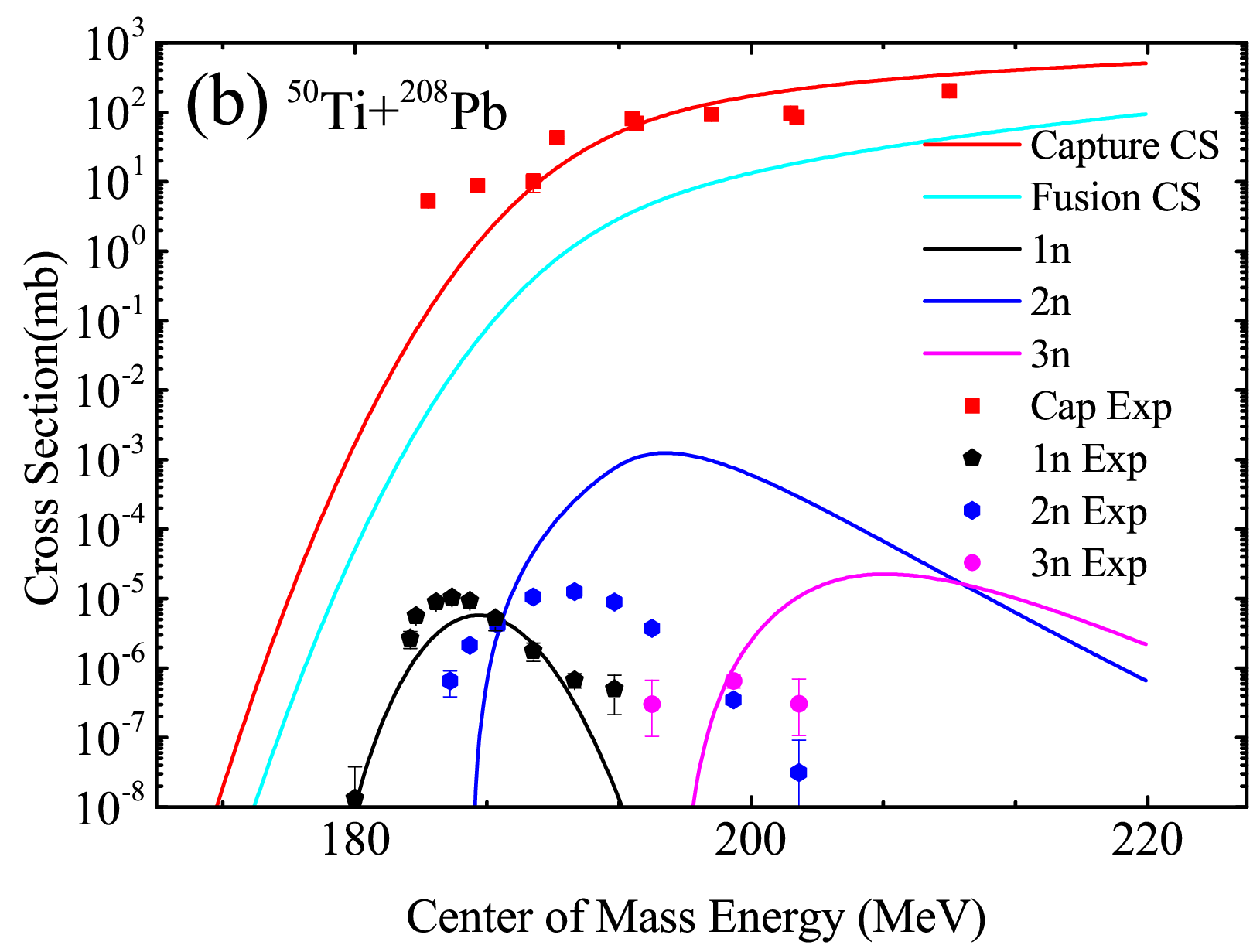}
	\includegraphics[width=0.90\columnwidth]{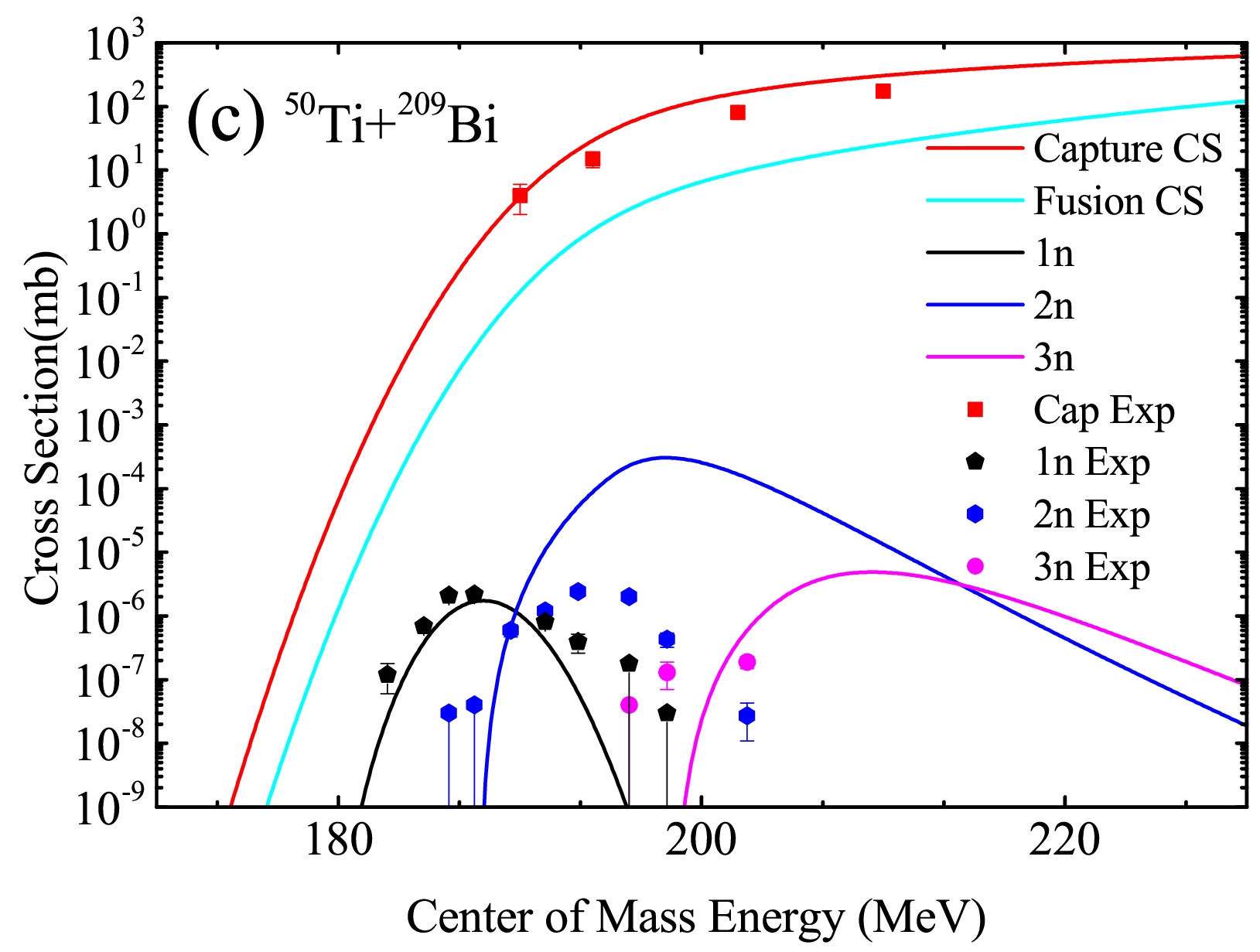}
	\caption{\label{fig:fig4} The capture, fusion, and evaporation-residue cross sections (ERCS) as a function of center-of-mass energy along with experimental data for the reactions (a) ${^{48}}\mathrm{Ca}+{^{208}}\mathrm{Pb}$, (b) ${^{50}}\mathrm{Ti}+{^{208}}\mathrm{Pb}$, (c) ${^{50}}\mathrm{Ti}+{^{209}}\mathrm{Bi}$.}
\end{figure}

\begin{figure*}[!t]
	\centering
	\includegraphics[width=0.31\textwidth]{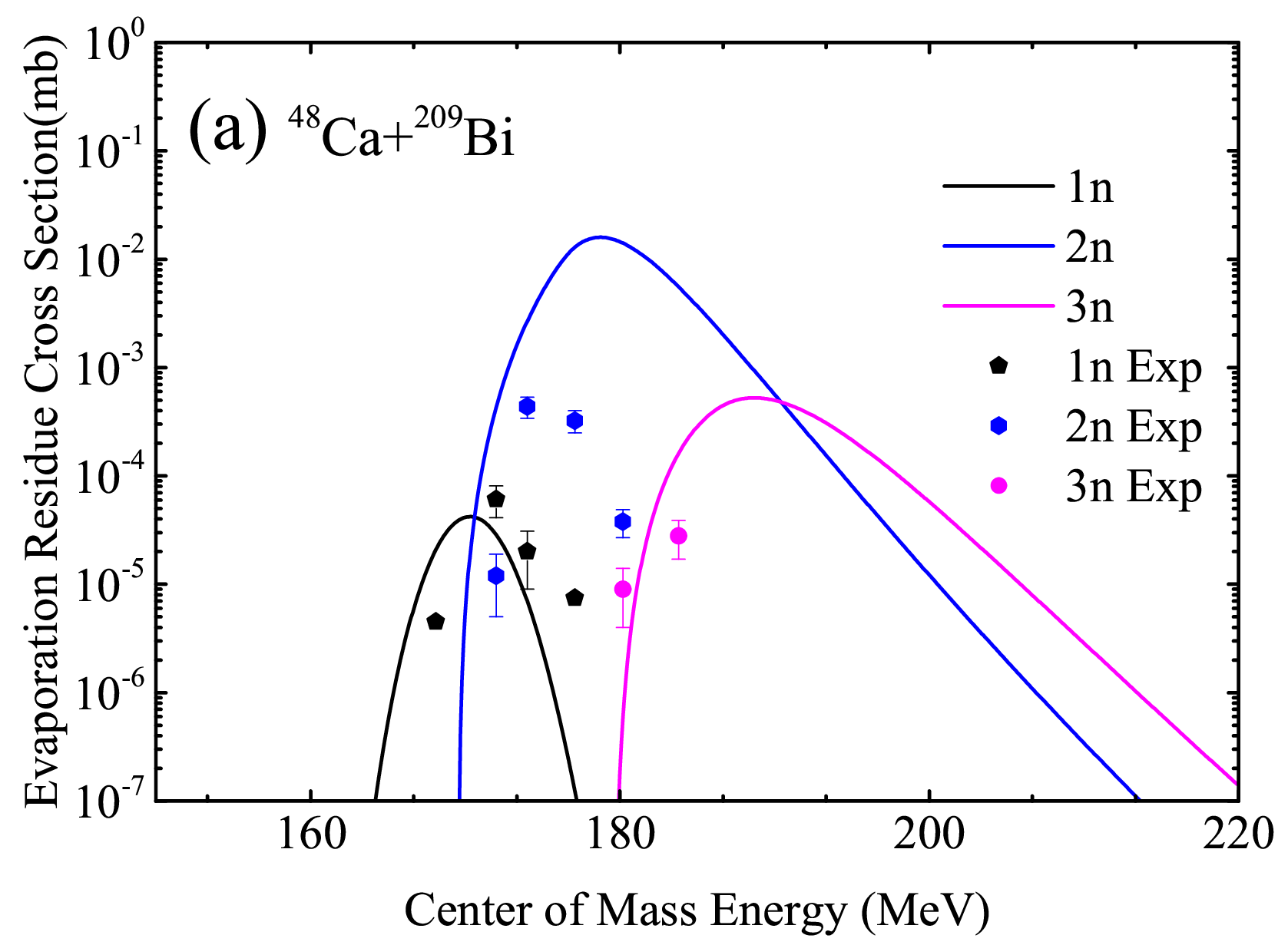}\hfill
	\includegraphics[width=0.31\textwidth]{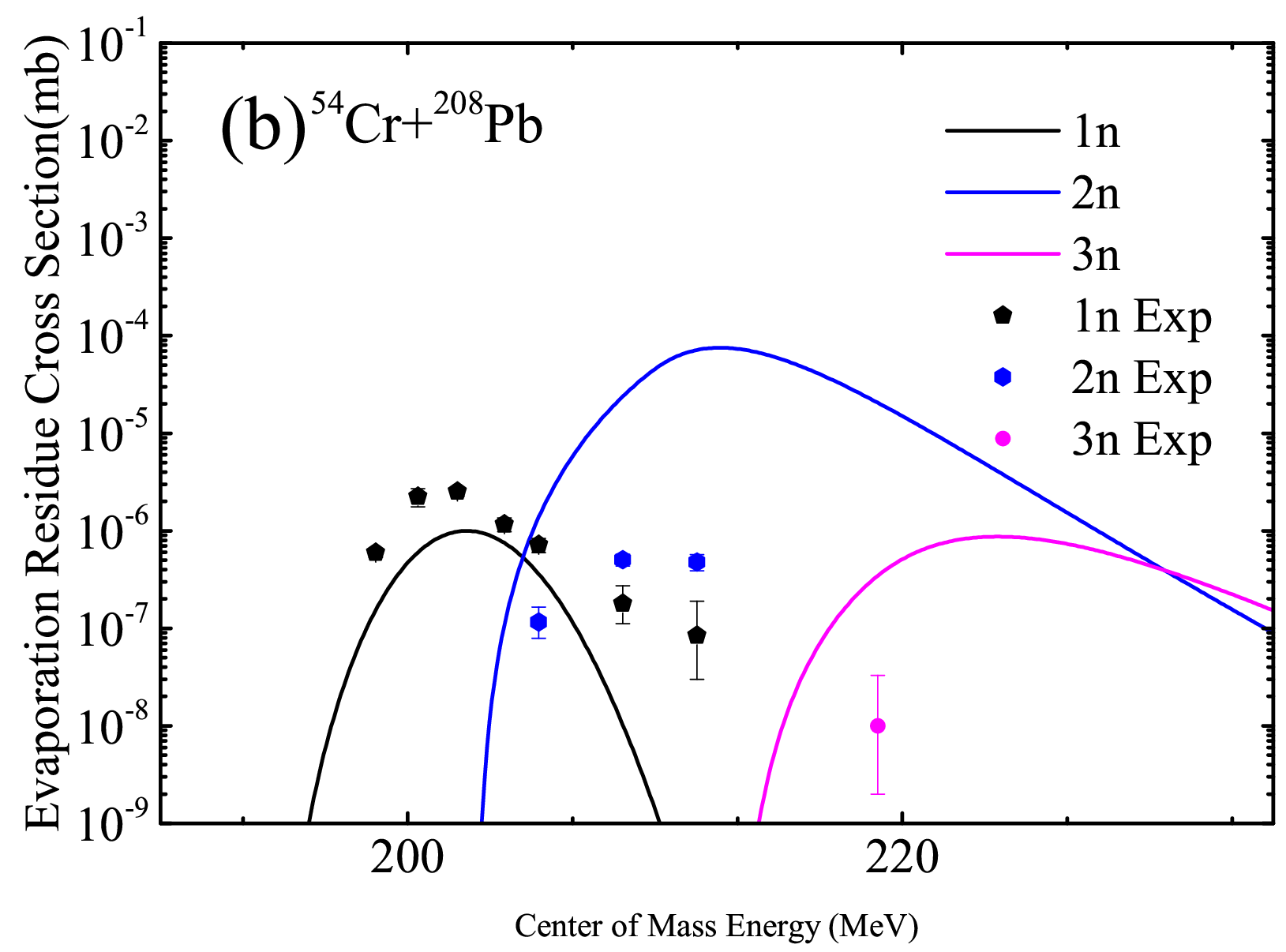}\hfill
	\includegraphics[width=0.31\textwidth]{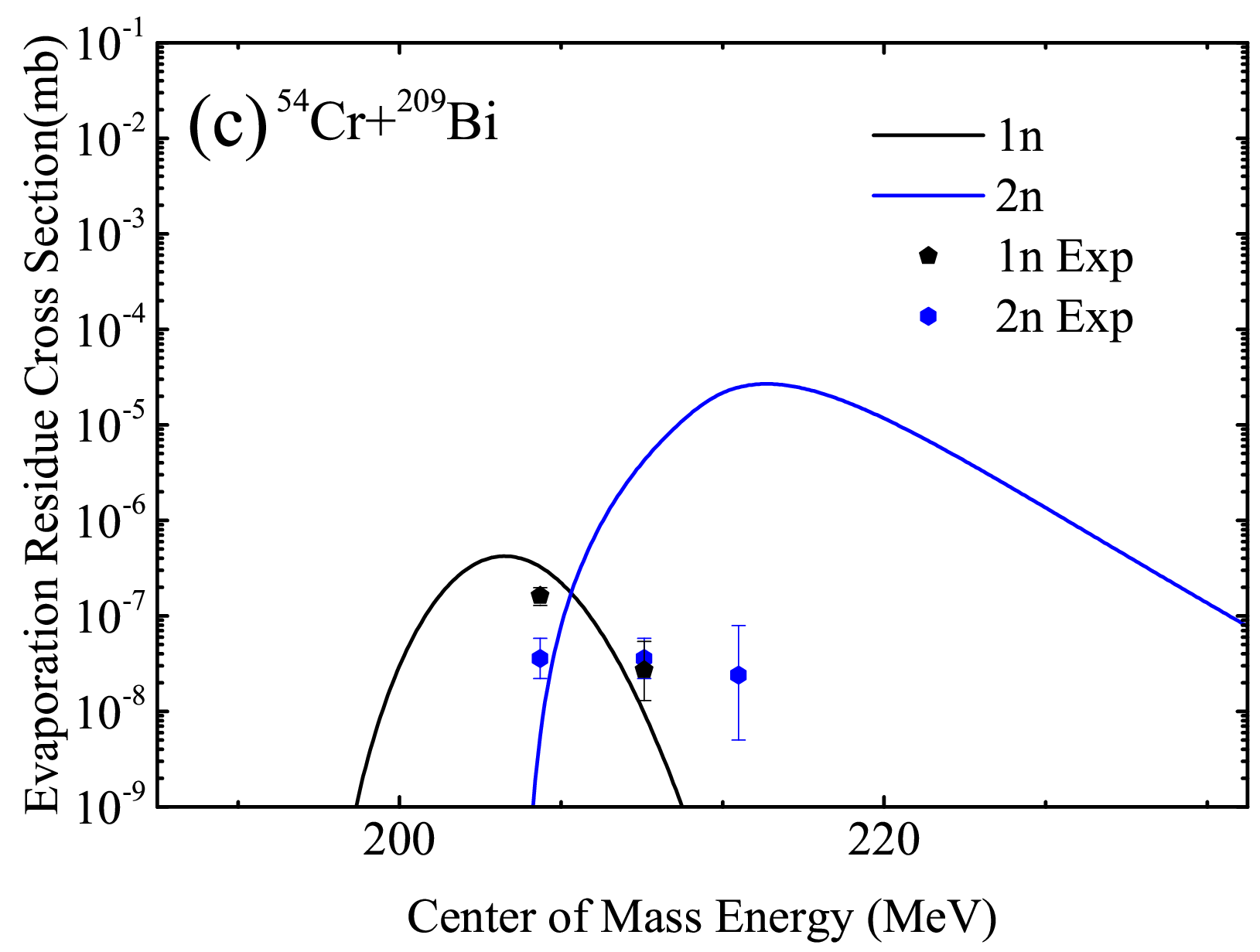}\\[0mm]
	\includegraphics[width=0.31\textwidth]{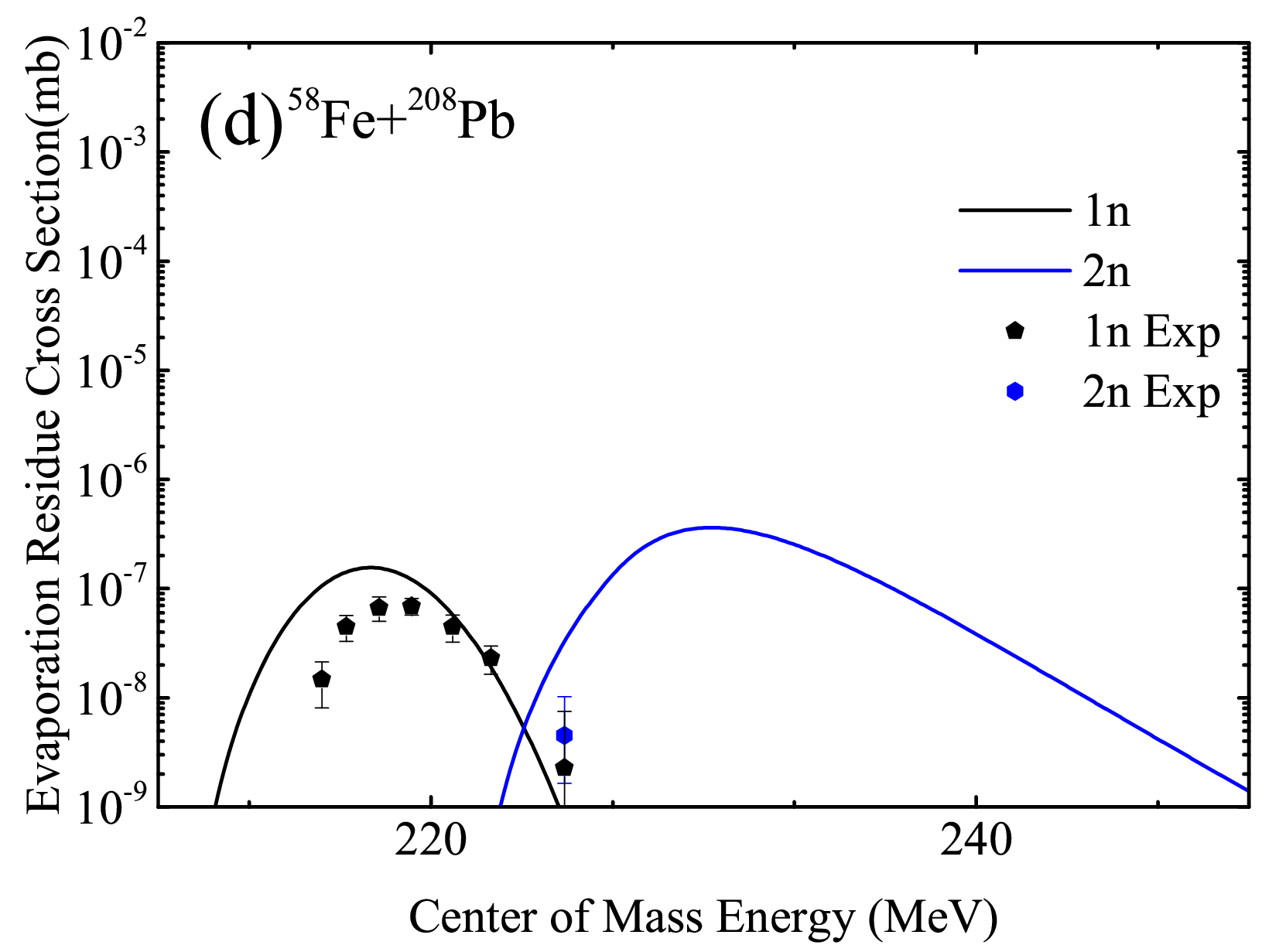}\hfill
	\includegraphics[width=0.31\textwidth]{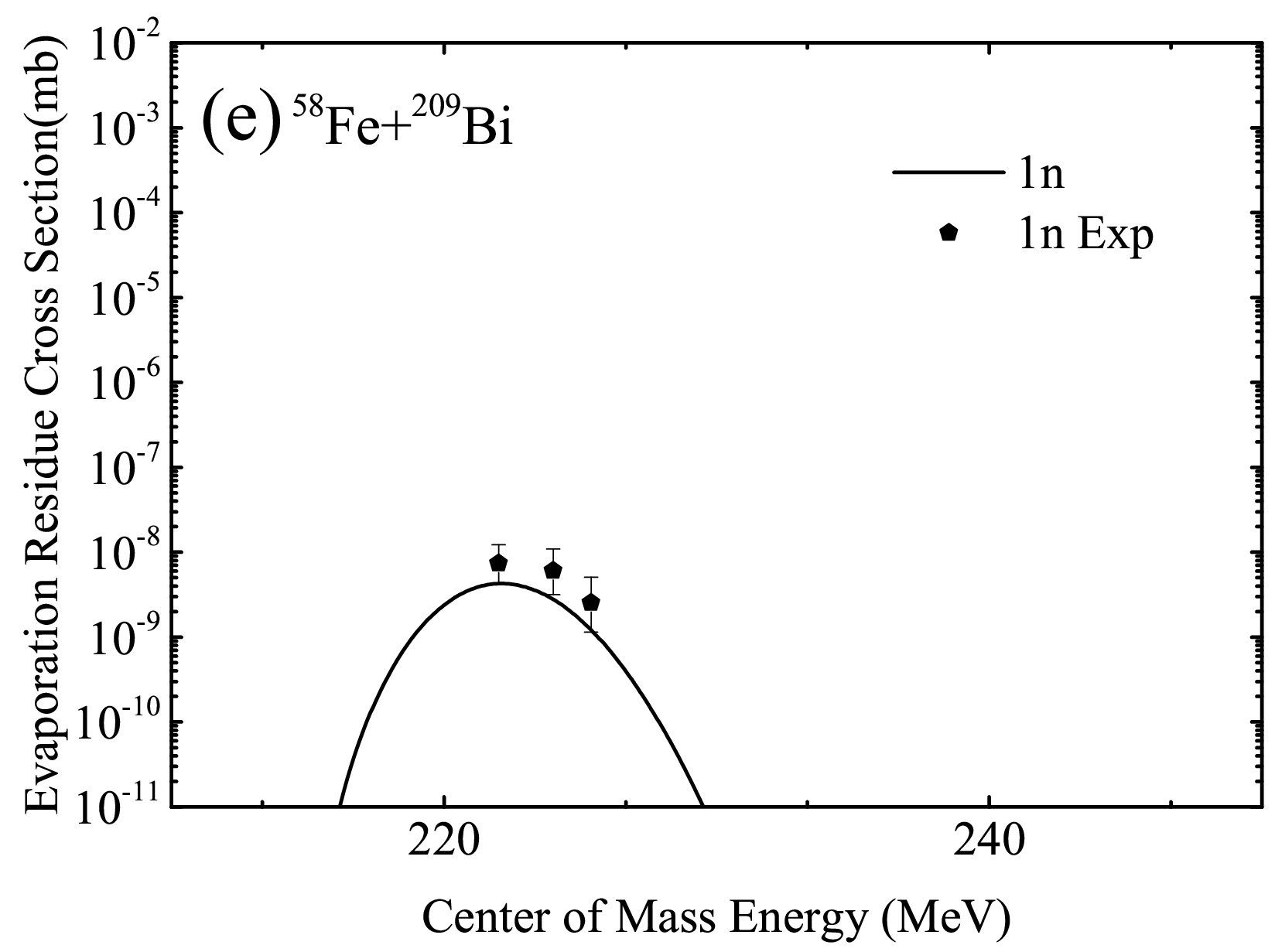}\hfill
	\includegraphics[width=0.31\textwidth]{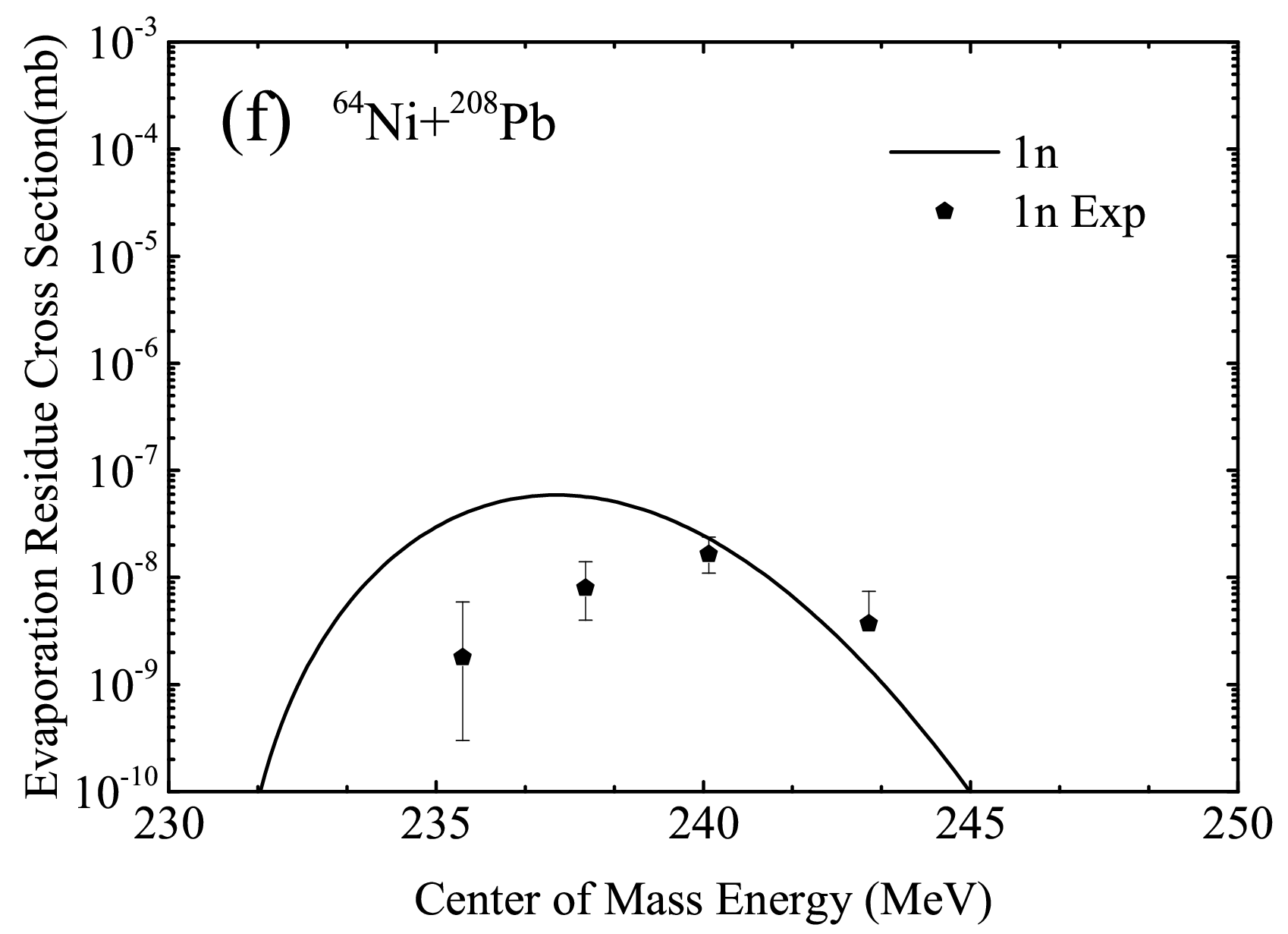}\\[0mm]
	\includegraphics[width=0.31\textwidth]{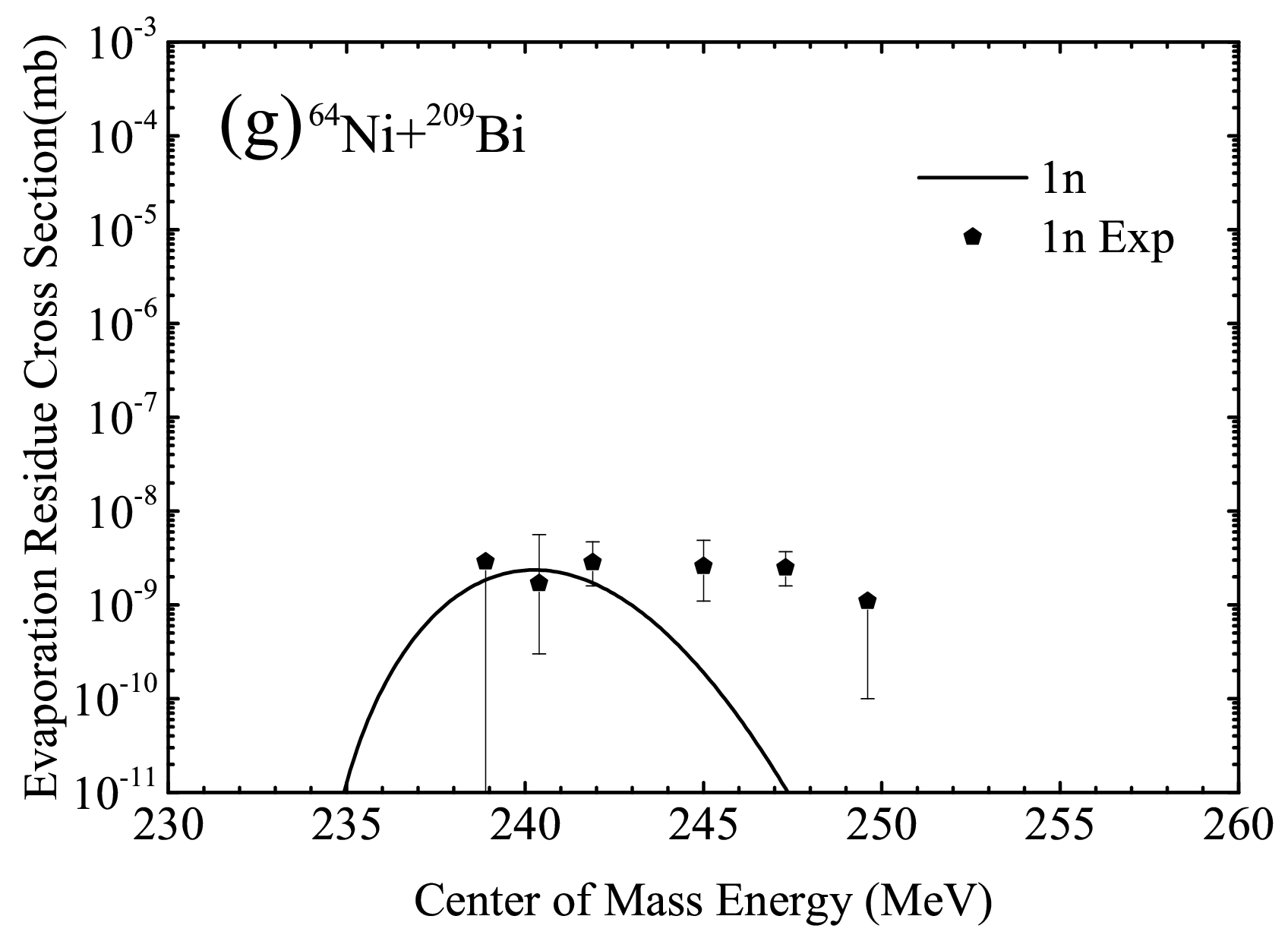}\hfill
	\includegraphics[width=0.31\textwidth]{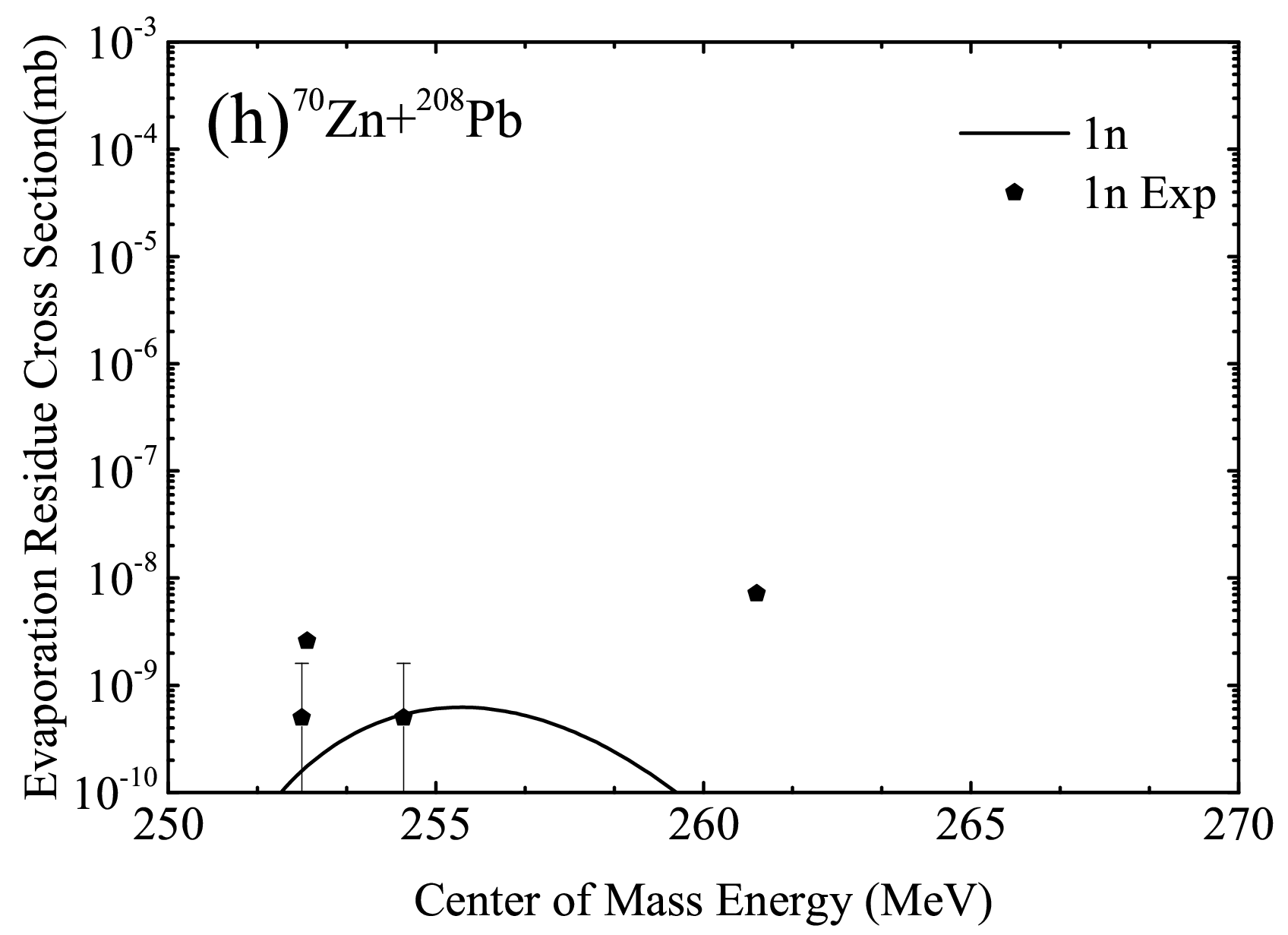}\hfill
	\includegraphics[width=0.31\textwidth]{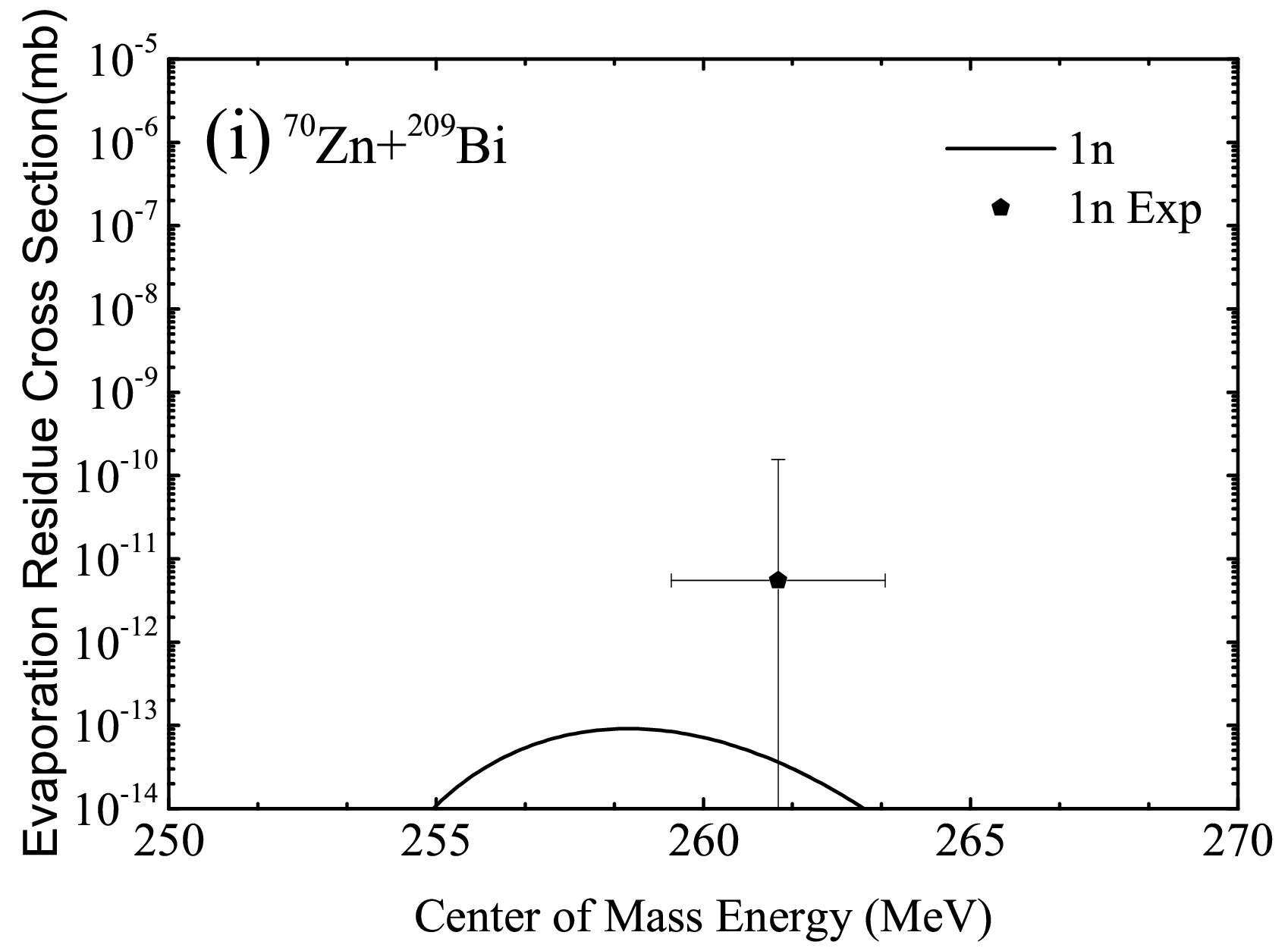}
	\caption{\label{fig:fig5} The ERCS vs the center-of-mass energy for combinations of  (a) ${^{48}}\mathrm{Ca}+{^{209}}\mathrm{Bi}$, (b) ${^{54}}\mathrm{Cr}+{^{208}}\mathrm{Pb}$, (c) ${^{54}}\mathrm{Cr}+{^{209}}\mathrm{Bi}$, (d) ${^{58}}\mathrm{Fe}+{^{208}}\mathrm{Pb}$, (e) ${^{58}}\mathrm{Fe}+{^{209}}\mathrm{Bi}$, (f) ${^{64}}\mathrm{Ni}+{^{208}}\mathrm{Pb}$, (g) ${^{64}}\mathrm{Ni}+{^{209}}\mathrm{Bi}$, (h) ${^{70}}\mathrm{Zn}+{^{208}}\mathrm{Pb}$, and (i) ${^{70}}\mathrm{Zn}+{^{209}}\mathrm{Bi}$. Dots show the experimental data.}
\end{figure*}

\begin{figure}[!htb]
\includegraphics[width=0.90\columnwidth]{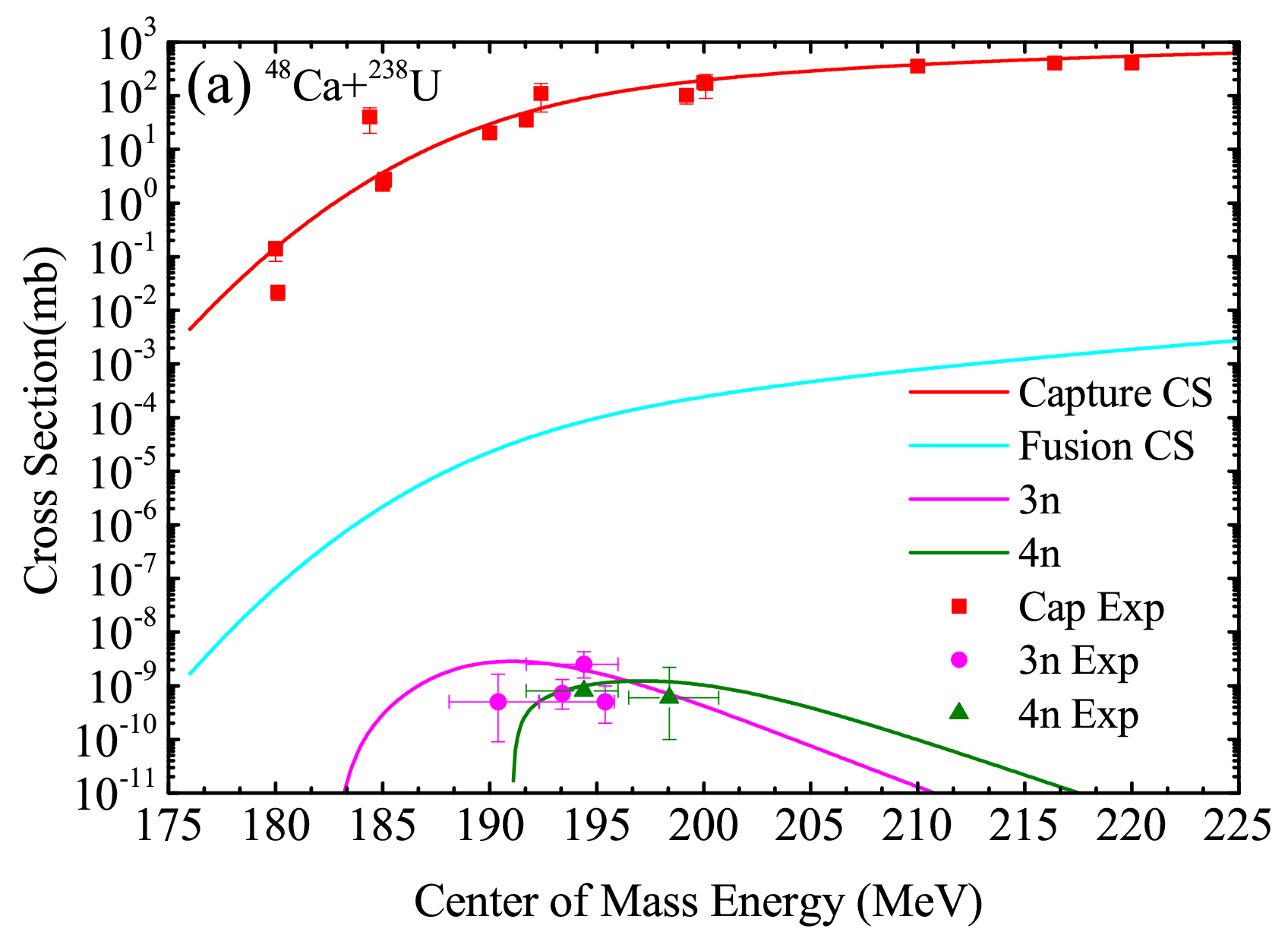}
\includegraphics[width=0.90\columnwidth]{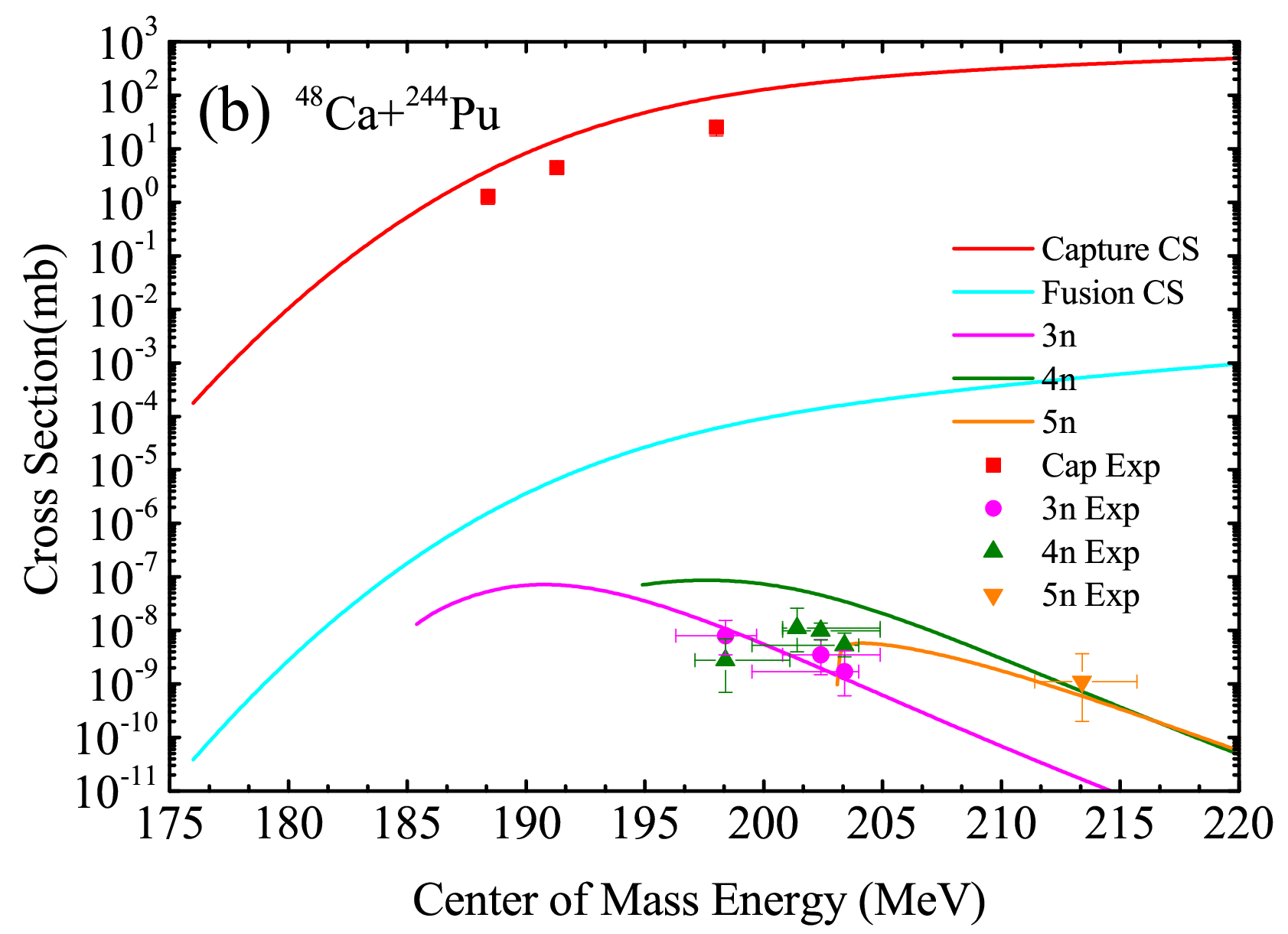}
\includegraphics[width=0.90\columnwidth]{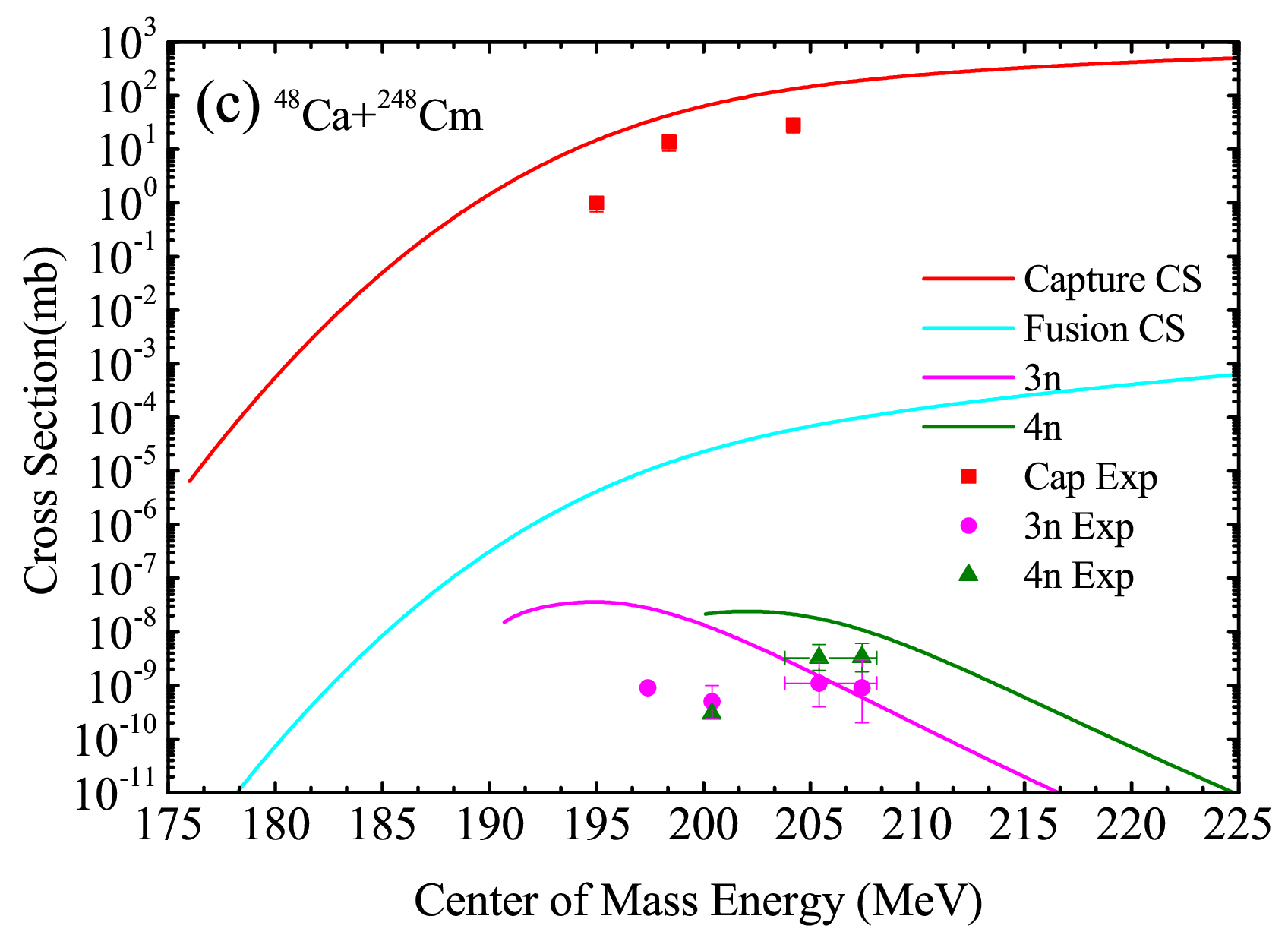}
\caption{\label{fig:fig6} The capture, fusion, and evaporation-residue cross sections (ERCS) as a function of center-of-mass energy along with experimental data for combinations of (a) ${^{48}}\mathrm{Ca}+{^{238}}\mathrm{U}$
(b) ${^{48}}\mathrm{Ca}+{^{244}}\mathrm{Pu}$
(c) ${^{48}}\mathrm{Ca}+{^{248}}\mathrm{Cm}$.}
\end{figure}

\begin{figure*}[!t]
\centering
\includegraphics[width=0.31\textwidth]{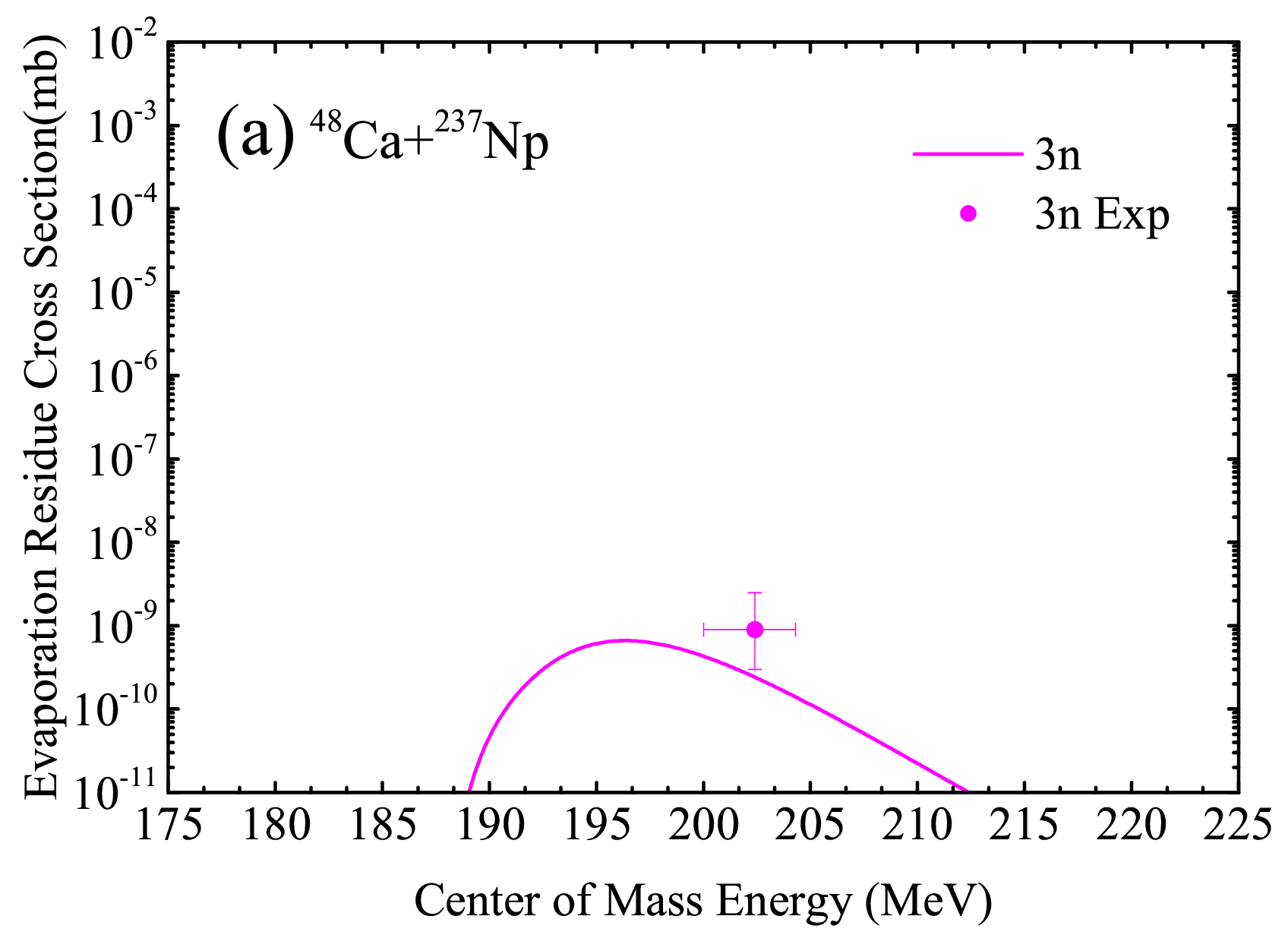}\hfill
\includegraphics[width=0.31\textwidth]{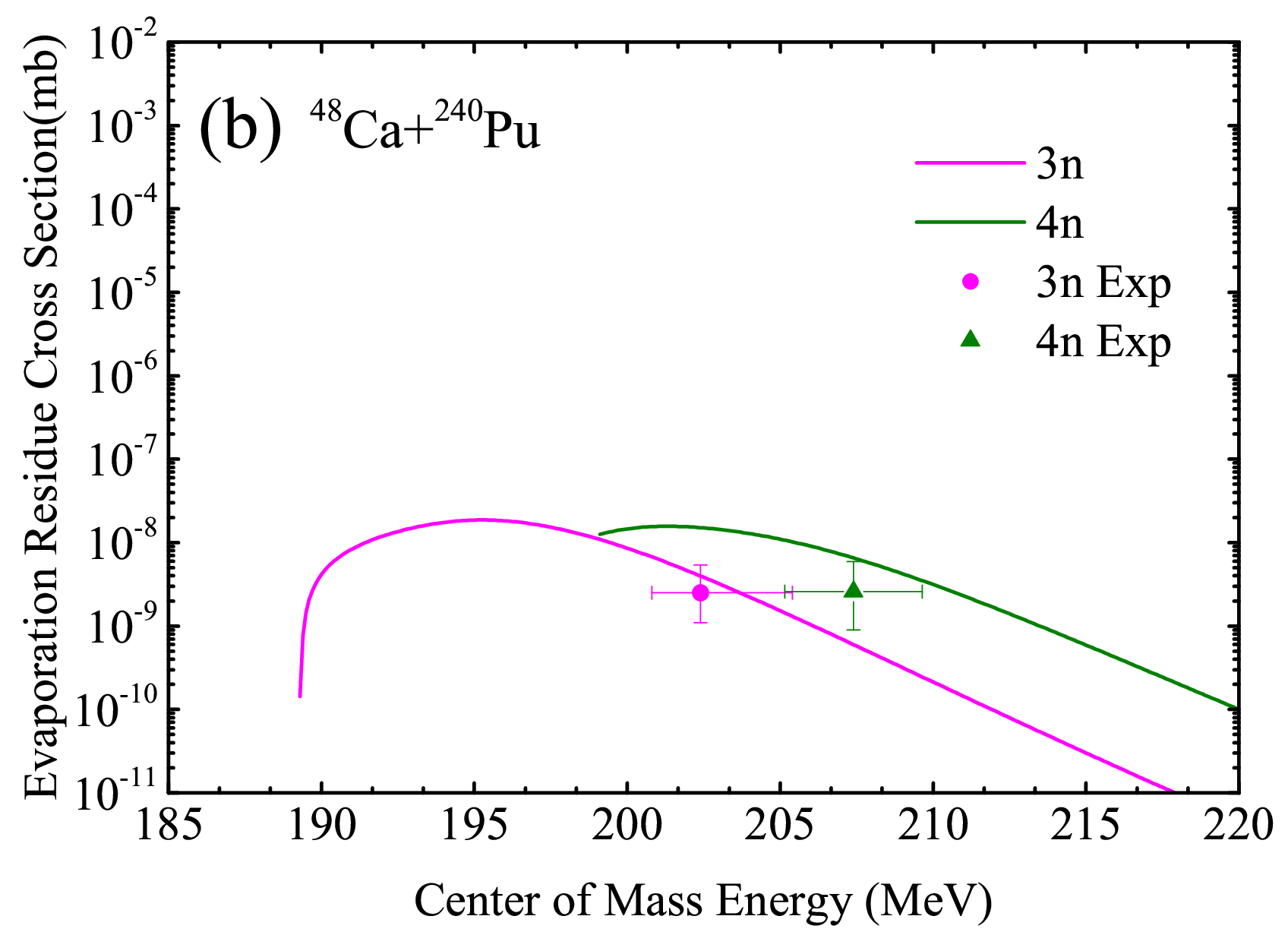}\hfill
\includegraphics[width=0.31\textwidth]{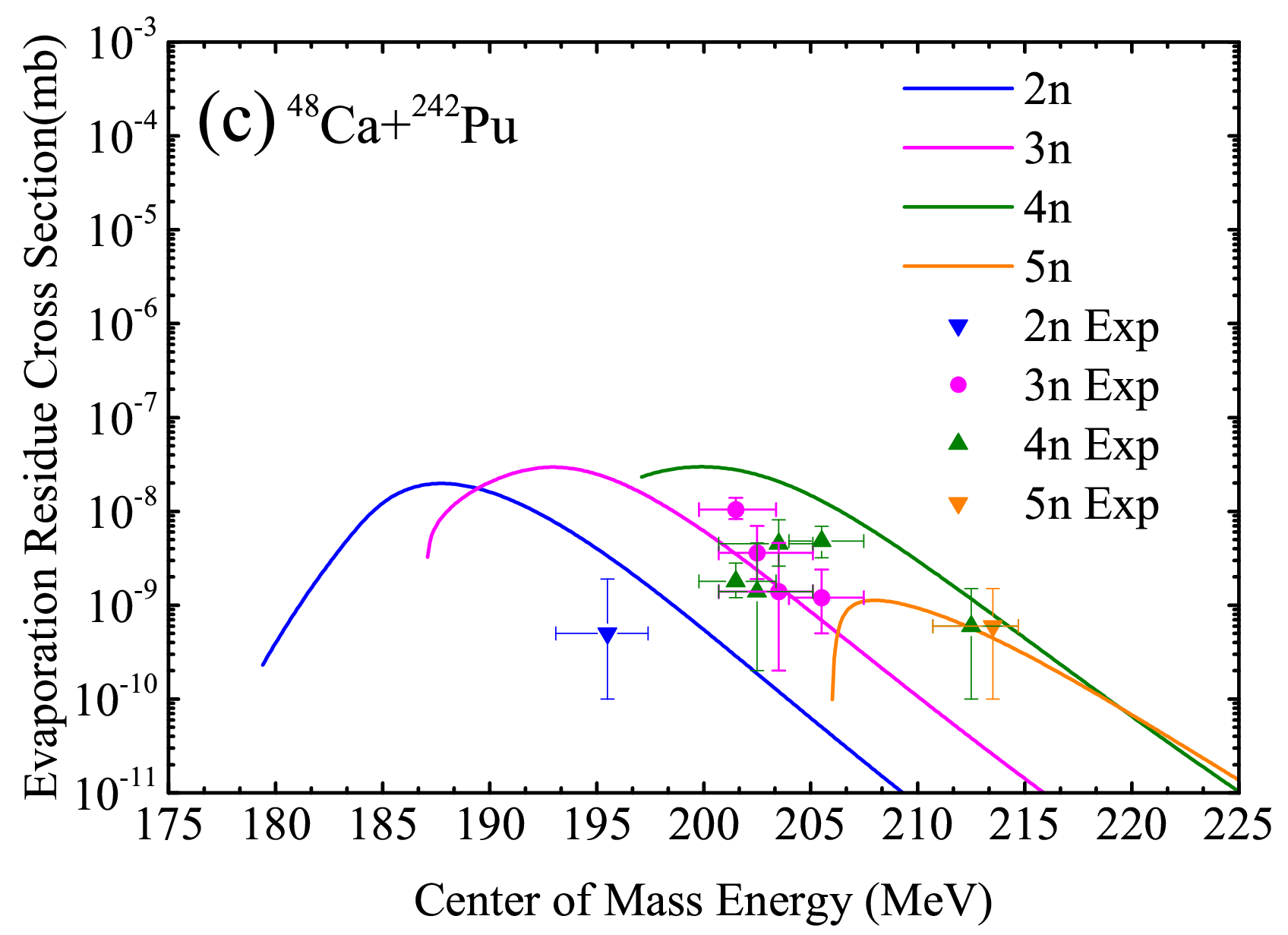}\\[0mm]
\includegraphics[width=0.31\textwidth]{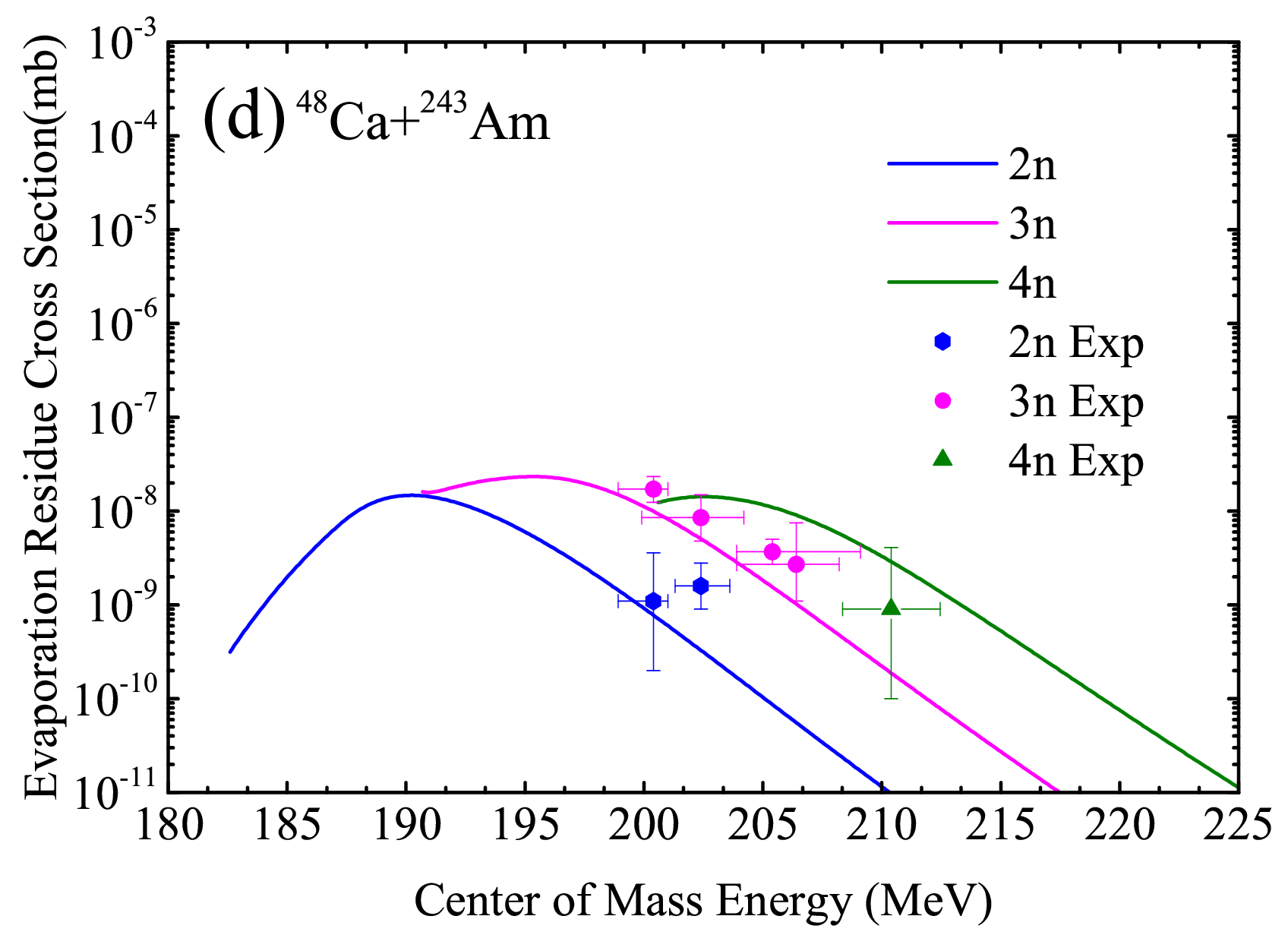}\hfill
\includegraphics[width=0.31\textwidth]{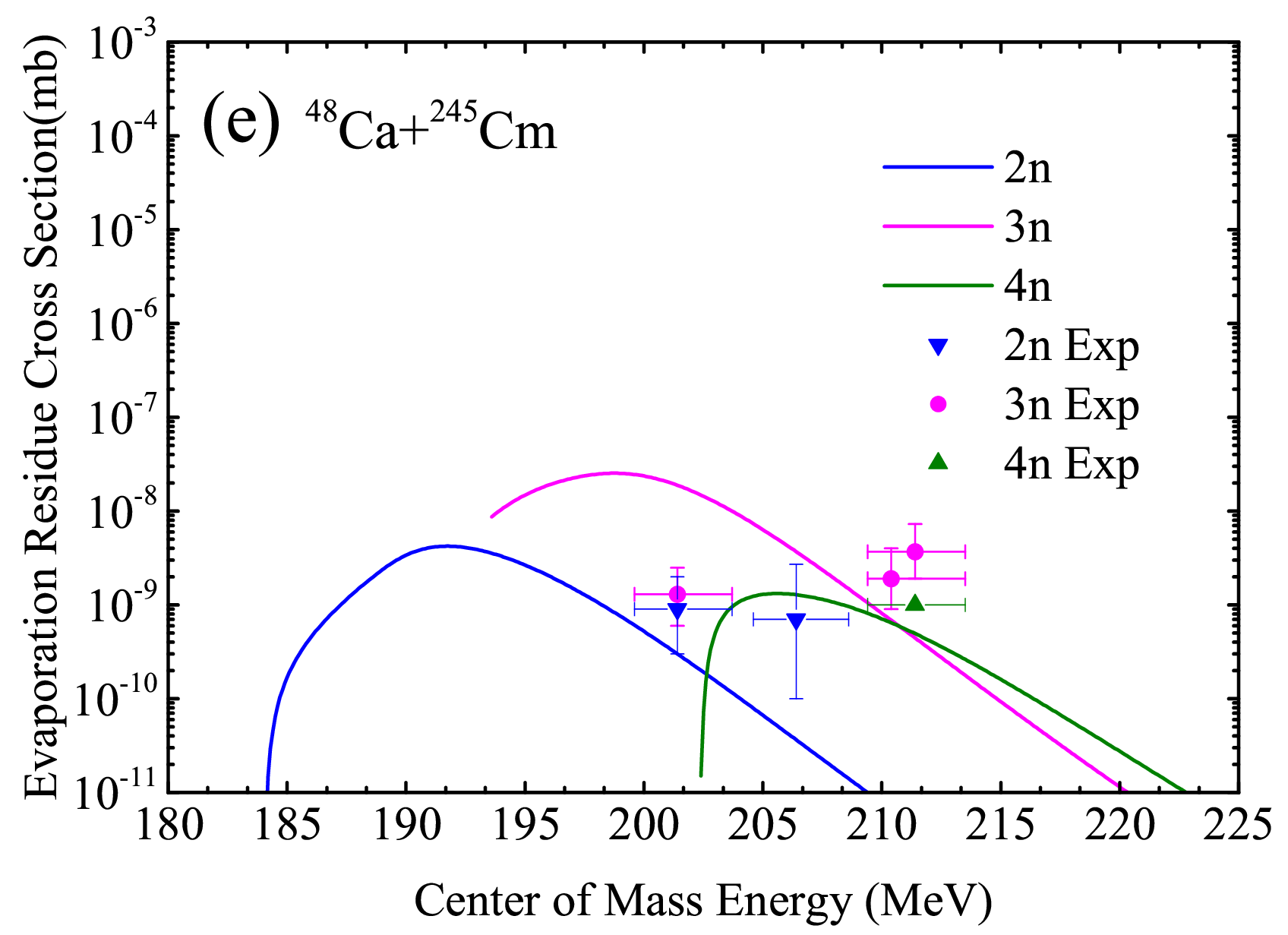}\hfill
\includegraphics[width=0.31\textwidth]{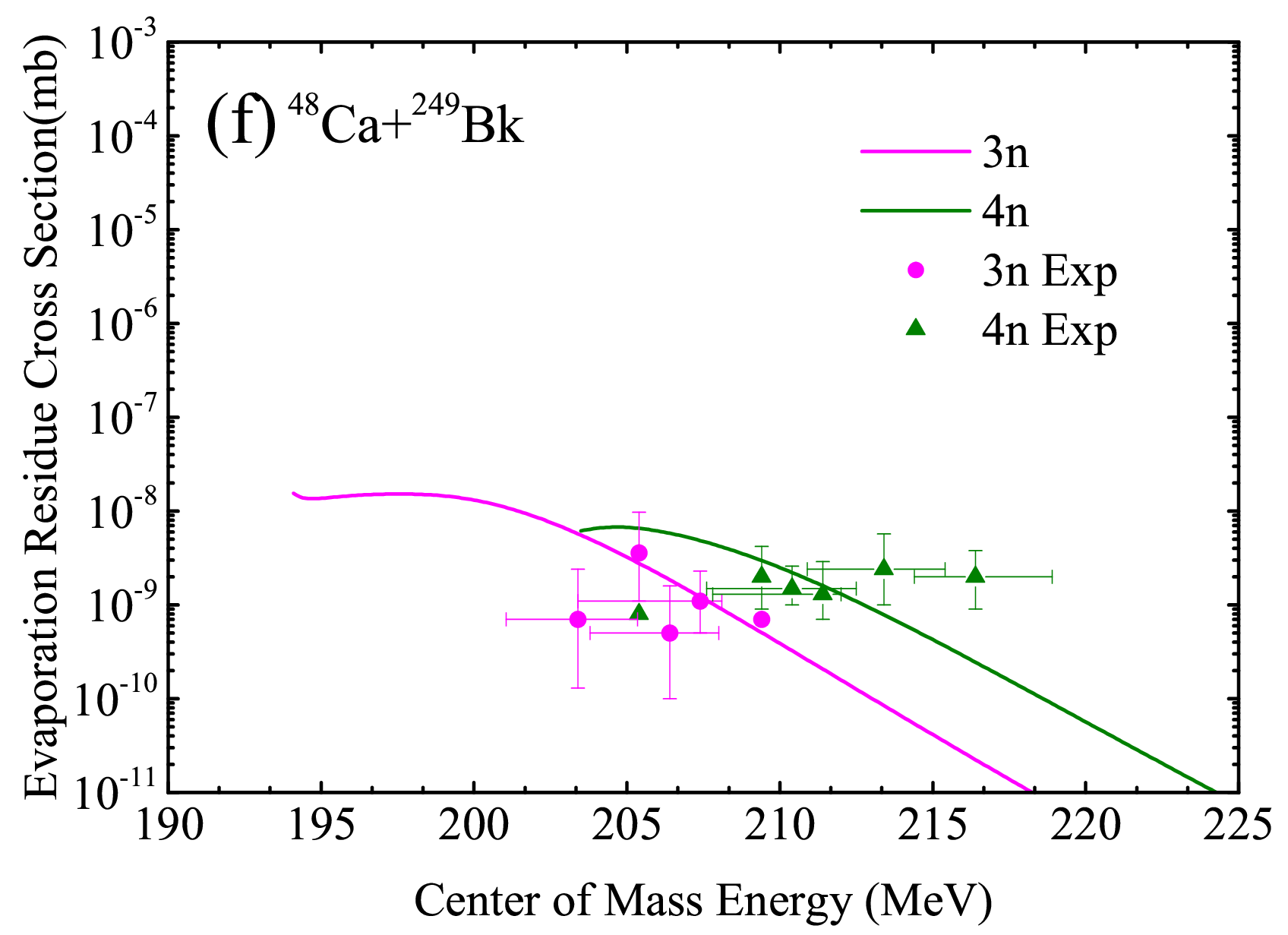}\\[0mm]
\includegraphics[width=0.31\textwidth]{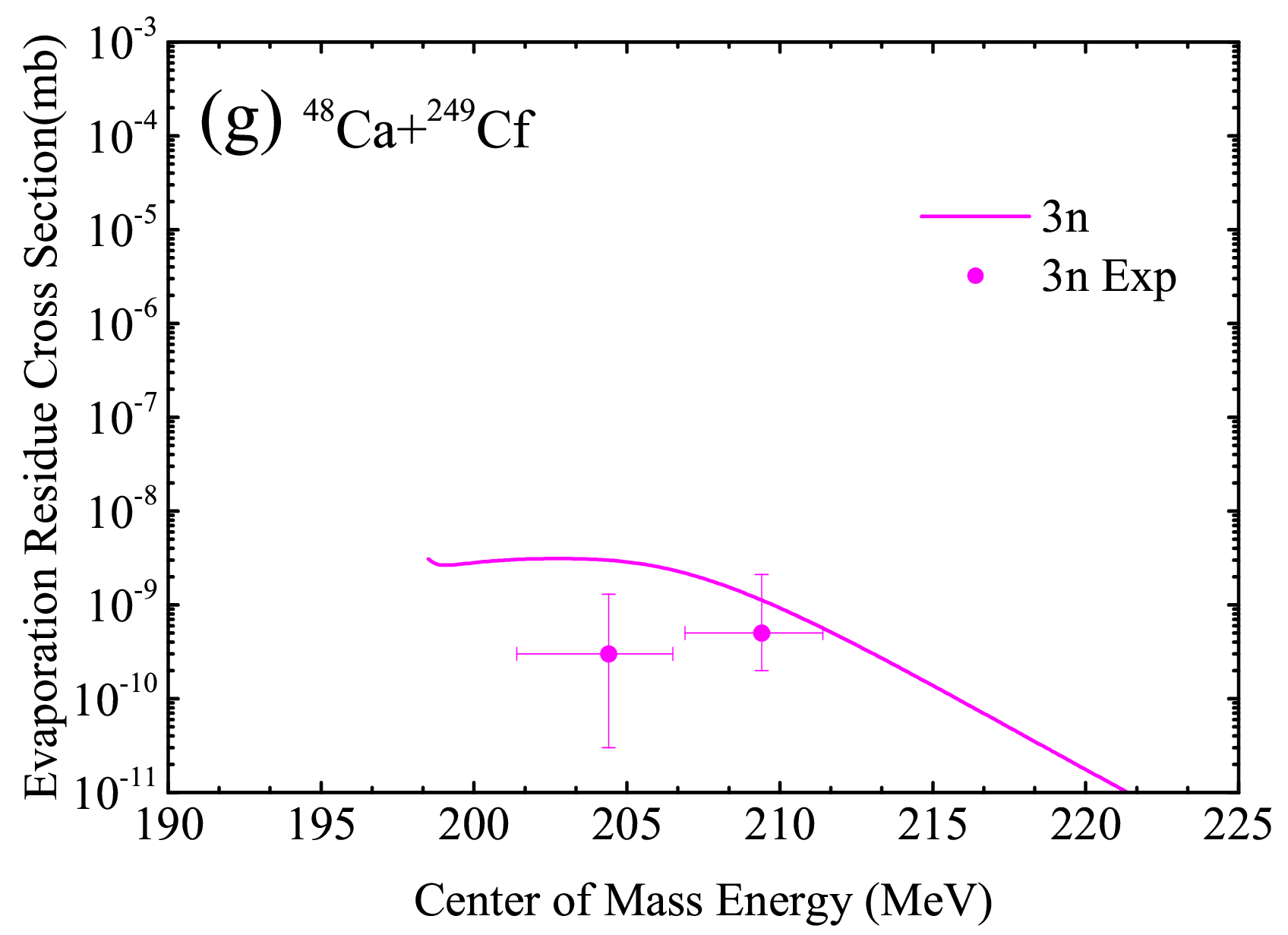}
\caption{\label{fig:fig7} Evaporation-residue cross sections (ERCSs) 
as a function of center-of-mass energy $E_{\rm c.m.}$ for the reactions 
(a) $^{48}$Ca$+^{237}$Np, (b) $^{48}$Ca$+^{240}$Pu, 
(c) $^{48}$Ca$+^{242}$Pu, (d) $^{48}$Ca$+^{243}$Am, 
(e) $^{48}$Ca$+^{245}$Cm, (f) $^{48}$Ca$+^{249}$Bk, 
and (g) $^{48}$Ca$+^{249}$Cf. 
Dots show the experimental data.}
\end{figure*}

\rev{The performance of the proposed model is examined by distinguishing between the reaction systems used for parameter determination and additional systems that were not included in the fitting procedure. The calibration set consists of the cold-fusion reactions \(^{50}\mathrm{Ti}+^{209}\mathrm{Bi}\), \(^{58}\mathrm{Fe}+^{208}\mathrm{Pb}\), \(^{64}\mathrm{Ni}+^{208}\mathrm{Pb}\), and \(^{70}\mathrm{Zn}+^{208}\mathrm{Pb}\), together with the hot-fusion reactions \(^{48}\mathrm{Ca}+^{238}\mathrm{U}\), \(^{48}\mathrm{Ca}+^{242}\mathrm{Pu}\), \(^{48}\mathrm{Ca}+^{244}\mathrm{Pu}\), and \(^{48}\mathrm{Ca}+^{249}\mathrm{Bk}\). The remaining reaction systems shown in Figures~\ref{fig:fig4}-\ref{fig:fig7} were not used to determine the parameters of Eq.~(\ref{eq:21}) For each additional system, the parameter set of the corresponding reaction class is used without further adjustment. Their comparison with the available evaporation-residue data therefore provides a test of the applicability of the proposed parametrization beyond the calibration set.}
	

\begin{figure}[!t]
\includegraphics[width=0.90\columnwidth]{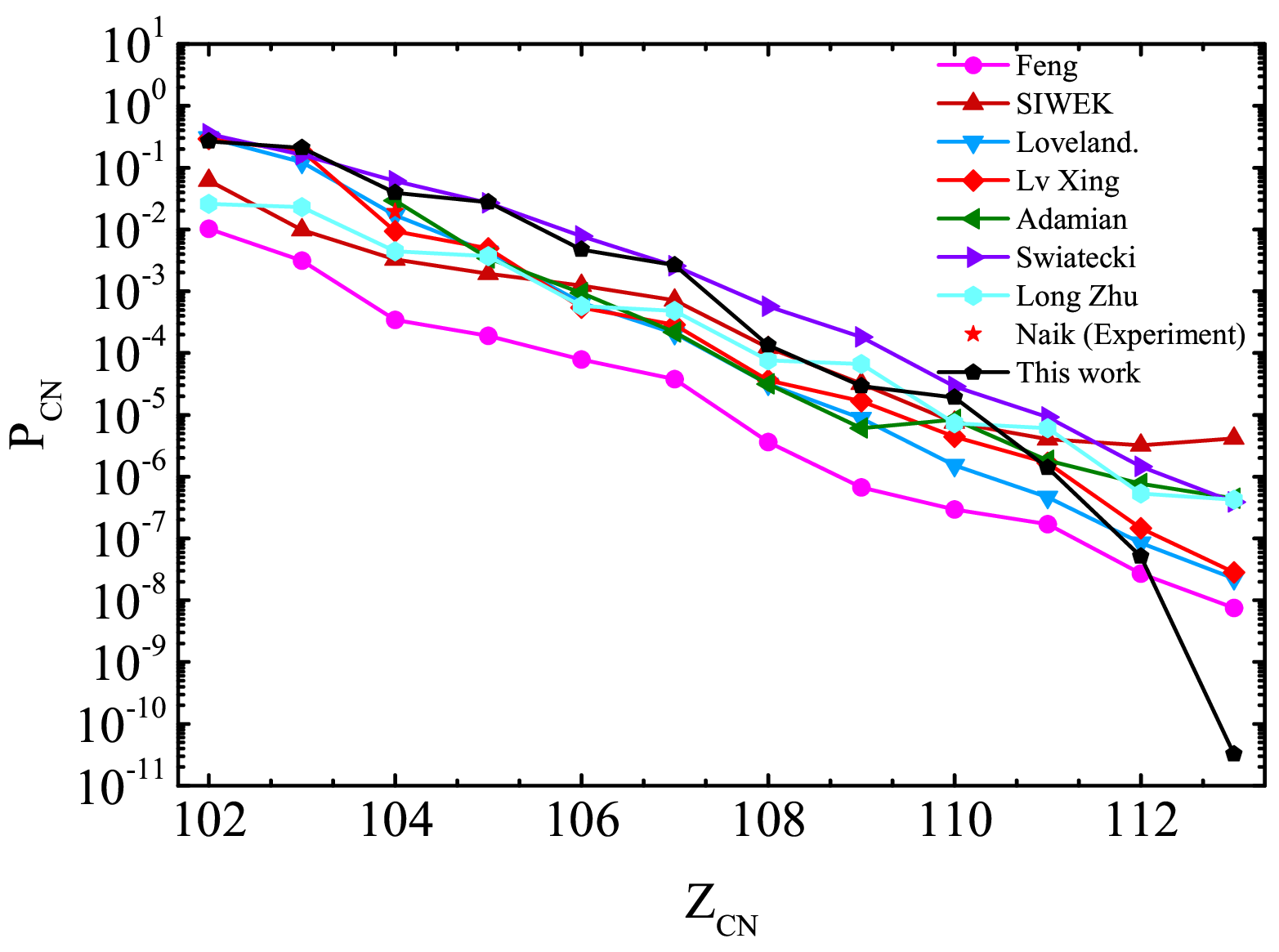}
\caption{\label{fig:fig8} Fusion probability as a function of the CN atomic number for cold fusion reactions, calculated in this work and compared with results from other groups \cite{RN607,RN583,RN528,RN354,RN456,RN606,RN564,RN585}.}
\end{figure}

Figure~\ref{fig:fig4}(a)--(c) shows the capture, fusion, and evaporation-residue cross sections (ERCS) for cold fusion reactions leading to the synthesis of the elements with $Z=102$, $Z=104$, and $Z=105$ along with the corresponding experimental data. Figures~\ref{fig:fig5}(a)--(i) show the ERCS as a function of center-of-mass energy for cold fusion reactions leading to the synthesis of elements with $Z=103$ and $Z=106$–113, together with the corresponding experimental data \cite{RN195,RN573,RN580,RN191,RN207,RN576,RN598,RN599,RN600,RN577,RN582,RN578,RN581}. \rev{The same parameter set also provides a satisfactory overall description of the additional cold-fusion systems that were not included in the parameter determination.}
Figure~\ref{fig:fig6}(a)--(c) shows the capture, fusion, and evaporation-residue cross sections for hot fusion reactions leading to the synthesis of elements with $Z=112$, 114, and 116. The corresponding experimental data are also included for comparison. Figures~\ref{fig:fig7}(a)--(g) shows the evaporation-residue cross sections as a function of center-of-mass energy for hot-fusion reactions leading to elements with $Z=113$--$118$, together with the
corresponding experimental data. \cite{RN588,RN604,RN186,RN472,RN473,RN474,RN475,RN476,RN477,RN478,RN479,RN480,RN481,RN482,RN483,RN484,RN485,RN486,RN487,RN561,RN565,RN566,RN595}. \rev{A satisfactory overall description is likewise obtained for the additional hot-fusion reactions using the same parameter set without refitting.}
To further examine Eq.~(\ref{eq:21}), the fusion probabilities obtained in the present work are compared with those reported by other groups. Figure~\ref{fig:fig8} shows $P_{CN}$ as a function of the atomic number of the compound nucleus $Z_{CN}$ for cold fusion reactions, calculated at an excitation energy of $E_{CN}^\ast=15~\mathrm{MeV}$.

\subsection{\label{Section3-2}Investigation of Superheavy Nuclei with Atomic Numbers 119 and 120}

\rev{The agreement between the calculated results and the experimental data motivates an investigation into the synthesis of superheavy nuclei with atomic numbers \(Z=119\) and \(Z=120\). To this end, selected projectile-target combinations capable of leading to compound nuclei with these atomic numbers are investigated within the present model. The purpose of this analysis is to compare the predicted evaporation-residue cross sections for the reaction systems considered, rather than to perform an exhaustive survey of all possible projectile-target combinations. Table~\ref{tab:table1} summarizes the selected reaction systems together with the corresponding center-of-mass energies, excitation energies, and maximum evaporation-residue cross sections for the synthesis of superheavy nuclei with \(Z=119\).} 

\begin{table}
\caption{\label{tab:table1} Combination, calculated center-of-mass energy, CN excitation energy, and the maximum ER cross section to synthesize SHN with $Z=119$.}
\renewcommand{\arraystretch}{1.5}
\begin{ruledtabular}
\begin{tabular}{lcr}
Combination&$E_{\mathrm{c.m.}} [E_{CN}^\ast](\mathrm{MeV})$ &$\sigma_{ER}(\mathrm{fb})$\\ \hline 
${^{50}}\mathrm{Ti}+{^{247}}\mathrm{Bk}$ & 224.4 [33.14] & $\sigma_{3n}=69.03$\\
${^{50}}\mathrm{Ti}+{^{249}}\mathrm{Bk}$ & 222.2 [32.39] & $\sigma_{3n}=60.60$\\
${^{51}}\mathrm{V}+{^{248}}\mathrm{Cm}$ & 226.7 [33.67] & $\sigma_{3n}=18.53$\\
${^{54}}\mathrm{Cr}+{^{243}}\mathrm{Am}$ & 238.3 [33.26] & $\sigma_{3n}=81.62$\\
\end{tabular}
\end{ruledtabular}
\end{table}

\begin{figure}[!t]
\centering
\includegraphics[width=0.50\columnwidth]{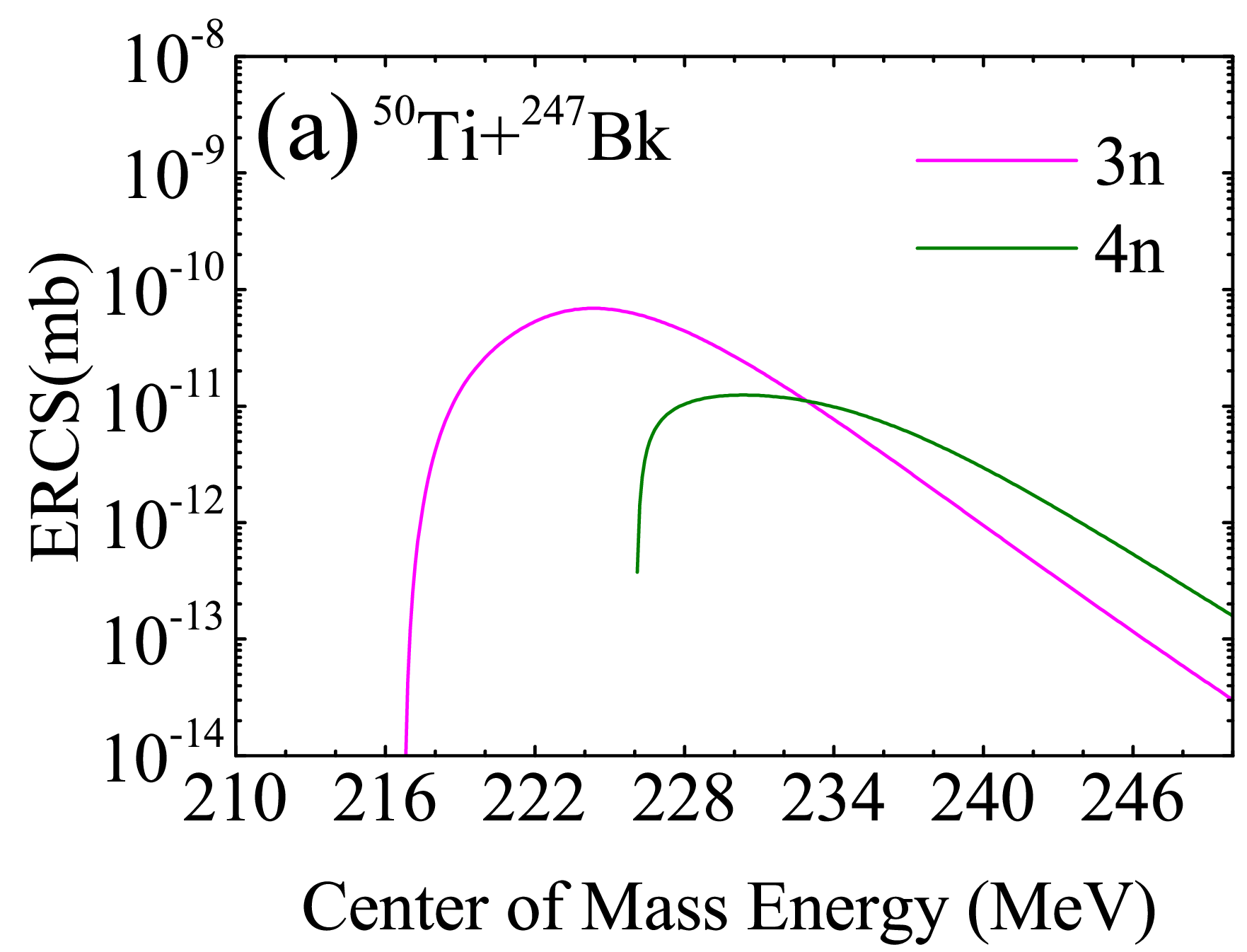}\hfill
\includegraphics[width=0.50\columnwidth]{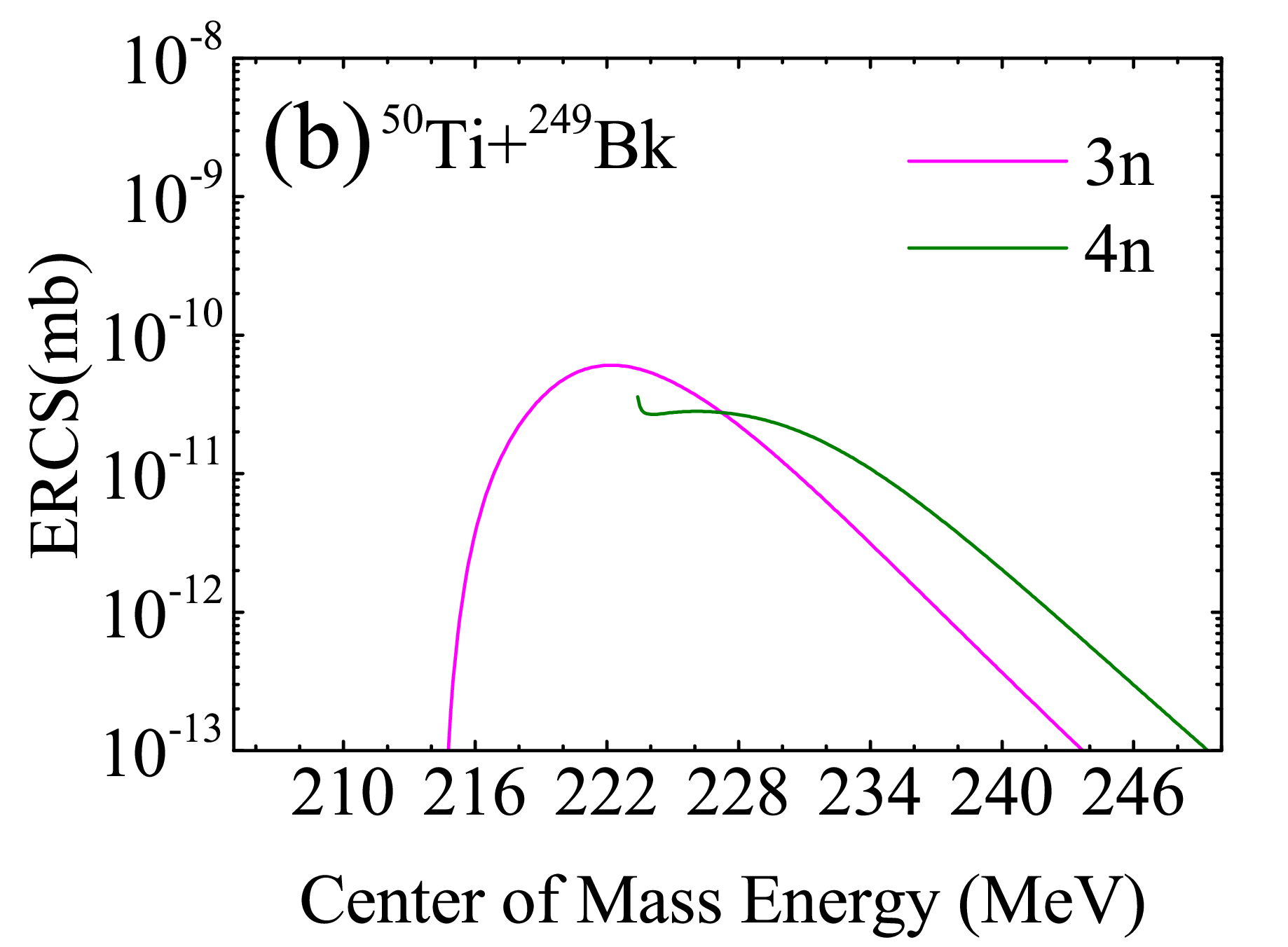}\hfill
\includegraphics[width=0.50\columnwidth]{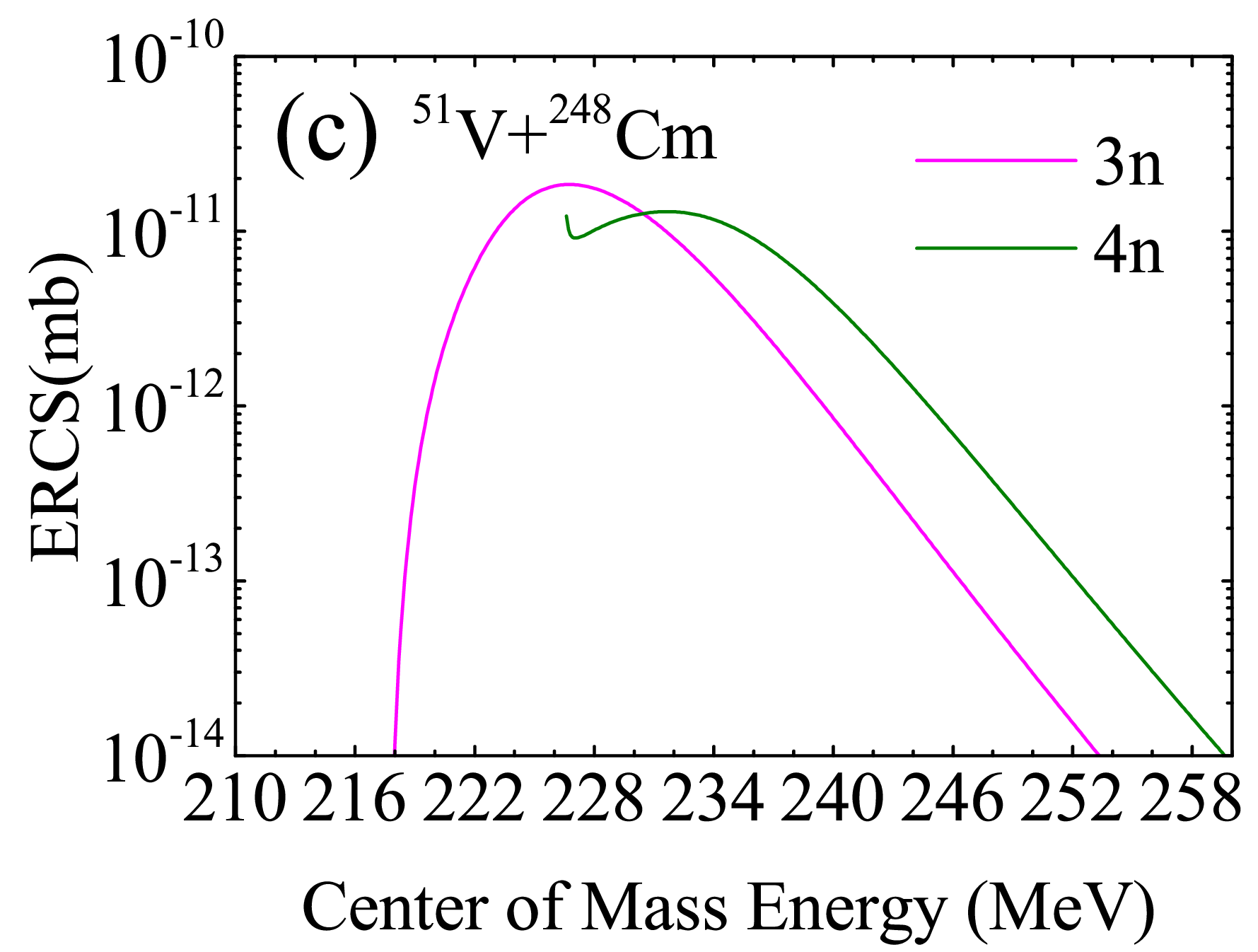}\hfill
\includegraphics[width=0.50\columnwidth]{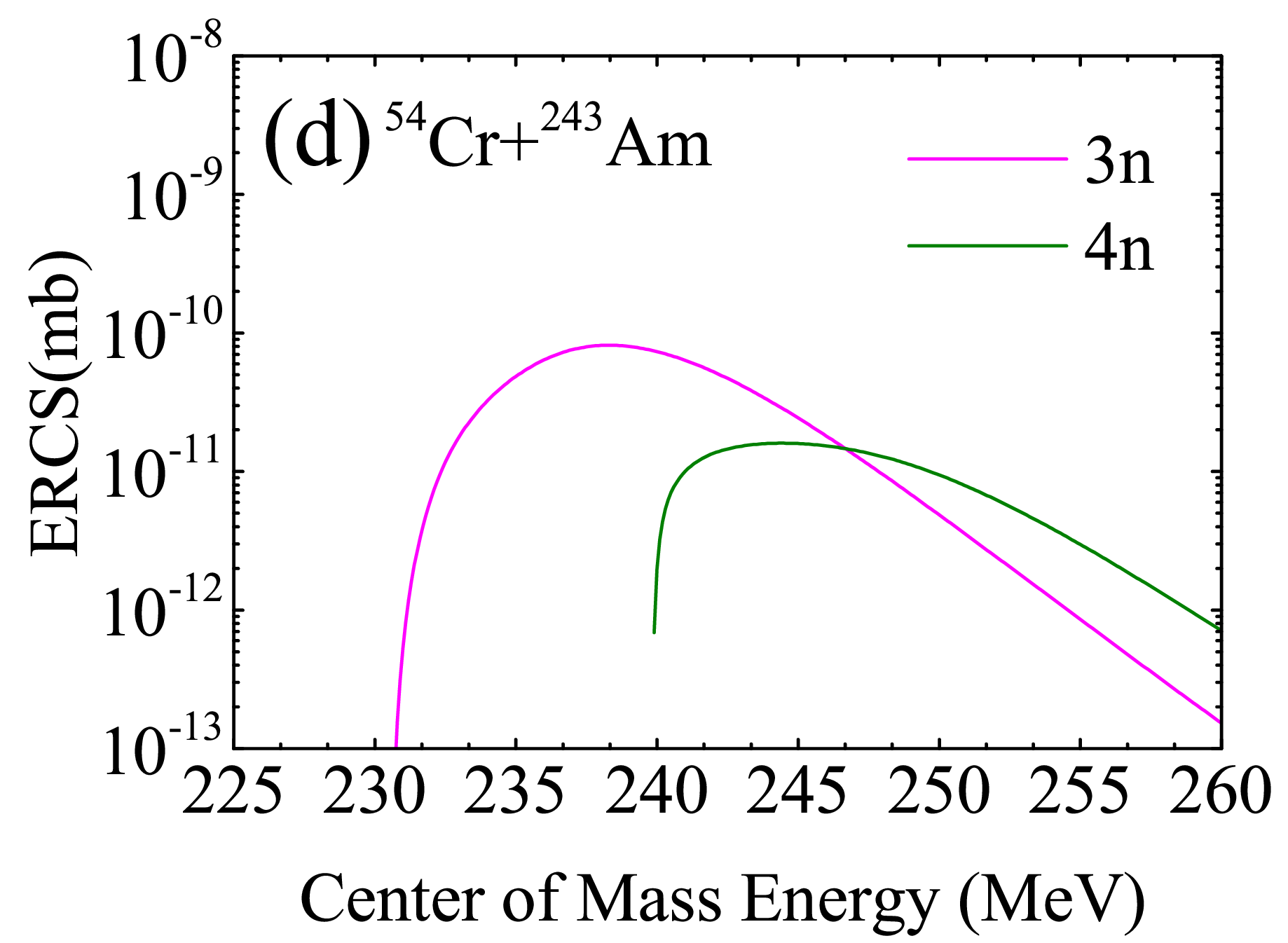}
\caption{\label{fig:fig9} Evaporation-residue cross sections as a function of
center-of-mass energy for (a) $^{50}$Ti+$^{247}$Bk,
(b) $^{50}$Ti+$^{249}$Bk, (c) $^{51}$V+$^{248}$Cm, and
(d) $^{54}$Cr+$^{243}$Am.}
\end{figure}

Among the reactions listed in Table~\ref{tab:table1}, $^{54}$Cr+$^{243}$Am has
the largest predicted $3n$ evaporation-residue cross section,
peaking at $81.62$~fb at $E_{\mathrm{c.m.}}=238.3$~MeV.
The corresponding peaks for $^{50}$Ti+$^{247}$Bk and
$^{50}$Ti+$^{249}$Bk are $69.03$~fb at $224.4$~MeV and
$60.60$~fb at $222.2$~MeV, respectively.			
Figure~\ref{fig:fig9}(a)--(d) presents the evaporation-residue cross sections as a function of the center-of-mass energy for the reaction systems listed in Table~\ref{tab:table1}.

Table~\ref{tab:table2} summarizes the selected reaction systems together with the corresponding center-of-mass energies, excitation energies, and evaporation-residue cross sections for the synthesis of superheavy nuclei with Z=120. \rev{Among the reaction systems considered For $Z=120$, the two largest predicted $3n$ peaks are $188.27$~fb at $E_{\mathrm{c.m.}}=224.7$~MeV for $^{50}$Ti+$^{251}$Cf and $158.39$~fb at $E_{\mathrm{c.m.}}=227.3$~MeV for $^{50}$Ti+$^{249}$Cf.}

\begin{table}
\caption{\label{tab:table2} Combination, calculated center-of-mass energy, CN excitation energy, and the maximum ER cross section to synthesize SHN with $Z=120$.}
\renewcommand{\arraystretch}{1.5}
\begin{ruledtabular}
\begin{tabular}{lcr}
Combination&$E_{\mathrm{c.m.}} [E_{CN}^\ast](\mathrm{MeV})$ &$\sigma_{ER}(\mathrm{fb})$\\ \hline 
${^{50}}\mathrm{Ti}+{^{249}}\mathrm{Cf}$ & 227.3 [32.08] & $\sigma_{3n}=158.39$\\
${^{50}}\mathrm{Ti}+{^{251}}\mathrm{Cf}$ & 224.7 [31.11] & $\sigma_{3n}=188.27$\\
${^{51}}\mathrm{V}+{^{249}}\mathrm{Bk}$ & 232.6 [34.90] & $\sigma_{3n}=5.61$\\
${^{54}}\mathrm{Cr}+{^{248}}\mathrm{Cm}$ & 240 [32.77] & $\sigma_{3n}=8.44$\\
\end{tabular}
\end{ruledtabular}
\end{table}			

\begin{figure}[!t]
\centering
\includegraphics[width=0.50\columnwidth]{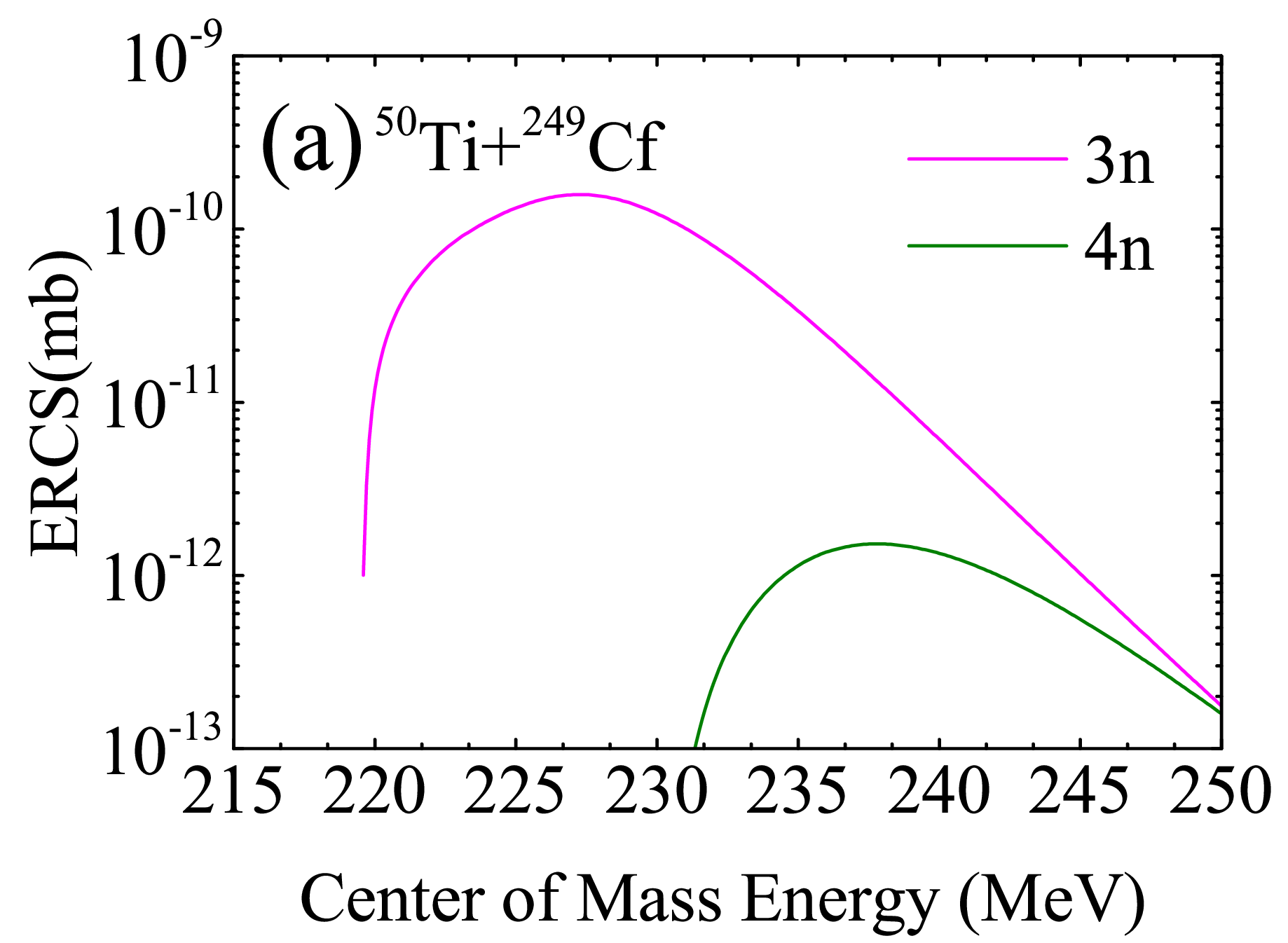}\hfill
\includegraphics[width=0.50\columnwidth]{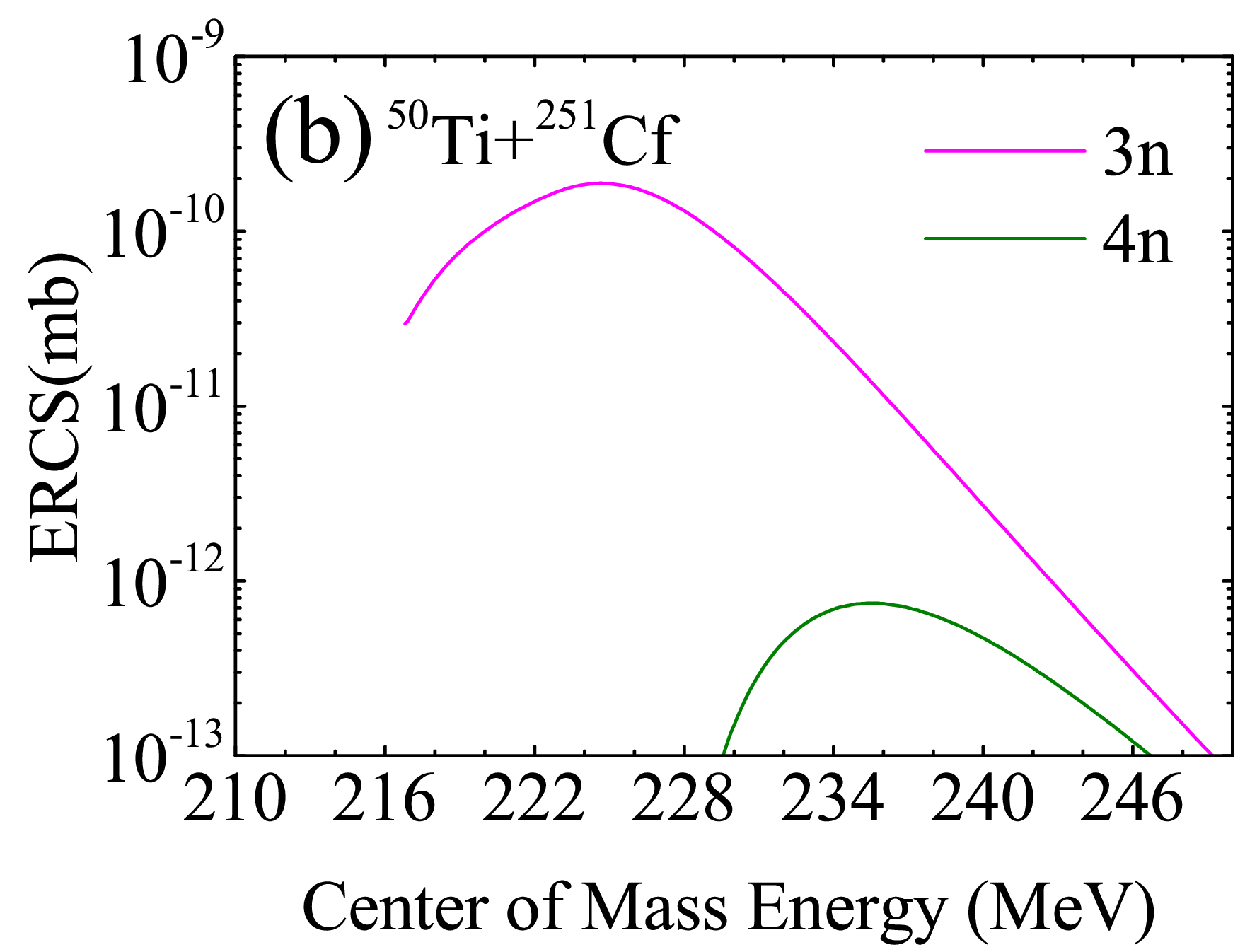}\hfill
\includegraphics[width=0.50\columnwidth]{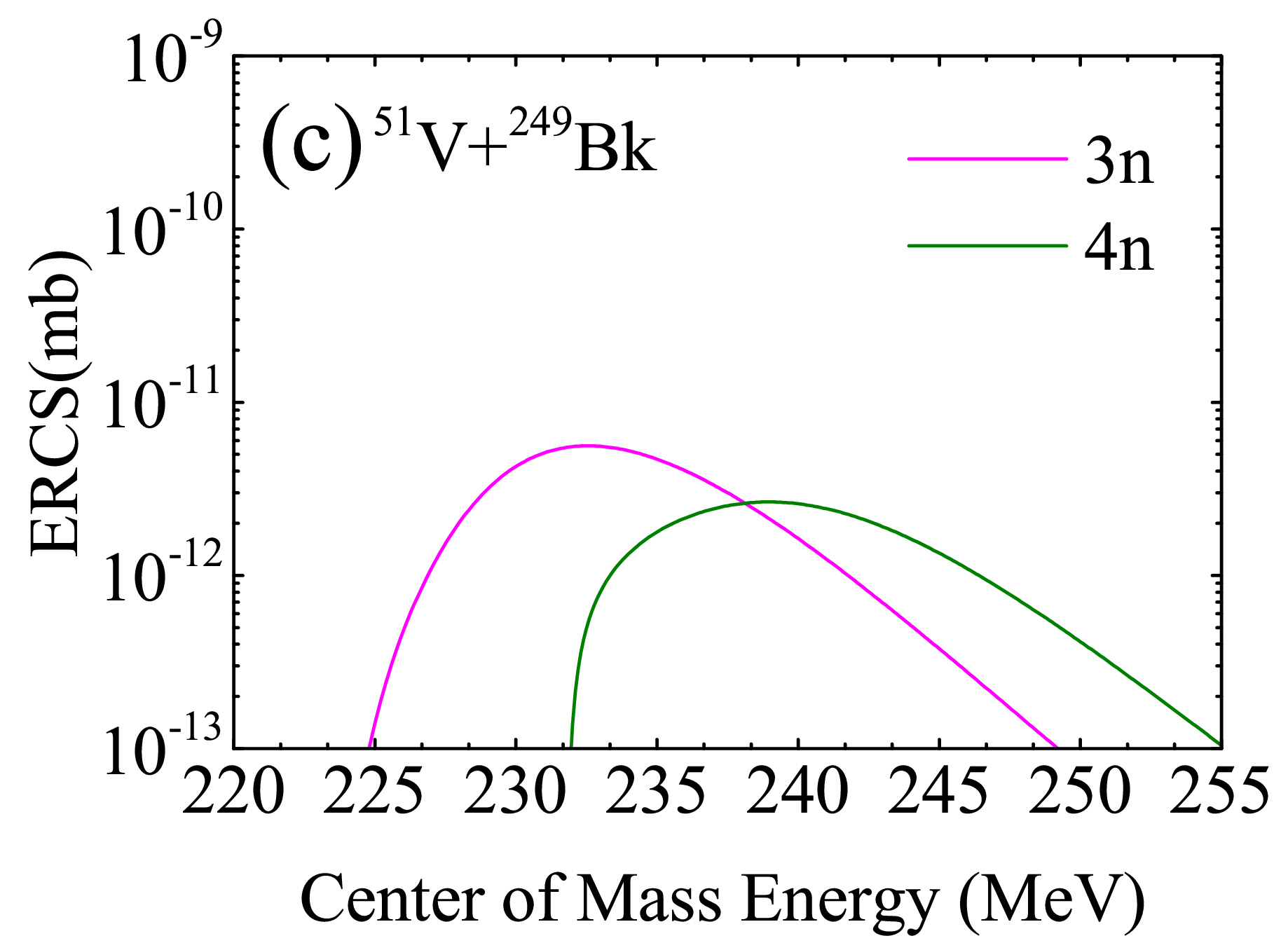}\hfill
\includegraphics[width=0.50\columnwidth]{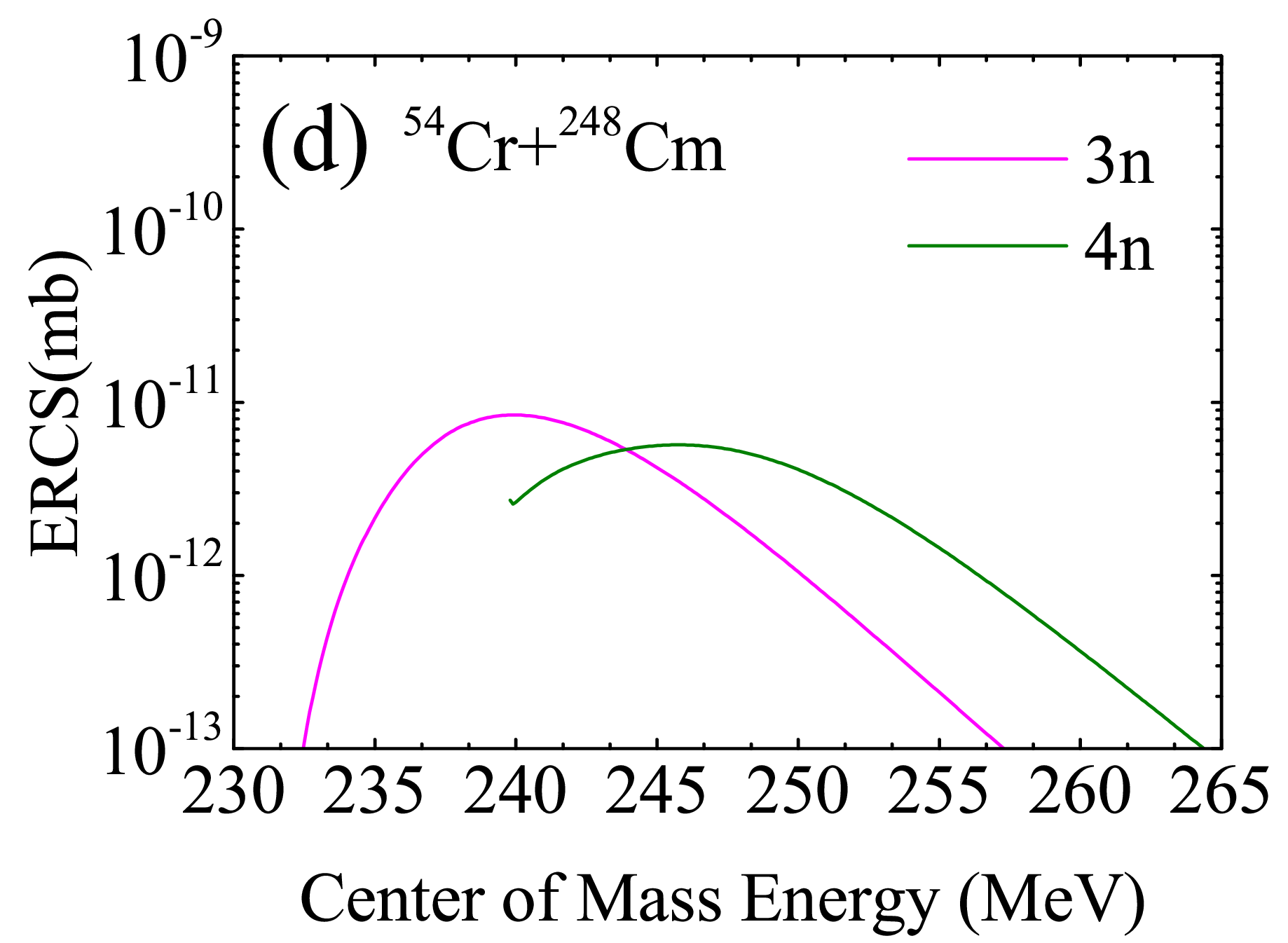}
\caption{\label{fig:fig10} Evaporation-residue cross sections as a function of
center-of-mass energy for (a) $^{50}$Ti+$^{249}$Cf,
(b) $^{50}$Ti+$^{251}$Cf, (c) $^{51}$V+$^{249}$Bk, and
(d) $^{54}$Cr+$^{248}$Cm.}
\end{figure}

Figure~\ref{fig:fig10}(a)--(d) presents the evaporation-residue cross sections as a function of the center-of-mass energy for the reaction systems listed in Table~\ref{tab:table2}.

\rev{The predictions are compared with the experimental
search by Khuyagbaatar et al.~\cite{RN396}, who reported no decay chains attributable to elements 119 and 120, with one-event cross-section sensitivities of 65 and 200~fb for $^{50}$Ti+$^{249}$Bk and
$^{50}$Ti+$^{249}$Cf, respectively. The midtarget beam energy of
$E_{\mathrm{lab}}=281.5$~MeV corresponds approximately to $E_{\mathrm{c.m.}}=234.4$~MeV.
At this energy, the calculated $3n$ and $4n$ cross sections are 2.71 and 9.85~fb for
$^{50}$Ti+$^{249}$Bk, and 40.672 and 0.90~fb for $^{50}$Ti+$^{249}$Cf. Their respective sums,
12.56 and 41.572~fb, are below the reported one-event sensitivities. These predicted contributions
are therefore compatible with the experimental non-observation under the assumed decay and detection
conditions. This comparison concerns the $3n$ and $4n$ channels at the
midtarget energy. A full event-yield assessment would also require accounting for any other contributing channels,
averaging over the target energy interval, and incorporating the corresponding detection efficiencies.}


\section{\label{Section4}SUMMARY}

\rev{An analytical parametrization of the complete-fusion probability $P_{\mathrm{CN}}$ has been developed using the geometrical descriptor $S_{rB}=B_{\mathrm{qf}}\Delta r$, which combines the depth and radial extent of the entrance-channel potential pocket. The same functional form is retained for cold- and hot-fusion reactions, with separate parameter sets calibrated to fusion probabilities extracted from measured evaporation-residue cross sections using the adopted capture and survival calculations. The calculated excitation functions provide a satisfactory overall description of the experimental data for the calibration systems and for additional reactions evaluated without reaction-specific parameter adjustment. The hot-fusion parameter set is further applied without readjustment to reactions leading to elements $Z=119$ and $120$. Among the reactions studied for $Z=119$, $^{54}$Cr+$^{243}$Am gives the largest predicted $3n$ peak ($81.62$~fb at $E_{\mathrm{c.m.}}=238.3$~MeV), followed by $^{50}$Ti+$^{247}$Bk ($69.03$~fb at $224.4$~MeV) and $^{50}$Ti+$^{249}$Bk ($60.60$~fb at $222.2$~MeV).
For $Z=120$, the $3n$ peaks are $158.39$~fb at $227.3$~MeV for $^{50}$Ti+$^{249}$Cf and $188.27$~fb at $224.7$~MeV for $^{50}$Ti+$^{251}$Cf. At $E_{\mathrm{c.m.}}=234.4$~MeV, approximately corresponding to the midtarget beam energy of the experimental search in Ref.~\cite{RN396}, the calculated sums of the $3n$ and $4n$ cross sections are 12.56~fb for $^{50}$Ti+$^{249}$Bk and 41.572~fb for $^{50}$Ti+$^{249}$Cf. These contributions are below the respective one-event sensitivities of 65 and 200~fb and are compatible with the experimental non-observation under the assumed decay and detection conditions. This comparison does not constitute an independent validation of the predicted excitation functions.}

\nocite{*}
\bibliographystyle{apsrev4-2}
\bibliography{Fusion-Probability}

\begin{thebibliography}{100}%
\makeatletter
\providecommand \@ifxundefined [1]{%
 \@ifx{#1\undefined}
}%
\providecommand \@ifnum [1]{%
 \ifnum #1\expandafter \@firstoftwo
 \else \expandafter \@secondoftwo
 \fi
}%
\providecommand \@ifx [1]{%
 \ifx #1\expandafter \@firstoftwo
 \else \expandafter \@secondoftwo
 \fi
}%
\providecommand \natexlab [1]{#1}%
\providecommand \enquote  [1]{``#1''}%
\providecommand \bibnamefont  [1]{#1}%
\providecommand \bibfnamefont [1]{#1}%
\providecommand \citenamefont [1]{#1}%
\providecommand \href@noop [0]{\@secondoftwo}%
\providecommand \href [0]{\begingroup \@sanitize@url \@href}%
\providecommand \@href[1]{\@@startlink{#1}\@@href}%
\providecommand \@@href[1]{\endgroup#1\@@endlink}%
\providecommand \@sanitize@url [0]{\catcode `\\12\catcode `\$12\catcode
  `\&12\catcode `\#12\catcode `\^12\catcode `\_12\catcode `\%12\relax}%
\providecommand \@@startlink[1]{}%
\providecommand \@@endlink[0]{}%
\providecommand \url  [0]{\begingroup\@sanitize@url \@url }%
\providecommand \@url [1]{\endgroup\@href {#1}{\urlprefix }}%
\providecommand \urlprefix  [0]{URL }%
\providecommand \Eprint [0]{\href }%
\providecommand \doibase [0]{https://doi.org/}%
\providecommand \selectlanguage [0]{\@gobble}%
\providecommand \bibinfo  [0]{\@secondoftwo}%
\providecommand \bibfield  [0]{\@secondoftwo}%
\providecommand \translation [1]{[#1]}%
\providecommand \BibitemOpen [0]{}%
\providecommand \bibitemStop [0]{}%
\providecommand \bibitemNoStop [0]{.\EOS\space}%
\providecommand \EOS [0]{\spacefactor3000\relax}%
\providecommand \BibitemShut  [1]{\csname bibitem#1\endcsname}%
\let\auto@bib@innerbib\@empty
\bibitem [{\citenamefont {Stoyer}(2006)}]{RN532}%
  \BibitemOpen
  \bibfield  {author} {\bibinfo {author} {\bibfnamefont {M.~A.}\ \bibnamefont
  {Stoyer}},\ }\href {https://doi.org/10.1038/442876a} {\bibfield  {journal}
  {\bibinfo  {journal} {Nature}\ }\textbf {\bibinfo {volume} {442}},\ \bibinfo
  {pages} {876–877} (\bibinfo {year} {2006})}\BibitemShut {NoStop}%
\bibitem [{\citenamefont {Adamian}\ \emph {et~al.}(1998)\citenamefont
  {Adamian}, \citenamefont {Antonenko}, \citenamefont {Scheid},\ and\
  \citenamefont {Volkov}}]{RN455}%
  \BibitemOpen
  \bibfield  {author} {\bibinfo {author} {\bibfnamefont {G.~G.}\ \bibnamefont
  {Adamian}}, \bibinfo {author} {\bibfnamefont {N.~V.}\ \bibnamefont
  {Antonenko}}, \bibinfo {author} {\bibfnamefont {W.}~\bibnamefont {Scheid}},\
  and\ \bibinfo {author} {\bibfnamefont {V.~V.}\ \bibnamefont {Volkov}},\
  }\href {https://doi.org/https://doi.org/10.1016/S0375-9474(98)00124-9}
  {\bibfield  {journal} {\bibinfo  {journal} {Nuclear Physics A}\ }\textbf
  {\bibinfo {volume} {633}},\ \bibinfo {pages} {409–420} (\bibinfo {year}
  {1998})}\BibitemShut {NoStop}%
\bibitem [{\citenamefont {Adamian}\ \emph {et~al.}(2000)\citenamefont
  {Adamian}, \citenamefont {Antonenko},\ and\ \citenamefont {Scheid}}]{RN456}%
  \BibitemOpen
  \bibfield  {author} {\bibinfo {author} {\bibfnamefont {G.~G.}\ \bibnamefont
  {Adamian}}, \bibinfo {author} {\bibfnamefont {N.~V.}\ \bibnamefont
  {Antonenko}},\ and\ \bibinfo {author} {\bibfnamefont {W.}~\bibnamefont
  {Scheid}},\ }\href
  {https://doi.org/https://doi.org/10.1016/S0375-9474(00)00317-1} {\bibfield
  {journal} {\bibinfo  {journal} {Nuclear Physics A}\ }\textbf {\bibinfo
  {volume} {678}},\ \bibinfo {pages} {24–38} (\bibinfo {year}
  {2000})}\BibitemShut {NoStop}%
\bibitem [{\citenamefont {Adamian}\ \emph {et~al.}(2009)\citenamefont
  {Adamian}, \citenamefont {Antonenko},\ and\ \citenamefont {Scheid}}]{RN457}%
  \BibitemOpen
  \bibfield  {author} {\bibinfo {author} {\bibfnamefont {G.~G.}\ \bibnamefont
  {Adamian}}, \bibinfo {author} {\bibfnamefont {N.~V.}\ \bibnamefont
  {Antonenko}},\ and\ \bibinfo {author} {\bibfnamefont {W.}~\bibnamefont
  {Scheid}},\ }\href {https://doi.org/10.1140/epja/i2009-10795-4} {\bibfield
  {journal} {\bibinfo  {journal} {The European Physical Journal A}\ }\textbf
  {\bibinfo {volume} {41}},\ \bibinfo {pages} {235–241} (\bibinfo {year}
  {2009})}\BibitemShut {NoStop}%
\bibitem [{\citenamefont {Adamian}\ \emph {et~al.}(2003)\citenamefont
  {Adamian}, \citenamefont {Antonenko},\ and\ \citenamefont {Scheid}}]{RN569}%
  \BibitemOpen
  \bibfield  {author} {\bibinfo {author} {\bibfnamefont {G.~G.}\ \bibnamefont
  {Adamian}}, \bibinfo {author} {\bibfnamefont {N.~V.}\ \bibnamefont
  {Antonenko}},\ and\ \bibinfo {author} {\bibfnamefont {W.}~\bibnamefont
  {Scheid}},\ }\href {https://doi.org/10.1103/PhysRevC.68.034601} {\bibfield
  {journal} {\bibinfo  {journal} {Physical Review C}\ }\textbf {\bibinfo
  {volume} {68}},\ \bibinfo {pages} {034601} (\bibinfo {year} {2003})},\
  \bibinfo {note} {pRC}\BibitemShut {NoStop}%
\bibitem [{\citenamefont {Adamian}\ \emph {et~al.}(2011)\citenamefont
  {Adamian}, \citenamefont {Antonenko},\ and\ \citenamefont {Scheid}}]{RN579}%
  \BibitemOpen
  \bibfield  {author} {\bibinfo {author} {\bibfnamefont {G.~G.}\ \bibnamefont
  {Adamian}}, \bibinfo {author} {\bibfnamefont {N.~V.}\ \bibnamefont
  {Antonenko}},\ and\ \bibinfo {author} {\bibfnamefont {W.}~\bibnamefont
  {Scheid}},\ }\href {https://doi.org/10.1088/1742-6596/322/1/012009}
  {\bibfield  {journal} {\bibinfo  {journal} {Journal of Physics: Conference
  Series}\ }\textbf {\bibinfo {volume} {322}},\ \bibinfo {pages} {012009}
  (\bibinfo {year} {2011})}\BibitemShut {NoStop}%
\bibitem [{\citenamefont {Ansari}\ and\ \citenamefont
  {Ghahramany}(2017)}]{RN603}%
  \BibitemOpen
  \bibfield  {author} {\bibinfo {author} {\bibfnamefont {A.}~\bibnamefont
  {Ansari}}\ and\ \bibinfo {author} {\bibfnamefont {N.}~\bibnamefont
  {Ghahramany}},\ }\href {https://doi.org/10.1142/s0218301317500501} {\bibfield
   {journal} {\bibinfo  {journal} {International Journal of Modern Physics E}\
  }\textbf {\bibinfo {volume} {26}},\ \bibinfo {pages} {1750050} (\bibinfo
  {year} {2017})}\BibitemShut {NoStop}%
\bibitem [{\citenamefont {Zhu}\ \emph {et~al.}(2016)\citenamefont {Zhu},
  \citenamefont {Su},\ and\ \citenamefont {Zhang}}]{RN178}%
  \BibitemOpen
  \bibfield  {author} {\bibinfo {author} {\bibfnamefont {L.}~\bibnamefont
  {Zhu}}, \bibinfo {author} {\bibfnamefont {J.}~\bibnamefont {Su}},\ and\
  \bibinfo {author} {\bibfnamefont {F.-S.}\ \bibnamefont {Zhang}},\ }\href
  {https://doi.org/10.1103/PhysRevC.93.064610} {\bibfield  {journal} {\bibinfo
  {journal} {Physical Review C}\ }\textbf {\bibinfo {volume} {93}},\ \bibinfo
  {pages} {064610} (\bibinfo {year} {2016})},\ \bibinfo {note}
  {pRC}\BibitemShut {NoStop}%
\bibitem [{\citenamefont {Zagrebaev}\ \emph {et~al.}(2001)\citenamefont
  {Zagrebaev}, \citenamefont {Aritomo}, \citenamefont {Itkis}, \citenamefont
  {Oganessian},\ and\ \citenamefont {Ohta}}]{RN605}%
  \BibitemOpen
  \bibfield  {author} {\bibinfo {author} {\bibfnamefont {V.~I.}\ \bibnamefont
  {Zagrebaev}}, \bibinfo {author} {\bibfnamefont {Y.}~\bibnamefont {Aritomo}},
  \bibinfo {author} {\bibfnamefont {M.~G.}\ \bibnamefont {Itkis}}, \bibinfo
  {author} {\bibfnamefont {Y.~T.}\ \bibnamefont {Oganessian}},\ and\ \bibinfo
  {author} {\bibfnamefont {M.}~\bibnamefont {Ohta}},\ }\href
  {https://doi.org/10.1103/PhysRevC.65.014607} {\bibfield  {journal} {\bibinfo
  {journal} {Physical Review C}\ }\textbf {\bibinfo {volume} {65}},\ \bibinfo
  {pages} {014607} (\bibinfo {year} {2001})},\ \bibinfo {note}
  {pRC}\BibitemShut {NoStop}%
\bibitem [{\citenamefont {Bao}\ \emph {et~al.}(2015)\citenamefont {Bao},
  \citenamefont {Gao}, \citenamefont {Li},\ and\ \citenamefont
  {Zhang}}]{RN338}%
  \BibitemOpen
  \bibfield  {author} {\bibinfo {author} {\bibfnamefont {X.~J.}\ \bibnamefont
  {Bao}}, \bibinfo {author} {\bibfnamefont {Y.}~\bibnamefont {Gao}}, \bibinfo
  {author} {\bibfnamefont {J.~Q.}\ \bibnamefont {Li}},\ and\ \bibinfo {author}
  {\bibfnamefont {H.~F.}\ \bibnamefont {Zhang}},\ }\href
  {https://doi.org/10.1103/PhysRevC.91.011603} {\bibfield  {journal} {\bibinfo
  {journal} {Physical Review C}\ }\textbf {\bibinfo {volume} {91}},\ \bibinfo
  {pages} {011603} (\bibinfo {year} {2015})},\ \bibinfo {note}
  {pRC}\BibitemShut {NoStop}%
\bibitem [{\citenamefont {Liu}\ and\ \citenamefont {Bao}(2013)}]{RN343}%
  \BibitemOpen
  \bibfield  {author} {\bibinfo {author} {\bibfnamefont {Z.-H.}\ \bibnamefont
  {Liu}}\ and\ \bibinfo {author} {\bibfnamefont {J.-D.}\ \bibnamefont {Bao}},\
  }\href {https://doi.org/10.1103/PhysRevC.87.034616} {\bibfield  {journal}
  {\bibinfo  {journal} {Physical Review C}\ }\textbf {\bibinfo {volume} {87}},\
  \bibinfo {pages} {034616} (\bibinfo {year} {2013})},\ \bibinfo {note}
  {pRC}\BibitemShut {NoStop}%
\bibitem [{\citenamefont {Nasirov}\ \emph
  {et~al.}(2011{\natexlab{a}})\citenamefont {Nasirov}, \citenamefont
  {Mandaglio}, \citenamefont {Giardina}, \citenamefont {Sobiczewski},\ and\
  \citenamefont {Muminov}}]{RN344}%
  \BibitemOpen
  \bibfield  {author} {\bibinfo {author} {\bibfnamefont {A.~K.}\ \bibnamefont
  {Nasirov}}, \bibinfo {author} {\bibfnamefont {G.}~\bibnamefont {Mandaglio}},
  \bibinfo {author} {\bibfnamefont {G.}~\bibnamefont {Giardina}}, \bibinfo
  {author} {\bibfnamefont {A.}~\bibnamefont {Sobiczewski}},\ and\ \bibinfo
  {author} {\bibfnamefont {A.~I.}\ \bibnamefont {Muminov}},\ }\href
  {https://doi.org/10.1103/PhysRevC.84.044612} {\bibfield  {journal} {\bibinfo
  {journal} {Physical Review C}\ }\textbf {\bibinfo {volume} {84}},\ \bibinfo
  {pages} {044612} (\bibinfo {year} {2011}{\natexlab{a}})},\ \bibinfo {note}
  {pRC}\BibitemShut {NoStop}%
\bibitem [{\citenamefont {Lv}\ \emph {et~al.}(2021)\citenamefont {Lv},
  \citenamefont {Yue}, \citenamefont {Zhao},\ and\ \citenamefont
  {Wang}}]{RN354}%
  \BibitemOpen
  \bibfield  {author} {\bibinfo {author} {\bibfnamefont {X.-J.}\ \bibnamefont
  {Lv}}, \bibinfo {author} {\bibfnamefont {Z.-Y.}\ \bibnamefont {Yue}},
  \bibinfo {author} {\bibfnamefont {W.-J.}\ \bibnamefont {Zhao}},\ and\
  \bibinfo {author} {\bibfnamefont {B.}~\bibnamefont {Wang}},\ }\href
  {https://doi.org/10.1103/PhysRevC.103.064616} {\bibfield  {journal} {\bibinfo
   {journal} {Physical Review C}\ }\textbf {\bibinfo {volume} {103}},\ \bibinfo
  {pages} {064616} (\bibinfo {year} {2021})}\BibitemShut {NoStop}%
\bibitem [{\citenamefont {Liu}\ and\ \citenamefont
  {Bao}(2009{\natexlab{a}})}]{RN364}%
  \BibitemOpen
  \bibfield  {author} {\bibinfo {author} {\bibfnamefont {Z.~H.}\ \bibnamefont
  {Liu}}\ and\ \bibinfo {author} {\bibfnamefont {J.-D.}\ \bibnamefont {Bao}},\
  }\href {https://doi.org/10.1103/PhysRevC.80.054608} {\bibfield  {journal}
  {\bibinfo  {journal} {Physical Review C}\ }\textbf {\bibinfo {volume} {80}},\
  \bibinfo {pages} {054608} (\bibinfo {year} {2009}{\natexlab{a}})},\ \bibinfo
  {note} {pRC}\BibitemShut {NoStop}%
\bibitem [{\citenamefont {SIWEK-WILCZYŃSKA}\ \emph {et~al.}(2010)\citenamefont
  {SIWEK-WILCZYŃSKA}, \citenamefont {CAP},\ and\ \citenamefont
  {WILCZYŃSKI}}]{RN365}%
  \BibitemOpen
  \bibfield  {author} {\bibinfo {author} {\bibfnamefont {K.}~\bibnamefont
  {SIWEK-WILCZYŃSKA}}, \bibinfo {author} {\bibfnamefont {T.}~\bibnamefont
  {CAP}},\ and\ \bibinfo {author} {\bibfnamefont {J.}~\bibnamefont
  {WILCZYŃSKI}},\ }\href {https://doi.org/10.1142/s021830131001490x}
  {\bibfield  {journal} {\bibinfo  {journal} {International Journal of Modern
  Physics E}\ }\textbf {\bibinfo {volume} {19}},\ \bibinfo {pages} {500–507}
  (\bibinfo {year} {2010})}\BibitemShut {NoStop}%
\bibitem [{\citenamefont {GIARDINA}\ \emph {et~al.}(2010)\citenamefont
  {GIARDINA}, \citenamefont {FAZIO}, \citenamefont {MANDAGLIO}, \citenamefont
  {MANGANARO}, \citenamefont {NASIROV}, \citenamefont {ROMANIUK},\ and\
  \citenamefont {SACCÀ}}]{RN382}%
  \BibitemOpen
  \bibfield  {author} {\bibinfo {author} {\bibfnamefont {G.}~\bibnamefont
  {GIARDINA}}, \bibinfo {author} {\bibfnamefont {G.}~\bibnamefont {FAZIO}},
  \bibinfo {author} {\bibfnamefont {G.}~\bibnamefont {MANDAGLIO}}, \bibinfo
  {author} {\bibfnamefont {M.}~\bibnamefont {MANGANARO}}, \bibinfo {author}
  {\bibfnamefont {A.~K.}\ \bibnamefont {NASIROV}}, \bibinfo {author}
  {\bibfnamefont {M.~V.}\ \bibnamefont {ROMANIUK}},\ and\ \bibinfo {author}
  {\bibfnamefont {C.}~\bibnamefont {SACCÀ}},\ }\href
  {https://doi.org/10.1142/s0218301310015333} {\bibfield  {journal} {\bibinfo
  {journal} {International Journal of Modern Physics E}\ }\textbf {\bibinfo
  {volume} {19}},\ \bibinfo {pages} {882–893} (\bibinfo {year}
  {2010})}\BibitemShut {NoStop}%
\bibitem [{\citenamefont {Wang}\ \emph {et~al.}(2011)\citenamefont {Wang},
  \citenamefont {Tian},\ and\ \citenamefont {Scheid}}]{RN383}%
  \BibitemOpen
  \bibfield  {author} {\bibinfo {author} {\bibfnamefont {N.}~\bibnamefont
  {Wang}}, \bibinfo {author} {\bibfnamefont {J.}~\bibnamefont {Tian}},\ and\
  \bibinfo {author} {\bibfnamefont {W.}~\bibnamefont {Scheid}},\ }\href
  {https://doi.org/10.1103/PhysRevC.84.061601} {\bibfield  {journal} {\bibinfo
  {journal} {Physical Review C}\ }\textbf {\bibinfo {volume} {84}},\ \bibinfo
  {pages} {061601} (\bibinfo {year} {2011})},\ \bibinfo {note}
  {pRC}\BibitemShut {NoStop}%
\bibitem [{\citenamefont {Wang}\ \emph {et~al.}(2012)\citenamefont {Wang},
  \citenamefont {Zhao}, \citenamefont {Scheid},\ and\ \citenamefont
  {Zhou}}]{RN384}%
  \BibitemOpen
  \bibfield  {author} {\bibinfo {author} {\bibfnamefont {N.}~\bibnamefont
  {Wang}}, \bibinfo {author} {\bibfnamefont {E.-G.}\ \bibnamefont {Zhao}},
  \bibinfo {author} {\bibfnamefont {W.}~\bibnamefont {Scheid}},\ and\ \bibinfo
  {author} {\bibfnamefont {S.-G.}\ \bibnamefont {Zhou}},\ }\href
  {https://doi.org/10.1103/PhysRevC.85.041601} {\bibfield  {journal} {\bibinfo
  {journal} {Physical Review C}\ }\textbf {\bibinfo {volume} {85}},\ \bibinfo
  {pages} {041601} (\bibinfo {year} {2012})},\ \bibinfo {note}
  {pRC}\BibitemShut {NoStop}%
\bibitem [{\citenamefont {Gan}\ \emph {et~al.}(2011)\citenamefont {Gan},
  \citenamefont {Zhou}, \citenamefont {Huang}, \citenamefont {Feng},\ and\
  \citenamefont {Li}}]{RN389}%
  \BibitemOpen
  \bibfield  {author} {\bibinfo {author} {\bibfnamefont {Z.}~\bibnamefont
  {Gan}}, \bibinfo {author} {\bibfnamefont {X.}~\bibnamefont {Zhou}}, \bibinfo
  {author} {\bibfnamefont {M.}~\bibnamefont {Huang}}, \bibinfo {author}
  {\bibfnamefont {Z.}~\bibnamefont {Feng}},\ and\ \bibinfo {author}
  {\bibfnamefont {J.}~\bibnamefont {Li}},\ }\href
  {https://doi.org/10.1007/s11433-011-4436-4} {\bibfield  {journal} {\bibinfo
  {journal} {Sci. China Phys. Mech. Astron.}\ }\textbf {\bibinfo {volume}
  {54}},\ \bibinfo {pages} {61–66} (\bibinfo {year} {2011})}\BibitemShut
  {NoStop}%
\bibitem [{\citenamefont {Li}\ \emph {et~al.}(2018)\citenamefont {Li},
  \citenamefont {Li}, \citenamefont {Zhang}, \citenamefont {Li}, \citenamefont
  {Xu}, \citenamefont {Liu}, \citenamefont {Tsyganov},\ and\ \citenamefont
  {Zhang}}]{RN450}%
  \BibitemOpen
  \bibfield  {author} {\bibinfo {author} {\bibfnamefont {J.}~\bibnamefont
  {Li}}, \bibinfo {author} {\bibfnamefont {C.}~\bibnamefont {Li}}, \bibinfo
  {author} {\bibfnamefont {G.}~\bibnamefont {Zhang}}, \bibinfo {author}
  {\bibfnamefont {B.}~\bibnamefont {Li}}, \bibinfo {author} {\bibfnamefont
  {X.}~\bibnamefont {Xu}}, \bibinfo {author} {\bibfnamefont {Z.}~\bibnamefont
  {Liu}}, \bibinfo {author} {\bibfnamefont {Y.~S.}\ \bibnamefont {Tsyganov}},\
  and\ \bibinfo {author} {\bibfnamefont {F.-S.}\ \bibnamefont {Zhang}},\ }\href
  {https://doi.org/10.1103/PhysRevC.98.014626} {\bibfield  {journal} {\bibinfo
  {journal} {Physical Review C}\ }\textbf {\bibinfo {volume} {98}},\ \bibinfo
  {pages} {014626} (\bibinfo {year} {2018})},\ \bibinfo {note}
  {pRC}\BibitemShut {NoStop}%
\bibitem [{\citenamefont {Feng}\ \emph {et~al.}(2006)\citenamefont {Feng},
  \citenamefont {Jin}, \citenamefont {Fu},\ and\ \citenamefont {Li}}]{RN458}%
  \BibitemOpen
  \bibfield  {author} {\bibinfo {author} {\bibfnamefont {Z.-Q.}\ \bibnamefont
  {Feng}}, \bibinfo {author} {\bibfnamefont {G.-M.}\ \bibnamefont {Jin}},
  \bibinfo {author} {\bibfnamefont {F.}~\bibnamefont {Fu}},\ and\ \bibinfo
  {author} {\bibfnamefont {J.-Q.}\ \bibnamefont {Li}},\ }\href
  {https://doi.org/https://doi.org/10.1016/j.nuclphysa.2006.03.002} {\bibfield
  {journal} {\bibinfo  {journal} {Nuclear Physics A}\ }\textbf {\bibinfo
  {volume} {771}},\ \bibinfo {pages} {50–67} (\bibinfo {year}
  {2006})}\BibitemShut {NoStop}%
\bibitem [{\citenamefont {Liu}\ and\ \citenamefont
  {Bao}(2009{\natexlab{b}})}]{RN459}%
  \BibitemOpen
  \bibfield  {author} {\bibinfo {author} {\bibfnamefont {Z.~H.}\ \bibnamefont
  {Liu}}\ and\ \bibinfo {author} {\bibfnamefont {J.-D.}\ \bibnamefont {Bao}},\
  }\href {https://doi.org/10.1103/PhysRevC.80.034601} {\bibfield  {journal}
  {\bibinfo  {journal} {Physical Review C}\ }\textbf {\bibinfo {volume} {80}},\
  \bibinfo {pages} {034601} (\bibinfo {year} {2009}{\natexlab{b}})},\ \bibinfo
  {note} {pRC}\BibitemShut {NoStop}%
\bibitem [{\citenamefont {Ghahramany}\ and\ \citenamefont
  {Ansari}(2016)}]{RN461}%
  \BibitemOpen
  \bibfield  {author} {\bibinfo {author} {\bibfnamefont {N.}~\bibnamefont
  {Ghahramany}}\ and\ \bibinfo {author} {\bibfnamefont {A.}~\bibnamefont
  {Ansari}},\ }\href {https://doi.org/10.1140/epja/i2016-16287-6} {\bibfield
  {journal} {\bibinfo  {journal} {The European Physical Journal A}\ }\textbf
  {\bibinfo {volume} {52}},\ \bibinfo {pages} {287} (\bibinfo {year}
  {2016})}\BibitemShut {NoStop}%
\bibitem [{\citenamefont {Zagrebaev}\ and\ \citenamefont
  {Greiner}(2008)}]{RN464}%
  \BibitemOpen
  \bibfield  {author} {\bibinfo {author} {\bibfnamefont {V.}~\bibnamefont
  {Zagrebaev}}\ and\ \bibinfo {author} {\bibfnamefont {W.}~\bibnamefont
  {Greiner}},\ }\href {https://doi.org/10.1103/PhysRevC.78.034610} {\bibfield
  {journal} {\bibinfo  {journal} {Physical Review C}\ }\textbf {\bibinfo
  {volume} {78}},\ \bibinfo {pages} {034610} (\bibinfo {year} {2008})},\
  \bibinfo {note} {pRC}\BibitemShut {NoStop}%
\bibitem [{\citenamefont {Li}\ and\ \citenamefont {Zhang}(2023)}]{RN467}%
  \BibitemOpen
  \bibfield  {author} {\bibinfo {author} {\bibfnamefont {J.-X.}\ \bibnamefont
  {Li}}\ and\ \bibinfo {author} {\bibfnamefont {H.-F.}\ \bibnamefont {Zhang}},\
  }\href {https://doi.org/10.1103/PhysRevC.108.044604} {\bibfield  {journal}
  {\bibinfo  {journal} {Physical Review C}\ }\textbf {\bibinfo {volume}
  {108}},\ \bibinfo {pages} {044604} (\bibinfo {year} {2023})},\ \bibinfo
  {note} {pRC}\BibitemShut {NoStop}%
\bibitem [{\citenamefont {Niu}\ \emph {et~al.}(2021)\citenamefont {Niu},
  \citenamefont {Chen},\ and\ \citenamefont {Feng}}]{RN471}%
  \BibitemOpen
  \bibfield  {author} {\bibinfo {author} {\bibfnamefont {F.}~\bibnamefont
  {Niu}}, \bibinfo {author} {\bibfnamefont {P.-H.}\ \bibnamefont {Chen}},\ and\
  \bibinfo {author} {\bibfnamefont {Z.-Q.}\ \bibnamefont {Feng}},\ }\href
  {https://doi.org/10.1007/s41365-021-00946-3} {\bibfield  {journal} {\bibinfo
  {journal} {Nuclear Science and Techniques}\ }\textbf {\bibinfo {volume}
  {32}},\ \bibinfo {pages} {103} (\bibinfo {year} {2021})}\BibitemShut
  {NoStop}%
\bibitem [{\citenamefont {Zargini}\ and\ \citenamefont
  {Seyyedi}(2023)}]{RN491}%
  \BibitemOpen
  \bibfield  {author} {\bibinfo {author} {\bibfnamefont {R.}~\bibnamefont
  {Zargini}}\ and\ \bibinfo {author} {\bibfnamefont {S.~A.}\ \bibnamefont
  {Seyyedi}},\ }\href {https://doi.org/10.1103/PhysRevC.108.034606} {\bibfield
  {journal} {\bibinfo  {journal} {Physical Review C}\ }\textbf {\bibinfo
  {volume} {108}},\ \bibinfo {pages} {034606} (\bibinfo {year} {2023})},\
  \bibinfo {note} {pRC}\BibitemShut {NoStop}%
\bibitem [{\citenamefont {Zargini}\ and\ \citenamefont
  {Seyyedi}(2025)}]{RN567}%
  \BibitemOpen
  \bibfield  {author} {\bibinfo {author} {\bibfnamefont {R.}~\bibnamefont
  {Zargini}}\ and\ \bibinfo {author} {\bibfnamefont {S.~A.}\ \bibnamefont
  {Seyyedi}},\ }\href {https://doi.org/10.1103/PhysRevC.111.034603} {\bibfield
  {journal} {\bibinfo  {journal} {Physical Review C}\ }\textbf {\bibinfo
  {volume} {111}},\ \bibinfo {pages} {034603} (\bibinfo {year} {2025})},\
  \bibinfo {note} {pRC}\BibitemShut {NoStop}%
\bibitem [{\citenamefont {Moradi}\ \emph {et~al.}(2025)\citenamefont {Moradi},
  \citenamefont {Seyyedi},\ and\ \citenamefont {Zargini}}]{RN568}%
  \BibitemOpen
  \bibfield  {author} {\bibinfo {author} {\bibfnamefont {A.}~\bibnamefont
  {Moradi}}, \bibinfo {author} {\bibfnamefont {S.~A.}\ \bibnamefont
  {Seyyedi}},\ and\ \bibinfo {author} {\bibfnamefont {R.}~\bibnamefont
  {Zargini}},\ }\href {https://doi.org/10.1142/s0218301325500053} {\bibfield
  {journal} {\bibinfo  {journal} {International Journal of Modern Physics E}\
  }\textbf {\bibinfo {volume} {34}},\ \bibinfo {pages} {2550005} (\bibinfo
  {year} {2025})}\BibitemShut {NoStop}%
\bibitem [{\citenamefont {Zhang}\ \emph {et~al.}(2024)\citenamefont {Zhang},
  \citenamefont {Zhang}, \citenamefont {Zou}, \citenamefont {Wang},
  \citenamefont {Zhu},\ and\ \citenamefont {Zhang}}]{RN521}%
  \BibitemOpen
  \bibfield  {author} {\bibinfo {author} {\bibfnamefont {M.-H.}\ \bibnamefont
  {Zhang}}, \bibinfo {author} {\bibfnamefont {Y.-H.}\ \bibnamefont {Zhang}},
  \bibinfo {author} {\bibfnamefont {Y.}~\bibnamefont {Zou}}, \bibinfo {author}
  {\bibfnamefont {C.}~\bibnamefont {Wang}}, \bibinfo {author} {\bibfnamefont
  {L.}~\bibnamefont {Zhu}},\ and\ \bibinfo {author} {\bibfnamefont {F.-S.}\
  \bibnamefont {Zhang}},\ }\href {https://doi.org/10.1103/PhysRevC.109.014622}
  {\bibfield  {journal} {\bibinfo  {journal} {Physical Review C}\ }\textbf
  {\bibinfo {volume} {109}},\ \bibinfo {pages} {014622} (\bibinfo {year}
  {2024})},\ \bibinfo {note} {pRC}\BibitemShut {NoStop}%
\bibitem [{\citenamefont {Loveland}(2007)}]{RN528}%
  \BibitemOpen
  \bibfield  {author} {\bibinfo {author} {\bibfnamefont {W.}~\bibnamefont
  {Loveland}},\ }\href {https://doi.org/10.1103/PhysRevC.76.014612} {\bibfield
  {journal} {\bibinfo  {journal} {Physical Review C}\ }\textbf {\bibinfo
  {volume} {76}},\ \bibinfo {pages} {014612} (\bibinfo {year}
  {2007})}\BibitemShut {NoStop}%
\bibitem [{\citenamefont {Denisov}(2024)}]{RN541}%
  \BibitemOpen
  \bibfield  {author} {\bibinfo {author} {\bibfnamefont {V.~Y.}\ \bibnamefont
  {Denisov}},\ }\href {https://doi.org/10.1103/PhysRevC.109.044618} {\bibfield
  {journal} {\bibinfo  {journal} {Physical Review C}\ }\textbf {\bibinfo
  {volume} {109}},\ \bibinfo {pages} {044618} (\bibinfo {year} {2024})},\
  \bibinfo {note} {pRC}\BibitemShut {NoStop}%
\bibitem [{\citenamefont {Zhu}(2023)}]{RN562}%
  \BibitemOpen
  \bibfield  {author} {\bibinfo {author} {\bibfnamefont {L.}~\bibnamefont
  {Zhu}},\ }\href {https://doi.org/10.1103/PhysRevResearch.5.L022030}
  {\bibfield  {journal} {\bibinfo  {journal} {Physical Review Research}\
  }\textbf {\bibinfo {volume} {5}},\ \bibinfo {pages} {L022030} (\bibinfo
  {year} {2023})},\ \bibinfo {note} {pRRESEARCH}\BibitemShut {NoStop}%
\bibitem [{\citenamefont {Zhu}\ and\ \citenamefont {Su}(2021)}]{RN563}%
  \BibitemOpen
  \bibfield  {author} {\bibinfo {author} {\bibfnamefont {L.}~\bibnamefont
  {Zhu}}\ and\ \bibinfo {author} {\bibfnamefont {J.}~\bibnamefont {Su}},\
  }\href {https://doi.org/10.1103/PhysRevC.104.044606} {\bibfield  {journal}
  {\bibinfo  {journal} {Physical Review C}\ }\textbf {\bibinfo {volume}
  {104}},\ \bibinfo {pages} {044606} (\bibinfo {year} {2021})},\ \bibinfo
  {note} {pRC}\BibitemShut {NoStop}%
\bibitem [{\citenamefont {Zhu}\ \emph {et~al.}(2014)\citenamefont {Zhu},
  \citenamefont {Xie},\ and\ \citenamefont {Zhang}}]{RN564}%
  \BibitemOpen
  \bibfield  {author} {\bibinfo {author} {\bibfnamefont {L.}~\bibnamefont
  {Zhu}}, \bibinfo {author} {\bibfnamefont {W.-J.}\ \bibnamefont {Xie}},\ and\
  \bibinfo {author} {\bibfnamefont {F.-S.}\ \bibnamefont {Zhang}},\ }\href
  {https://doi.org/10.1103/PhysRevC.89.024615} {\bibfield  {journal} {\bibinfo
  {journal} {Physical Review C}\ }\textbf {\bibinfo {volume} {89}},\ \bibinfo
  {pages} {024615} (\bibinfo {year} {2014})},\ \bibinfo {note}
  {pRC}\BibitemShut {NoStop}%
\bibitem [{\citenamefont {Denisov}\ and\ \citenamefont
  {Nörenberg}(2002)}]{RN587}%
  \BibitemOpen
  \bibfield  {author} {\bibinfo {author} {\bibfnamefont {V.~Y.}\ \bibnamefont
  {Denisov}}\ and\ \bibinfo {author} {\bibfnamefont {W.}~\bibnamefont
  {Nörenberg}},\ }\href {https://doi.org/10.1140/epja/i2002-10039-3}
  {\bibfield  {journal} {\bibinfo  {journal} {Eur. Phys. J. A}\ }\textbf
  {\bibinfo {volume} {15}},\ \bibinfo {pages} {375–388} (\bibinfo {year}
  {2002})}\BibitemShut {NoStop}%
\bibitem [{\citenamefont {Li}\ \emph {et~al.}(2025)\citenamefont {Li},
  \citenamefont {Luo}, \citenamefont {Li}, \citenamefont {Zhang}, \citenamefont
  {Tian}, \citenamefont {Wang}, \citenamefont {Duan},\ and\ \citenamefont
  {Zhang}}]{RN590}%
  \BibitemOpen
  \bibfield  {author} {\bibinfo {author} {\bibfnamefont {C.}~\bibnamefont
  {Li}}, \bibinfo {author} {\bibfnamefont {X.}~\bibnamefont {Luo}}, \bibinfo
  {author} {\bibfnamefont {T.}~\bibnamefont {Li}}, \bibinfo {author}
  {\bibfnamefont {X.-R.}\ \bibnamefont {Zhang}}, \bibinfo {author}
  {\bibfnamefont {J.}~\bibnamefont {Tian}}, \bibinfo {author} {\bibfnamefont
  {N.}~\bibnamefont {Wang}}, \bibinfo {author} {\bibfnamefont {H.-X.}\
  \bibnamefont {Duan}},\ and\ \bibinfo {author} {\bibfnamefont {F.-S.}\
  \bibnamefont {Zhang}},\ }\href {https://doi.org/10.1103/rf54-ph2m} {\bibfield
   {journal} {\bibinfo  {journal} {Physical Review C}\ }\textbf {\bibinfo
  {volume} {112}},\ \bibinfo {pages} {034601} (\bibinfo {year} {2025})},\
  \bibinfo {note} {pRC}\BibitemShut {NoStop}%
\bibitem [{\citenamefont {Pore}\ \emph {et~al.}(2024)\citenamefont {Pore},
  \citenamefont {Younes}, \citenamefont {Gates}, \citenamefont {Robledo},
  \citenamefont {Garcia}, \citenamefont {Orford}, \citenamefont {Crawford},
  \citenamefont {Fallon}, \citenamefont {Gooding}, \citenamefont
  {Kireeff~Covo}, \citenamefont {McCarthy},\ and\ \citenamefont
  {Stoyer}}]{RN591}%
  \BibitemOpen
  \bibfield  {author} {\bibinfo {author} {\bibfnamefont {J.~L.}\ \bibnamefont
  {Pore}}, \bibinfo {author} {\bibfnamefont {W.}~\bibnamefont {Younes}},
  \bibinfo {author} {\bibfnamefont {J.~M.}\ \bibnamefont {Gates}}, \bibinfo
  {author} {\bibfnamefont {L.~M.}\ \bibnamefont {Robledo}}, \bibinfo {author}
  {\bibfnamefont {F.~H.}\ \bibnamefont {Garcia}}, \bibinfo {author}
  {\bibfnamefont {R.}~\bibnamefont {Orford}}, \bibinfo {author} {\bibfnamefont
  {H.~L.}\ \bibnamefont {Crawford}}, \bibinfo {author} {\bibfnamefont
  {P.}~\bibnamefont {Fallon}}, \bibinfo {author} {\bibfnamefont {J.~A.}\
  \bibnamefont {Gooding}}, \bibinfo {author} {\bibfnamefont {M.}~\bibnamefont
  {Kireeff~Covo}}, \bibinfo {author} {\bibfnamefont {M.}~\bibnamefont
  {McCarthy}},\ and\ \bibinfo {author} {\bibfnamefont {M.~A.}\ \bibnamefont
  {Stoyer}},\ }\href {https://doi.org/10.1103/PhysRevC.110.L041301} {\bibfield
  {journal} {\bibinfo  {journal} {Physical Review C}\ }\textbf {\bibinfo
  {volume} {110}},\ \bibinfo {pages} {L041301} (\bibinfo {year} {2024})},\
  \bibinfo {note} {pRC}\BibitemShut {NoStop}%
\bibitem [{\citenamefont {Fang}\ \emph {et~al.}(2024)\citenamefont {Fang},
  \citenamefont {Gao}, \citenamefont {Zhang}, \citenamefont {Liao},
  \citenamefont {Yang}, \citenamefont {Su},\ and\ \citenamefont {Zhu}}]{RN592}%
  \BibitemOpen
  \bibfield  {author} {\bibinfo {author} {\bibfnamefont {Y.}~\bibnamefont
  {Fang}}, \bibinfo {author} {\bibfnamefont {Z.}~\bibnamefont {Gao}}, \bibinfo
  {author} {\bibfnamefont {Y.}~\bibnamefont {Zhang}}, \bibinfo {author}
  {\bibfnamefont {Z.}~\bibnamefont {Liao}}, \bibinfo {author} {\bibfnamefont
  {Y.}~\bibnamefont {Yang}}, \bibinfo {author} {\bibfnamefont {J.}~\bibnamefont
  {Su}},\ and\ \bibinfo {author} {\bibfnamefont {L.}~\bibnamefont {Zhu}},\
  }\href {https://doi.org/https://doi.org/10.1016/j.physletb.2024.139069}
  {\bibfield  {journal} {\bibinfo  {journal} {Physics Letters B}\ }\textbf
  {\bibinfo {volume} {858}},\ \bibinfo {pages} {139069} (\bibinfo {year}
  {2024})}\BibitemShut {NoStop}%
\bibitem [{\citenamefont {Li}\ \emph {et~al.}(2026)\citenamefont {Li},
  \citenamefont {Chen},\ and\ \citenamefont {Zhang}}]{RN593}%
  \BibitemOpen
  \bibfield  {author} {\bibinfo {author} {\bibfnamefont {J.-X.}\ \bibnamefont
  {Li}}, \bibinfo {author} {\bibfnamefont {F.-Y.}\ \bibnamefont {Chen}},\ and\
  \bibinfo {author} {\bibfnamefont {H.-F.}\ \bibnamefont {Zhang}},\ }\href
  {https://doi.org/10.1088/1674-1137/ae039d} {\bibfield  {journal} {\bibinfo
  {journal} {Chinese Physics C}\ }\textbf {\bibinfo {volume} {50}},\ \bibinfo
  {pages} {034102} (\bibinfo {year} {2026})}\BibitemShut {NoStop}%
\bibitem [{\citenamefont {Long}\ \emph {et~al.}(2025)\citenamefont {Long},
  \citenamefont {Li}, \citenamefont {Deng}, \citenamefont {Mu},\ and\
  \citenamefont {Zhang}}]{RN594}%
  \BibitemOpen
  \bibfield  {author} {\bibinfo {author} {\bibfnamefont {Y.}~\bibnamefont
  {Long}}, \bibinfo {author} {\bibfnamefont {S.}~\bibnamefont {Li}}, \bibinfo
  {author} {\bibfnamefont {J.-G.}\ \bibnamefont {Deng}}, \bibinfo {author}
  {\bibfnamefont {L.}~\bibnamefont {Mu}},\ and\ \bibinfo {author}
  {\bibfnamefont {H.-F.}\ \bibnamefont {Zhang}},\ }\href
  {https://doi.org/10.1103/2dp1-8h6g} {\bibfield  {journal} {\bibinfo
  {journal} {Physical Review C}\ }\textbf {\bibinfo {volume} {112}},\ \bibinfo
  {pages} {064310} (\bibinfo {year} {2025})},\ \bibinfo {note}
  {pRC}\BibitemShut {NoStop}%
\bibitem [{\citenamefont {Nhan~Hao}\ \emph {et~al.}(2019)\citenamefont
  {Nhan~Hao}, \citenamefont {Duy}, \citenamefont {Chae}, \citenamefont
  {Quang~Hung},\ and\ \citenamefont {Nhu~Le}}]{RN601}%
  \BibitemOpen
  \bibfield  {author} {\bibinfo {author} {\bibfnamefont {T.~V.}\ \bibnamefont
  {Nhan~Hao}}, \bibinfo {author} {\bibfnamefont {N.~N.}\ \bibnamefont {Duy}},
  \bibinfo {author} {\bibfnamefont {K.~Y.}\ \bibnamefont {Chae}}, \bibinfo
  {author} {\bibfnamefont {N.}~\bibnamefont {Quang~Hung}},\ and\ \bibinfo
  {author} {\bibfnamefont {N.}~\bibnamefont {Nhu~Le}},\ }\href
  {https://doi.org/10.1142/s0218301319500563} {\bibfield  {journal} {\bibinfo
  {journal} {International Journal of Modern Physics E}\ }\textbf {\bibinfo
  {volume} {28}},\ \bibinfo {pages} {1950056} (\bibinfo {year}
  {2019})}\BibitemShut {NoStop}%
\bibitem [{\citenamefont {Siwek-Wilczyńska}\ \emph {et~al.}(2012)\citenamefont
  {Siwek-Wilczyńska}, \citenamefont {Cap}, \citenamefont {Kowal},
  \citenamefont {Sobiczewski},\ and\ \citenamefont {Wilczyński}}]{RN355}%
  \BibitemOpen
  \bibfield  {author} {\bibinfo {author} {\bibfnamefont {K.}~\bibnamefont
  {Siwek-Wilczyńska}}, \bibinfo {author} {\bibfnamefont {T.}~\bibnamefont
  {Cap}}, \bibinfo {author} {\bibfnamefont {M.}~\bibnamefont {Kowal}}, \bibinfo
  {author} {\bibfnamefont {A.}~\bibnamefont {Sobiczewski}},\ and\ \bibinfo
  {author} {\bibfnamefont {J.}~\bibnamefont {Wilczyński}},\ }\href
  {https://doi.org/10.1103/PhysRevC.86.014611} {\bibfield  {journal} {\bibinfo
  {journal} {Physical Review C}\ }\textbf {\bibinfo {volume} {86}},\ \bibinfo
  {pages} {014611} (\bibinfo {year} {2012})},\ \bibinfo {note}
  {pRC}\BibitemShut {NoStop}%
\bibitem [{\citenamefont {Prokhorova}\ \emph {et~al.}(2008)\citenamefont
  {Prokhorova}, \citenamefont {Bogachev}, \citenamefont {Itkis}, \citenamefont
  {Itkis}, \citenamefont {Knyazheva}, \citenamefont {Kondratiev}, \citenamefont
  {Kozulin}, \citenamefont {Krupa}, \citenamefont {Oganessian}, \citenamefont
  {Pokrovsky}, \citenamefont {Pashkevich},\ and\ \citenamefont
  {Rusanov}}]{RN195}%
  \BibitemOpen
  \bibfield  {author} {\bibinfo {author} {\bibfnamefont {E.~V.}\ \bibnamefont
  {Prokhorova}}, \bibinfo {author} {\bibfnamefont {A.~A.}\ \bibnamefont
  {Bogachev}}, \bibinfo {author} {\bibfnamefont {M.~G.}\ \bibnamefont {Itkis}},
  \bibinfo {author} {\bibfnamefont {I.~M.}\ \bibnamefont {Itkis}}, \bibinfo
  {author} {\bibfnamefont {G.~N.}\ \bibnamefont {Knyazheva}}, \bibinfo {author}
  {\bibfnamefont {N.~A.}\ \bibnamefont {Kondratiev}}, \bibinfo {author}
  {\bibfnamefont {E.~M.}\ \bibnamefont {Kozulin}}, \bibinfo {author}
  {\bibfnamefont {L.}~\bibnamefont {Krupa}}, \bibinfo {author} {\bibfnamefont
  {Y.~T.}\ \bibnamefont {Oganessian}}, \bibinfo {author} {\bibfnamefont
  {I.~V.}\ \bibnamefont {Pokrovsky}}, \bibinfo {author} {\bibfnamefont {V.~V.}\
  \bibnamefont {Pashkevich}},\ and\ \bibinfo {author} {\bibfnamefont {A.~Y.}\
  \bibnamefont {Rusanov}},\ }\href
  {https://doi.org/https://doi.org/10.1016/j.nuclphysa.2008.01.016} {\bibfield
  {journal} {\bibinfo  {journal} {Nuclear Physics A}\ }\textbf {\bibinfo
  {volume} {802}},\ \bibinfo {pages} {45–66} (\bibinfo {year}
  {2008})}\BibitemShut {NoStop}%
\bibitem [{\citenamefont {Oganessian}\ \emph {et~al.}(2001)\citenamefont
  {Oganessian}, \citenamefont {Utyonkov}, \citenamefont {Lobanov},
  \citenamefont {Abdullin}, \citenamefont {Polyakov}, \citenamefont
  {Shirokovsky}, \citenamefont {Tsyganov}, \citenamefont {Mezentsev},
  \citenamefont {Iliev}, \citenamefont {Subbotin}, \citenamefont {Sukhov},
  \citenamefont {Subotic}, \citenamefont {Ivanov}, \citenamefont {Voinov},
  \citenamefont {Zagrebaev}, \citenamefont {Moody}, \citenamefont {Wild},
  \citenamefont {Stoyer}, \citenamefont {Stoyer},\ and\ \citenamefont
  {Lougheed}}]{RN573}%
  \BibitemOpen
  \bibfield  {author} {\bibinfo {author} {\bibfnamefont {Y.~T.}\ \bibnamefont
  {Oganessian}}, \bibinfo {author} {\bibfnamefont {V.~K.}\ \bibnamefont
  {Utyonkov}}, \bibinfo {author} {\bibfnamefont {Y.~V.}\ \bibnamefont
  {Lobanov}}, \bibinfo {author} {\bibfnamefont {F.~S.}\ \bibnamefont
  {Abdullin}}, \bibinfo {author} {\bibfnamefont {A.~N.}\ \bibnamefont
  {Polyakov}}, \bibinfo {author} {\bibfnamefont {I.~V.}\ \bibnamefont
  {Shirokovsky}}, \bibinfo {author} {\bibfnamefont {Y.~S.}\ \bibnamefont
  {Tsyganov}}, \bibinfo {author} {\bibfnamefont {A.~N.}\ \bibnamefont
  {Mezentsev}}, \bibinfo {author} {\bibfnamefont {S.}~\bibnamefont {Iliev}},
  \bibinfo {author} {\bibfnamefont {V.~G.}\ \bibnamefont {Subbotin}}, \bibinfo
  {author} {\bibfnamefont {A.~M.}\ \bibnamefont {Sukhov}}, \bibinfo {author}
  {\bibfnamefont {K.}~\bibnamefont {Subotic}}, \bibinfo {author} {\bibfnamefont
  {O.~V.}\ \bibnamefont {Ivanov}}, \bibinfo {author} {\bibfnamefont {A.~N.}\
  \bibnamefont {Voinov}}, \bibinfo {author} {\bibfnamefont {V.~I.}\
  \bibnamefont {Zagrebaev}}, \bibinfo {author} {\bibfnamefont {K.~J.}\
  \bibnamefont {Moody}}, \bibinfo {author} {\bibfnamefont {J.~F.}\ \bibnamefont
  {Wild}}, \bibinfo {author} {\bibfnamefont {N.~J.}\ \bibnamefont {Stoyer}},
  \bibinfo {author} {\bibfnamefont {M.~A.}\ \bibnamefont {Stoyer}},\ and\
  \bibinfo {author} {\bibfnamefont {R.~W.}\ \bibnamefont {Lougheed}},\ }\href
  {https://doi.org/10.1103/PhysRevC.64.054606} {\bibfield  {journal} {\bibinfo
  {journal} {Physical Review C}\ }\textbf {\bibinfo {volume} {64}},\ \bibinfo
  {pages} {054606} (\bibinfo {year} {2001})},\ \bibinfo {note}
  {pRC}\BibitemShut {NoStop}%
\bibitem [{\citenamefont {Morita}\ \emph
  {et~al.}(2004{\natexlab{a}})\citenamefont {Morita}, \citenamefont {Morimoto},
  \citenamefont {Kaji}, \citenamefont {Akiyama}, \citenamefont {Goto},
  \citenamefont {Haba}, \citenamefont {Ideguchi}, \citenamefont {Kanungo},
  \citenamefont {Katori}, \citenamefont {Koura}, \citenamefont {Kudo},
  \citenamefont {Ohnishi}, \citenamefont {Ozawa}, \citenamefont {Suda},
  \citenamefont {Sueki}, \citenamefont {Xu}, \citenamefont {Yamaguchi},
  \citenamefont {Yoneda}, \citenamefont {Yoshida},\ and\ \citenamefont
  {Zhao}}]{RN580}%
  \BibitemOpen
  \bibfield  {author} {\bibinfo {author} {\bibfnamefont {K.}~\bibnamefont
  {Morita}}, \bibinfo {author} {\bibfnamefont {K.}~\bibnamefont {Morimoto}},
  \bibinfo {author} {\bibfnamefont {D.}~\bibnamefont {Kaji}}, \bibinfo {author}
  {\bibfnamefont {T.}~\bibnamefont {Akiyama}}, \bibinfo {author} {\bibfnamefont
  {S.-i.}\ \bibnamefont {Goto}}, \bibinfo {author} {\bibfnamefont
  {H.}~\bibnamefont {Haba}}, \bibinfo {author} {\bibfnamefont {E.}~\bibnamefont
  {Ideguchi}}, \bibinfo {author} {\bibfnamefont {R.}~\bibnamefont {Kanungo}},
  \bibinfo {author} {\bibfnamefont {K.}~\bibnamefont {Katori}}, \bibinfo
  {author} {\bibfnamefont {H.}~\bibnamefont {Koura}}, \bibinfo {author}
  {\bibfnamefont {H.}~\bibnamefont {Kudo}}, \bibinfo {author} {\bibfnamefont
  {T.}~\bibnamefont {Ohnishi}}, \bibinfo {author} {\bibfnamefont
  {A.}~\bibnamefont {Ozawa}}, \bibinfo {author} {\bibfnamefont
  {T.}~\bibnamefont {Suda}}, \bibinfo {author} {\bibfnamefont {K.}~\bibnamefont
  {Sueki}}, \bibinfo {author} {\bibfnamefont {H.}~\bibnamefont {Xu}}, \bibinfo
  {author} {\bibfnamefont {T.}~\bibnamefont {Yamaguchi}}, \bibinfo {author}
  {\bibfnamefont {A.}~\bibnamefont {Yoneda}}, \bibinfo {author} {\bibfnamefont
  {A.}~\bibnamefont {Yoshida}},\ and\ \bibinfo {author} {\bibfnamefont
  {Y.}~\bibnamefont {Zhao}},\ }\href {https://doi.org/10.1143/JPSJ.73.2593}
  {\bibfield  {journal} {\bibinfo  {journal} {Journal of the Physical Society
  of Japan}\ }\textbf {\bibinfo {volume} {73}},\ \bibinfo {pages} {2593–2596}
  (\bibinfo {year} {2004}{\natexlab{a}})}\BibitemShut {NoStop}%
\bibitem [{\citenamefont {Pacheco}\ \emph {et~al.}(1992)\citenamefont
  {Pacheco}, \citenamefont {Fernández~Niello}, \citenamefont {DiGregorio},
  \citenamefont {di~Tada}, \citenamefont {Testoni}, \citenamefont {Chan},
  \citenamefont {Chávez}, \citenamefont {Gazes}, \citenamefont {Plagnol},\
  and\ \citenamefont {Stokstad}}]{RN191}%
  \BibitemOpen
  \bibfield  {author} {\bibinfo {author} {\bibfnamefont {A.~J.}\ \bibnamefont
  {Pacheco}}, \bibinfo {author} {\bibfnamefont {J.~O.}\ \bibnamefont
  {Fernández~Niello}}, \bibinfo {author} {\bibfnamefont {D.~E.}\ \bibnamefont
  {DiGregorio}}, \bibinfo {author} {\bibfnamefont {M.}~\bibnamefont {di~Tada}},
  \bibinfo {author} {\bibfnamefont {J.~E.}\ \bibnamefont {Testoni}}, \bibinfo
  {author} {\bibfnamefont {Y.}~\bibnamefont {Chan}}, \bibinfo {author}
  {\bibfnamefont {E.}~\bibnamefont {Chávez}}, \bibinfo {author} {\bibfnamefont
  {S.}~\bibnamefont {Gazes}}, \bibinfo {author} {\bibfnamefont
  {E.}~\bibnamefont {Plagnol}},\ and\ \bibinfo {author} {\bibfnamefont {R.~G.}\
  \bibnamefont {Stokstad}},\ }\href {https://doi.org/10.1103/PhysRevC.45.2861}
  {\bibfield  {journal} {\bibinfo  {journal} {Physical Review C}\ }\textbf
  {\bibinfo {volume} {45}},\ \bibinfo {pages} {2861–2869} (\bibinfo {year}
  {1992})},\ \bibinfo {note} {pRC}\BibitemShut {NoStop}%
\bibitem [{\citenamefont {Gäggeler}\ \emph {et~al.}(1989)\citenamefont
  {Gäggeler}, \citenamefont {Jost}, \citenamefont {Türler}, \citenamefont
  {Armbruster}, \citenamefont {Brüchle}, \citenamefont {Folger}, \citenamefont
  {Heßberger}, \citenamefont {Hofmann}, \citenamefont {Münzenberg},
  \citenamefont {Ninov}, \citenamefont {Reisdorf}, \citenamefont {Schädel},
  \citenamefont {Sümmerer}, \citenamefont {Kratz}, \citenamefont {Scherer},\
  and\ \citenamefont {Leino}}]{RN207}%
  \BibitemOpen
  \bibfield  {author} {\bibinfo {author} {\bibfnamefont {H.~W.}\ \bibnamefont
  {Gäggeler}}, \bibinfo {author} {\bibfnamefont {D.~T.}\ \bibnamefont {Jost}},
  \bibinfo {author} {\bibfnamefont {A.}~\bibnamefont {Türler}}, \bibinfo
  {author} {\bibfnamefont {P.}~\bibnamefont {Armbruster}}, \bibinfo {author}
  {\bibfnamefont {W.}~\bibnamefont {Brüchle}}, \bibinfo {author}
  {\bibfnamefont {H.}~\bibnamefont {Folger}}, \bibinfo {author} {\bibfnamefont
  {F.~P.}\ \bibnamefont {Heßberger}}, \bibinfo {author} {\bibfnamefont
  {S.}~\bibnamefont {Hofmann}}, \bibinfo {author} {\bibfnamefont
  {G.}~\bibnamefont {Münzenberg}}, \bibinfo {author} {\bibfnamefont
  {V.}~\bibnamefont {Ninov}}, \bibinfo {author} {\bibfnamefont
  {W.}~\bibnamefont {Reisdorf}}, \bibinfo {author} {\bibfnamefont
  {M.}~\bibnamefont {Schädel}}, \bibinfo {author} {\bibfnamefont
  {K.}~\bibnamefont {Sümmerer}}, \bibinfo {author} {\bibfnamefont {J.~V.}\
  \bibnamefont {Kratz}}, \bibinfo {author} {\bibfnamefont {U.}~\bibnamefont
  {Scherer}},\ and\ \bibinfo {author} {\bibfnamefont {M.~E.}\ \bibnamefont
  {Leino}},\ }\href
  {https://doi.org/https://doi.org/10.1016/0375-9474(89)90689-1} {\bibfield
  {journal} {\bibinfo  {journal} {Nuclear Physics A}\ }\textbf {\bibinfo
  {volume} {502}},\ \bibinfo {pages} {561–570} (\bibinfo {year}
  {1989})}\BibitemShut {NoStop}%
\bibitem [{\citenamefont {Heßberger}\ \emph {et~al.}(2001)\citenamefont
  {Heßberger}, \citenamefont {Hofmann}, \citenamefont {Ackermann},
  \citenamefont {Ninov}, \citenamefont {Leino}, \citenamefont {Münzenberg},
  \citenamefont {Saro}, \citenamefont {Lavrentev}, \citenamefont {Popeko},
  \citenamefont {Yeremin},\ and\ \citenamefont {Stodel}}]{RN576}%
  \BibitemOpen
  \bibfield  {author} {\bibinfo {author} {\bibfnamefont {F.~P.}\ \bibnamefont
  {Heßberger}}, \bibinfo {author} {\bibfnamefont {S.}~\bibnamefont {Hofmann}},
  \bibinfo {author} {\bibfnamefont {D.}~\bibnamefont {Ackermann}}, \bibinfo
  {author} {\bibfnamefont {V.}~\bibnamefont {Ninov}}, \bibinfo {author}
  {\bibfnamefont {M.}~\bibnamefont {Leino}}, \bibinfo {author} {\bibfnamefont
  {G.}~\bibnamefont {Münzenberg}}, \bibinfo {author} {\bibfnamefont
  {S.}~\bibnamefont {Saro}}, \bibinfo {author} {\bibfnamefont {A.}~\bibnamefont
  {Lavrentev}}, \bibinfo {author} {\bibfnamefont {A.~G.}\ \bibnamefont
  {Popeko}}, \bibinfo {author} {\bibfnamefont {A.~V.}\ \bibnamefont
  {Yeremin}},\ and\ \bibinfo {author} {\bibfnamefont {C.}~\bibnamefont
  {Stodel}},\ }\href {https://doi.org/10.1007/s100500170039} {\bibfield
  {journal} {\bibinfo  {journal} {Eur. Phys. J. A}\ }\textbf {\bibinfo {volume}
  {12}},\ \bibinfo {pages} {57–67} (\bibinfo {year} {2001})}\BibitemShut
  {NoStop}%
\bibitem [{\citenamefont {Hofmann}\ \emph {et~al.}(2004)\citenamefont
  {Hofmann}, \citenamefont {Heßberger}, \citenamefont {Ackermann},
  \citenamefont {Antalic}, \citenamefont {Cagarda}, \citenamefont {Kindler},
  \citenamefont {Kuusiniemi}, \citenamefont {Leino}, \citenamefont {Lommel},
  \citenamefont {Malyshev}, \citenamefont {Mann}, \citenamefont {Mu¨nzenberg},
  \citenamefont {Popeko}, \citenamefont {S´aro}, \citenamefont {Streicher},\
  and\ \citenamefont {Yeremin}}]{RN598}%
  \BibitemOpen
  \bibfield  {author} {\bibinfo {author} {\bibfnamefont {S.}~\bibnamefont
  {Hofmann}}, \bibinfo {author} {\bibfnamefont {F.~P.}\ \bibnamefont
  {Heßberger}}, \bibinfo {author} {\bibfnamefont {D.}~\bibnamefont
  {Ackermann}}, \bibinfo {author} {\bibfnamefont {S.}~\bibnamefont {Antalic}},
  \bibinfo {author} {\bibfnamefont {P.}~\bibnamefont {Cagarda}}, \bibinfo
  {author} {\bibfnamefont {B.}~\bibnamefont {Kindler}}, \bibinfo {author}
  {\bibfnamefont {P.}~\bibnamefont {Kuusiniemi}}, \bibinfo {author}
  {\bibfnamefont {M.}~\bibnamefont {Leino}}, \bibinfo {author} {\bibfnamefont
  {B.}~\bibnamefont {Lommel}}, \bibinfo {author} {\bibfnamefont {O.~N.}\
  \bibnamefont {Malyshev}}, \bibinfo {author} {\bibfnamefont {R.}~\bibnamefont
  {Mann}}, \bibinfo {author} {\bibfnamefont {G.}~\bibnamefont {Mu¨nzenberg}},
  \bibinfo {author} {\bibfnamefont {A.~G.}\ \bibnamefont {Popeko}}, \bibinfo
  {author} {\bibfnamefont {S.}~\bibnamefont {S´aro}}, \bibinfo {author}
  {\bibfnamefont {B.}~\bibnamefont {Streicher}},\ and\ \bibinfo {author}
  {\bibfnamefont {A.~V.}\ \bibnamefont {Yeremin}},\ }\href
  {https://doi.org/https://doi.org/10.1016/j.nuclphysa.2004.01.018} {\bibfield
  {journal} {\bibinfo  {journal} {Nuclear Physics A}\ }\textbf {\bibinfo
  {volume} {734}},\ \bibinfo {pages} {93–100} (\bibinfo {year}
  {2004})}\BibitemShut {NoStop}%
\bibitem [{\citenamefont {Münzenberg}\ \emph {et~al.}(1981)\citenamefont
  {Münzenberg}, \citenamefont {Hofmann}, \citenamefont {Heßberger},
  \citenamefont {Reisdorf}, \citenamefont {Schmidt}, \citenamefont {Schneider},
  \citenamefont {Armbruster}, \citenamefont {Sahm},\ and\ \citenamefont
  {Thuma}}]{RN599}%
  \BibitemOpen
  \bibfield  {author} {\bibinfo {author} {\bibfnamefont {G.}~\bibnamefont
  {Münzenberg}}, \bibinfo {author} {\bibfnamefont {S.}~\bibnamefont
  {Hofmann}}, \bibinfo {author} {\bibfnamefont {F.~P.}\ \bibnamefont
  {Heßberger}}, \bibinfo {author} {\bibfnamefont {W.}~\bibnamefont
  {Reisdorf}}, \bibinfo {author} {\bibfnamefont {K.~H.}\ \bibnamefont
  {Schmidt}}, \bibinfo {author} {\bibfnamefont {J.~H.~R.}\ \bibnamefont
  {Schneider}}, \bibinfo {author} {\bibfnamefont {P.}~\bibnamefont
  {Armbruster}}, \bibinfo {author} {\bibfnamefont {C.~C.}\ \bibnamefont
  {Sahm}},\ and\ \bibinfo {author} {\bibfnamefont {B.}~\bibnamefont {Thuma}},\
  }\href {https://doi.org/10.1007/BF01412623} {\bibfield  {journal} {\bibinfo
  {journal} {Zeitschrift für Physik A Atoms and Nuclei}\ }\textbf {\bibinfo
  {volume} {300}},\ \bibinfo {pages} {107–108} (\bibinfo {year}
  {1981})}\BibitemShut {NoStop}%
\bibitem [{\citenamefont {Münzenberg}\ \emph {et~al.}(1984)\citenamefont
  {Münzenberg}, \citenamefont {Reisdorf}, \citenamefont {Hofmann},
  \citenamefont {Agarwal}, \citenamefont {Heßberger}, \citenamefont
  {Poppensieker}, \citenamefont {Schneider}, \citenamefont {Schneider},
  \citenamefont {Schmidt}, \citenamefont {Schött}, \citenamefont {Armbruster},
  \citenamefont {Sahm},\ and\ \citenamefont {Vermeulen}}]{RN600}%
  \BibitemOpen
  \bibfield  {author} {\bibinfo {author} {\bibfnamefont {G.}~\bibnamefont
  {Münzenberg}}, \bibinfo {author} {\bibfnamefont {W.}~\bibnamefont
  {Reisdorf}}, \bibinfo {author} {\bibfnamefont {S.}~\bibnamefont {Hofmann}},
  \bibinfo {author} {\bibfnamefont {Y.~K.}\ \bibnamefont {Agarwal}}, \bibinfo
  {author} {\bibfnamefont {F.~P.}\ \bibnamefont {Heßberger}}, \bibinfo
  {author} {\bibfnamefont {K.}~\bibnamefont {Poppensieker}}, \bibinfo {author}
  {\bibfnamefont {J.~R.~H.}\ \bibnamefont {Schneider}}, \bibinfo {author}
  {\bibfnamefont {W.~F.~W.}\ \bibnamefont {Schneider}}, \bibinfo {author}
  {\bibfnamefont {K.~H.}\ \bibnamefont {Schmidt}}, \bibinfo {author}
  {\bibfnamefont {H.~J.}\ \bibnamefont {Schött}}, \bibinfo {author}
  {\bibfnamefont {P.}~\bibnamefont {Armbruster}}, \bibinfo {author}
  {\bibfnamefont {C.~C.}\ \bibnamefont {Sahm}},\ and\ \bibinfo {author}
  {\bibfnamefont {D.}~\bibnamefont {Vermeulen}},\ }\href
  {https://doi.org/10.1007/BF01419373} {\bibfield  {journal} {\bibinfo
  {journal} {Zeitschrift für Physik A Atoms and Nuclei}\ }\textbf {\bibinfo
  {volume} {315}},\ \bibinfo {pages} {145–158} (\bibinfo {year}
  {1984})}\BibitemShut {NoStop}%
\bibitem [{\citenamefont {Hofmann}\ \emph {et~al.}(1995)\citenamefont
  {Hofmann}, \citenamefont {Ninov}, \citenamefont {Heßberger}, \citenamefont
  {Armbruster}, \citenamefont {Folger}, \citenamefont {Münzenberg},
  \citenamefont {Schött}, \citenamefont {Popeko}, \citenamefont {Yeremin},
  \citenamefont {Andreyev}, \citenamefont {Saro}, \citenamefont {Janik},\ and\
  \citenamefont {Leino}}]{RN577}%
  \BibitemOpen
  \bibfield  {author} {\bibinfo {author} {\bibfnamefont {S.}~\bibnamefont
  {Hofmann}}, \bibinfo {author} {\bibfnamefont {V.}~\bibnamefont {Ninov}},
  \bibinfo {author} {\bibfnamefont {F.~P.}\ \bibnamefont {Heßberger}},
  \bibinfo {author} {\bibfnamefont {P.}~\bibnamefont {Armbruster}}, \bibinfo
  {author} {\bibfnamefont {H.}~\bibnamefont {Folger}}, \bibinfo {author}
  {\bibfnamefont {G.}~\bibnamefont {Münzenberg}}, \bibinfo {author}
  {\bibfnamefont {H.~J.}\ \bibnamefont {Schött}}, \bibinfo {author}
  {\bibfnamefont {A.~G.}\ \bibnamefont {Popeko}}, \bibinfo {author}
  {\bibfnamefont {A.~V.}\ \bibnamefont {Yeremin}}, \bibinfo {author}
  {\bibfnamefont {A.~N.}\ \bibnamefont {Andreyev}}, \bibinfo {author}
  {\bibfnamefont {S.}~\bibnamefont {Saro}}, \bibinfo {author} {\bibfnamefont
  {R.}~\bibnamefont {Janik}},\ and\ \bibinfo {author} {\bibfnamefont
  {M.}~\bibnamefont {Leino}},\ }\href {https://doi.org/10.1007/BF01291182}
  {\bibfield  {journal} {\bibinfo  {journal} {Zeitschrift für Physik A Hadrons
  and Nuclei}\ }\textbf {\bibinfo {volume} {350}},\ \bibinfo {pages}
  {281–282} (\bibinfo {year} {1995})}\BibitemShut {NoStop}%
\bibitem [{\citenamefont {Morita}\ \emph
  {et~al.}(2004{\natexlab{b}})\citenamefont {Morita}, \citenamefont {Morimoto},
  \citenamefont {Kaji}, \citenamefont {Goto}, \citenamefont {Haba},
  \citenamefont {Ideguchi}, \citenamefont {Kanungo}, \citenamefont {Katori},
  \citenamefont {Koura}, \citenamefont {Kudo}, \citenamefont {Ohnishi},
  \citenamefont {Ozawa}, \citenamefont {Peter}, \citenamefont {Suda},
  \citenamefont {Sueki}, \citenamefont {Tanihata}, \citenamefont {Tokanai},
  \citenamefont {Xu}, \citenamefont {Yeremin}, \citenamefont {Yoneda},
  \citenamefont {Yoshida}, \citenamefont {Zhao},\ and\ \citenamefont
  {Zheng}}]{RN582}%
  \BibitemOpen
  \bibfield  {author} {\bibinfo {author} {\bibfnamefont {K.}~\bibnamefont
  {Morita}}, \bibinfo {author} {\bibfnamefont {K.~K.}\ \bibnamefont
  {Morimoto}}, \bibinfo {author} {\bibfnamefont {D.}~\bibnamefont {Kaji}},
  \bibinfo {author} {\bibfnamefont {S.}~\bibnamefont {Goto}}, \bibinfo {author}
  {\bibfnamefont {H.}~\bibnamefont {Haba}}, \bibinfo {author} {\bibfnamefont
  {E.}~\bibnamefont {Ideguchi}}, \bibinfo {author} {\bibfnamefont
  {R.}~\bibnamefont {Kanungo}}, \bibinfo {author} {\bibfnamefont
  {K.}~\bibnamefont {Katori}}, \bibinfo {author} {\bibfnamefont
  {H.}~\bibnamefont {Koura}}, \bibinfo {author} {\bibfnamefont
  {H.}~\bibnamefont {Kudo}}, \bibinfo {author} {\bibfnamefont {T.}~\bibnamefont
  {Ohnishi}}, \bibinfo {author} {\bibfnamefont {A.}~\bibnamefont {Ozawa}},
  \bibinfo {author} {\bibfnamefont {J.~C.}\ \bibnamefont {Peter}}, \bibinfo
  {author} {\bibfnamefont {T.}~\bibnamefont {Suda}}, \bibinfo {author}
  {\bibfnamefont {K.}~\bibnamefont {Sueki}}, \bibinfo {author} {\bibfnamefont
  {I.}~\bibnamefont {Tanihata}}, \bibinfo {author} {\bibfnamefont
  {F.}~\bibnamefont {Tokanai}}, \bibinfo {author} {\bibfnamefont
  {H.}~\bibnamefont {Xu}}, \bibinfo {author} {\bibfnamefont {A.~V.}\
  \bibnamefont {Yeremin}}, \bibinfo {author} {\bibfnamefont {A.}~\bibnamefont
  {Yoneda}}, \bibinfo {author} {\bibfnamefont {A.}~\bibnamefont {Yoshida}},
  \bibinfo {author} {\bibfnamefont {Y.~L.}\ \bibnamefont {Zhao}},\ and\
  \bibinfo {author} {\bibfnamefont {T.}~\bibnamefont {Zheng}},\ }\href
  {https://doi.org/https://doi.org/10.1016/j.nuclphysa.2004.01.019} {\bibfield
  {journal} {\bibinfo  {journal} {Nuclear Physics A}\ }\textbf {\bibinfo
  {volume} {734}},\ \bibinfo {pages} {101–108} (\bibinfo {year}
  {2004}{\natexlab{b}})}\BibitemShut {NoStop}%
\bibitem [{\citenamefont {Hofmann}\ \emph {et~al.}(2002)\citenamefont
  {Hofmann}, \citenamefont {Heßberger}, \citenamefont {Ackermann},
  \citenamefont {Münzenberg}, \citenamefont {Antalic}, \citenamefont
  {Cagarda}, \citenamefont {Kindler}, \citenamefont {Kojouharova},
  \citenamefont {Leino}, \citenamefont {Lommel}, \citenamefont {Mann},
  \citenamefont {Popeko}, \citenamefont {Reshitko}, \citenamefont {Śaro},
  \citenamefont {Uusitalo},\ and\ \citenamefont {Yeremin}}]{RN578}%
  \BibitemOpen
  \bibfield  {author} {\bibinfo {author} {\bibfnamefont {S.}~\bibnamefont
  {Hofmann}}, \bibinfo {author} {\bibfnamefont {F.~P.}\ \bibnamefont
  {Heßberger}}, \bibinfo {author} {\bibfnamefont {D.}~\bibnamefont
  {Ackermann}}, \bibinfo {author} {\bibfnamefont {G.}~\bibnamefont
  {Münzenberg}}, \bibinfo {author} {\bibfnamefont {S.}~\bibnamefont
  {Antalic}}, \bibinfo {author} {\bibfnamefont {P.}~\bibnamefont {Cagarda}},
  \bibinfo {author} {\bibfnamefont {B.}~\bibnamefont {Kindler}}, \bibinfo
  {author} {\bibfnamefont {J.}~\bibnamefont {Kojouharova}}, \bibinfo {author}
  {\bibfnamefont {M.}~\bibnamefont {Leino}}, \bibinfo {author} {\bibfnamefont
  {B.}~\bibnamefont {Lommel}}, \bibinfo {author} {\bibfnamefont
  {R.}~\bibnamefont {Mann}}, \bibinfo {author} {\bibfnamefont {A.~G.}\
  \bibnamefont {Popeko}}, \bibinfo {author} {\bibfnamefont {S.}~\bibnamefont
  {Reshitko}}, \bibinfo {author} {\bibfnamefont {S.}~\bibnamefont {Śaro}},
  \bibinfo {author} {\bibfnamefont {J.}~\bibnamefont {Uusitalo}},\ and\
  \bibinfo {author} {\bibfnamefont {A.~V.}\ \bibnamefont {Yeremin}},\ }\href
  {https://doi.org/10.1140/epja/i2001-10119-x} {\bibfield  {journal} {\bibinfo
  {journal} {Eur. Phys. J. A}\ }\textbf {\bibinfo {volume} {14}},\ \bibinfo
  {pages} {147–157} (\bibinfo {year} {2002})}\BibitemShut {NoStop}%
\bibitem [{\citenamefont {Morita}(2009)}]{RN581}%
  \BibitemOpen
  \bibfield  {author} {\bibinfo {author} {\bibfnamefont {K.}~\bibnamefont
  {Morita}},\ }\href
  {https://doi.org/https://doi.org/10.1016/j.ppnp.2008.12.039} {\bibfield
  {journal} {\bibinfo  {journal} {Prog. Part. Nucl. Phys.}\ }\textbf {\bibinfo
  {volume} {62}},\ \bibinfo {pages} {325–336} (\bibinfo {year}
  {2009})}\BibitemShut {NoStop}%
\bibitem [{\citenamefont {Oganessian}\ \emph
  {et~al.}(2006{\natexlab{a}})\citenamefont {Oganessian}, \citenamefont
  {Utyonkov}, \citenamefont {Lobanov}, \citenamefont {Abdullin}, \citenamefont
  {Polyakov}, \citenamefont {Sagaidak}, \citenamefont {Shirokovsky},
  \citenamefont {Tsyganov}, \citenamefont {Voinov}, \citenamefont {Gulbekian},
  \citenamefont {Bogomolov}, \citenamefont {Gikal}, \citenamefont {Mezentsev},
  \citenamefont {Iliev}, \citenamefont {Subbotin}, \citenamefont {Sukhov},
  \citenamefont {Subotic}, \citenamefont {Zagrebaev}, \citenamefont {Vostokin},
  \citenamefont {Itkis}, \citenamefont {Moody}, \citenamefont {Patin},
  \citenamefont {Shaughnessy}, \citenamefont {Stoyer}, \citenamefont {Stoyer},
  \citenamefont {Wilk}, \citenamefont {Kenneally}, \citenamefont {Landrum},
  \citenamefont {Wild},\ and\ \citenamefont {Lougheed}}]{RN604}%
  \BibitemOpen
  \bibfield  {author} {\bibinfo {author} {\bibfnamefont {Y.~T.}\ \bibnamefont
  {Oganessian}}, \bibinfo {author} {\bibfnamefont {V.~K.}\ \bibnamefont
  {Utyonkov}}, \bibinfo {author} {\bibfnamefont {Y.~V.}\ \bibnamefont
  {Lobanov}}, \bibinfo {author} {\bibfnamefont {F.~S.}\ \bibnamefont
  {Abdullin}}, \bibinfo {author} {\bibfnamefont {A.~N.}\ \bibnamefont
  {Polyakov}}, \bibinfo {author} {\bibfnamefont {R.~N.}\ \bibnamefont
  {Sagaidak}}, \bibinfo {author} {\bibfnamefont {I.~V.}\ \bibnamefont
  {Shirokovsky}}, \bibinfo {author} {\bibfnamefont {Y.~S.}\ \bibnamefont
  {Tsyganov}}, \bibinfo {author} {\bibfnamefont {A.~A.}\ \bibnamefont
  {Voinov}}, \bibinfo {author} {\bibfnamefont {G.~G.}\ \bibnamefont
  {Gulbekian}}, \bibinfo {author} {\bibfnamefont {S.~L.}\ \bibnamefont
  {Bogomolov}}, \bibinfo {author} {\bibfnamefont {B.~N.}\ \bibnamefont
  {Gikal}}, \bibinfo {author} {\bibfnamefont {A.~N.}\ \bibnamefont
  {Mezentsev}}, \bibinfo {author} {\bibfnamefont {S.}~\bibnamefont {Iliev}},
  \bibinfo {author} {\bibfnamefont {V.~G.}\ \bibnamefont {Subbotin}}, \bibinfo
  {author} {\bibfnamefont {A.~M.}\ \bibnamefont {Sukhov}}, \bibinfo {author}
  {\bibfnamefont {K.}~\bibnamefont {Subotic}}, \bibinfo {author} {\bibfnamefont
  {V.~I.}\ \bibnamefont {Zagrebaev}}, \bibinfo {author} {\bibfnamefont {G.~K.}\
  \bibnamefont {Vostokin}}, \bibinfo {author} {\bibfnamefont {M.~G.}\
  \bibnamefont {Itkis}}, \bibinfo {author} {\bibfnamefont {K.~J.}\ \bibnamefont
  {Moody}}, \bibinfo {author} {\bibfnamefont {J.~B.}\ \bibnamefont {Patin}},
  \bibinfo {author} {\bibfnamefont {D.~A.}\ \bibnamefont {Shaughnessy}},
  \bibinfo {author} {\bibfnamefont {M.~A.}\ \bibnamefont {Stoyer}}, \bibinfo
  {author} {\bibfnamefont {N.~J.}\ \bibnamefont {Stoyer}}, \bibinfo {author}
  {\bibfnamefont {P.~A.}\ \bibnamefont {Wilk}}, \bibinfo {author}
  {\bibfnamefont {J.~M.}\ \bibnamefont {Kenneally}}, \bibinfo {author}
  {\bibfnamefont {J.~H.}\ \bibnamefont {Landrum}}, \bibinfo {author}
  {\bibfnamefont {J.~F.}\ \bibnamefont {Wild}},\ and\ \bibinfo {author}
  {\bibfnamefont {R.~W.}\ \bibnamefont {Lougheed}},\ }\href
  {https://doi.org/10.1103/PhysRevC.74.044602} {\bibfield  {journal} {\bibinfo
  {journal} {Physical Review C}\ }\textbf {\bibinfo {volume} {74}},\ \bibinfo
  {pages} {044602} (\bibinfo {year} {2006}{\natexlab{a}})},\ \bibinfo {note}
  {pRC}\BibitemShut {NoStop}%
\bibitem [{\citenamefont {Oganessian}\ \emph
  {et~al.}(2004{\natexlab{a}})\citenamefont {Oganessian}, \citenamefont
  {Utyonkoy}, \citenamefont {Lobanov}, \citenamefont {Abdullin}, \citenamefont
  {Polyakov}, \citenamefont {Shirokovsky}, \citenamefont {Tsyganov},
  \citenamefont {Gulbekian}, \citenamefont {Bogomolov}, \citenamefont
  {Mezentsev}, \citenamefont {Iliev}, \citenamefont {Subbotin}, \citenamefont
  {Sukhov}, \citenamefont {Voinov}, \citenamefont {Buklanov}, \citenamefont
  {Subotic}, \citenamefont {Zagrebaev}, \citenamefont {Itkis}, \citenamefont
  {Patin}, \citenamefont {Moody}, \citenamefont {Wild}, \citenamefont {Stoyer},
  \citenamefont {Stoyer}, \citenamefont {Shaughnessy}, \citenamefont
  {Kenneally},\ and\ \citenamefont {Lougheed}}]{RN186}%
  \BibitemOpen
  \bibfield  {author} {\bibinfo {author} {\bibfnamefont {Y.~T.}\ \bibnamefont
  {Oganessian}}, \bibinfo {author} {\bibfnamefont {V.~K.}\ \bibnamefont
  {Utyonkoy}}, \bibinfo {author} {\bibfnamefont {Y.~V.}\ \bibnamefont
  {Lobanov}}, \bibinfo {author} {\bibfnamefont {F.~S.}\ \bibnamefont
  {Abdullin}}, \bibinfo {author} {\bibfnamefont {A.~N.}\ \bibnamefont
  {Polyakov}}, \bibinfo {author} {\bibfnamefont {I.~V.}\ \bibnamefont
  {Shirokovsky}}, \bibinfo {author} {\bibfnamefont {Y.~S.}\ \bibnamefont
  {Tsyganov}}, \bibinfo {author} {\bibfnamefont {G.~G.}\ \bibnamefont
  {Gulbekian}}, \bibinfo {author} {\bibfnamefont {S.~L.}\ \bibnamefont
  {Bogomolov}}, \bibinfo {author} {\bibfnamefont {A.~N.}\ \bibnamefont
  {Mezentsev}}, \bibinfo {author} {\bibfnamefont {S.}~\bibnamefont {Iliev}},
  \bibinfo {author} {\bibfnamefont {V.~G.}\ \bibnamefont {Subbotin}}, \bibinfo
  {author} {\bibfnamefont {A.~M.}\ \bibnamefont {Sukhov}}, \bibinfo {author}
  {\bibfnamefont {A.~A.}\ \bibnamefont {Voinov}}, \bibinfo {author}
  {\bibfnamefont {G.~V.}\ \bibnamefont {Buklanov}}, \bibinfo {author}
  {\bibfnamefont {K.}~\bibnamefont {Subotic}}, \bibinfo {author} {\bibfnamefont
  {V.~I.}\ \bibnamefont {Zagrebaev}}, \bibinfo {author} {\bibfnamefont {M.~G.}\
  \bibnamefont {Itkis}}, \bibinfo {author} {\bibfnamefont {J.~B.}\ \bibnamefont
  {Patin}}, \bibinfo {author} {\bibfnamefont {K.~J.}\ \bibnamefont {Moody}},
  \bibinfo {author} {\bibfnamefont {J.~F.}\ \bibnamefont {Wild}}, \bibinfo
  {author} {\bibfnamefont {M.~A.}\ \bibnamefont {Stoyer}}, \bibinfo {author}
  {\bibfnamefont {N.~J.}\ \bibnamefont {Stoyer}}, \bibinfo {author}
  {\bibfnamefont {D.~A.}\ \bibnamefont {Shaughnessy}}, \bibinfo {author}
  {\bibfnamefont {J.~M.}\ \bibnamefont {Kenneally}},\ and\ \bibinfo {author}
  {\bibfnamefont {R.~W.}\ \bibnamefont {Lougheed}},\ }\href
  {https://doi.org/10.1103/PhysRevC.69.021601} {\bibfield  {journal} {\bibinfo
  {journal} {Physical Review C}\ }\textbf {\bibinfo {volume} {69}},\ \bibinfo
  {pages} {021601} (\bibinfo {year} {2004}{\natexlab{a}})},\ \bibinfo {note}
  {pRC}\BibitemShut {NoStop}%
\bibitem [{\citenamefont {Oganessian}\ \emph
  {et~al.}(2004{\natexlab{b}})\citenamefont {Oganessian}, \citenamefont
  {Utyonkov}, \citenamefont {Lobanov}, \citenamefont {Abdullin}, \citenamefont
  {Polyakov}, \citenamefont {Shirokovsky}, \citenamefont {Tsyganov},
  \citenamefont {Gulbekian}, \citenamefont {Bogomolov}, \citenamefont {Gikal},
  \citenamefont {Mezentsev}, \citenamefont {Iliev}, \citenamefont {Subbotin},
  \citenamefont {Sukhov}, \citenamefont {Voinov}, \citenamefont {Buklanov},
  \citenamefont {Subotic}, \citenamefont {Zagrebaev}, \citenamefont {Itkis},
  \citenamefont {Patin}, \citenamefont {Moody}, \citenamefont {Wild},
  \citenamefont {Stoyer}, \citenamefont {Stoyer}, \citenamefont {Shaughnessy},
  \citenamefont {Kenneally}, \citenamefont {Wilk}, \citenamefont {Lougheed},
  \citenamefont {Il’kaev},\ and\ \citenamefont {Vesnovskii}}]{RN472}%
  \BibitemOpen
  \bibfield  {author} {\bibinfo {author} {\bibfnamefont {Y.~T.}\ \bibnamefont
  {Oganessian}}, \bibinfo {author} {\bibfnamefont {V.~K.}\ \bibnamefont
  {Utyonkov}}, \bibinfo {author} {\bibfnamefont {Y.~V.}\ \bibnamefont
  {Lobanov}}, \bibinfo {author} {\bibfnamefont {F.~S.}\ \bibnamefont
  {Abdullin}}, \bibinfo {author} {\bibfnamefont {A.~N.}\ \bibnamefont
  {Polyakov}}, \bibinfo {author} {\bibfnamefont {I.~V.}\ \bibnamefont
  {Shirokovsky}}, \bibinfo {author} {\bibfnamefont {Y.~S.}\ \bibnamefont
  {Tsyganov}}, \bibinfo {author} {\bibfnamefont {G.~G.}\ \bibnamefont
  {Gulbekian}}, \bibinfo {author} {\bibfnamefont {S.~L.}\ \bibnamefont
  {Bogomolov}}, \bibinfo {author} {\bibfnamefont {B.~N.}\ \bibnamefont
  {Gikal}}, \bibinfo {author} {\bibfnamefont {A.~N.}\ \bibnamefont
  {Mezentsev}}, \bibinfo {author} {\bibfnamefont {S.}~\bibnamefont {Iliev}},
  \bibinfo {author} {\bibfnamefont {V.~G.}\ \bibnamefont {Subbotin}}, \bibinfo
  {author} {\bibfnamefont {A.~M.}\ \bibnamefont {Sukhov}}, \bibinfo {author}
  {\bibfnamefont {A.~A.}\ \bibnamefont {Voinov}}, \bibinfo {author}
  {\bibfnamefont {G.~V.}\ \bibnamefont {Buklanov}}, \bibinfo {author}
  {\bibfnamefont {K.}~\bibnamefont {Subotic}}, \bibinfo {author} {\bibfnamefont
  {V.~I.}\ \bibnamefont {Zagrebaev}}, \bibinfo {author} {\bibfnamefont {M.~G.}\
  \bibnamefont {Itkis}}, \bibinfo {author} {\bibfnamefont {J.~B.}\ \bibnamefont
  {Patin}}, \bibinfo {author} {\bibfnamefont {K.~J.}\ \bibnamefont {Moody}},
  \bibinfo {author} {\bibfnamefont {J.~F.}\ \bibnamefont {Wild}}, \bibinfo
  {author} {\bibfnamefont {M.~A.}\ \bibnamefont {Stoyer}}, \bibinfo {author}
  {\bibfnamefont {N.~J.}\ \bibnamefont {Stoyer}}, \bibinfo {author}
  {\bibfnamefont {D.~A.}\ \bibnamefont {Shaughnessy}}, \bibinfo {author}
  {\bibfnamefont {J.~M.}\ \bibnamefont {Kenneally}}, \bibinfo {author}
  {\bibfnamefont {P.~A.}\ \bibnamefont {Wilk}}, \bibinfo {author}
  {\bibfnamefont {R.~W.}\ \bibnamefont {Lougheed}}, \bibinfo {author}
  {\bibfnamefont {R.~I.}\ \bibnamefont {Il’kaev}},\ and\ \bibinfo {author}
  {\bibfnamefont {S.~P.}\ \bibnamefont {Vesnovskii}},\ }\href
  {https://doi.org/10.1103/PhysRevC.70.064609} {\bibfield  {journal} {\bibinfo
  {journal} {Physical Review C}\ }\textbf {\bibinfo {volume} {70}},\ \bibinfo
  {pages} {064609} (\bibinfo {year} {2004}{\natexlab{b}})},\ \bibinfo {note}
  {pRC}\BibitemShut {NoStop}%
\bibitem [{\citenamefont {Oganessian}\ \emph {et~al.}(2007)\citenamefont
  {Oganessian}, \citenamefont {Utyonkov}, \citenamefont {Lobanov},
  \citenamefont {Abdullin}, \citenamefont {Polyakov}, \citenamefont {Sagaidak},
  \citenamefont {Shirokovsky}, \citenamefont {Tsyganov}, \citenamefont
  {Voinov}, \citenamefont {Gulbekian}, \citenamefont {Bogomolov}, \citenamefont
  {Gikal}, \citenamefont {Mezentsev}, \citenamefont {Subbotin}, \citenamefont
  {Sukhov}, \citenamefont {Subotic}, \citenamefont {Zagrebaev}, \citenamefont
  {Vostokin}, \citenamefont {Itkis}, \citenamefont {Henderson}, \citenamefont
  {Kenneally}, \citenamefont {Landrum}, \citenamefont {Moody}, \citenamefont
  {Shaughnessy}, \citenamefont {Stoyer}, \citenamefont {Stoyer},\ and\
  \citenamefont {Wilk}}]{RN473}%
  \BibitemOpen
  \bibfield  {author} {\bibinfo {author} {\bibfnamefont {Y.~T.}\ \bibnamefont
  {Oganessian}}, \bibinfo {author} {\bibfnamefont {V.~K.}\ \bibnamefont
  {Utyonkov}}, \bibinfo {author} {\bibfnamefont {Y.~V.}\ \bibnamefont
  {Lobanov}}, \bibinfo {author} {\bibfnamefont {F.~S.}\ \bibnamefont
  {Abdullin}}, \bibinfo {author} {\bibfnamefont {A.~N.}\ \bibnamefont
  {Polyakov}}, \bibinfo {author} {\bibfnamefont {R.~N.}\ \bibnamefont
  {Sagaidak}}, \bibinfo {author} {\bibfnamefont {I.~V.}\ \bibnamefont
  {Shirokovsky}}, \bibinfo {author} {\bibfnamefont {Y.~S.}\ \bibnamefont
  {Tsyganov}}, \bibinfo {author} {\bibfnamefont {A.~A.}\ \bibnamefont
  {Voinov}}, \bibinfo {author} {\bibfnamefont {G.~G.}\ \bibnamefont
  {Gulbekian}}, \bibinfo {author} {\bibfnamefont {S.~L.}\ \bibnamefont
  {Bogomolov}}, \bibinfo {author} {\bibfnamefont {B.~N.}\ \bibnamefont
  {Gikal}}, \bibinfo {author} {\bibfnamefont {A.~N.}\ \bibnamefont
  {Mezentsev}}, \bibinfo {author} {\bibfnamefont {V.~G.}\ \bibnamefont
  {Subbotin}}, \bibinfo {author} {\bibfnamefont {A.~M.}\ \bibnamefont
  {Sukhov}}, \bibinfo {author} {\bibfnamefont {K.}~\bibnamefont {Subotic}},
  \bibinfo {author} {\bibfnamefont {V.~I.}\ \bibnamefont {Zagrebaev}}, \bibinfo
  {author} {\bibfnamefont {G.~K.}\ \bibnamefont {Vostokin}}, \bibinfo {author}
  {\bibfnamefont {M.~G.}\ \bibnamefont {Itkis}}, \bibinfo {author}
  {\bibfnamefont {R.~A.}\ \bibnamefont {Henderson}}, \bibinfo {author}
  {\bibfnamefont {J.~M.}\ \bibnamefont {Kenneally}}, \bibinfo {author}
  {\bibfnamefont {J.~H.}\ \bibnamefont {Landrum}}, \bibinfo {author}
  {\bibfnamefont {K.~J.}\ \bibnamefont {Moody}}, \bibinfo {author}
  {\bibfnamefont {D.~A.}\ \bibnamefont {Shaughnessy}}, \bibinfo {author}
  {\bibfnamefont {M.~A.}\ \bibnamefont {Stoyer}}, \bibinfo {author}
  {\bibfnamefont {N.~J.}\ \bibnamefont {Stoyer}},\ and\ \bibinfo {author}
  {\bibfnamefont {P.~A.}\ \bibnamefont {Wilk}},\ }\href
  {https://doi.org/10.1103/PhysRevC.76.011601} {\bibfield  {journal} {\bibinfo
  {journal} {Physical Review C}\ }\textbf {\bibinfo {volume} {76}},\ \bibinfo
  {pages} {011601} (\bibinfo {year} {2007})},\ \bibinfo {note}
  {pRC}\BibitemShut {NoStop}%
\bibitem [{\citenamefont {Oganessian}\ \emph {et~al.}(2005)\citenamefont
  {Oganessian}, \citenamefont {Utyonkov}, \citenamefont {Dmitriev},
  \citenamefont {Lobanov}, \citenamefont {Itkis}, \citenamefont {Polyakov},
  \citenamefont {Tsyganov}, \citenamefont {Mezentsev}, \citenamefont {Yeremin},
  \citenamefont {Voinov}, \citenamefont {Sokol}, \citenamefont {Gulbekian},
  \citenamefont {Bogomolov}, \citenamefont {Iliev}, \citenamefont {Subbotin},
  \citenamefont {Sukhov}, \citenamefont {Buklanov}, \citenamefont {Shishkin},
  \citenamefont {Chepygin}, \citenamefont {Vostokin}, \citenamefont {Aksenov},
  \citenamefont {Hussonnois}, \citenamefont {Subotic}, \citenamefont
  {Zagrebaev}, \citenamefont {Moody}, \citenamefont {Patin}, \citenamefont
  {Wild}, \citenamefont {Stoyer}, \citenamefont {Stoyer}, \citenamefont
  {Shaughnessy}, \citenamefont {Kenneally}, \citenamefont {Wilk}, \citenamefont
  {Lougheed}, \citenamefont {Gäggeler}, \citenamefont {Schumann},
  \citenamefont {Bruchertseifer},\ and\ \citenamefont {Eichler}}]{RN474}%
  \BibitemOpen
  \bibfield  {author} {\bibinfo {author} {\bibfnamefont {Y.~T.}\ \bibnamefont
  {Oganessian}}, \bibinfo {author} {\bibfnamefont {V.~K.}\ \bibnamefont
  {Utyonkov}}, \bibinfo {author} {\bibfnamefont {S.~N.}\ \bibnamefont
  {Dmitriev}}, \bibinfo {author} {\bibfnamefont {Y.~V.}\ \bibnamefont
  {Lobanov}}, \bibinfo {author} {\bibfnamefont {M.~G.}\ \bibnamefont {Itkis}},
  \bibinfo {author} {\bibfnamefont {A.~N.}\ \bibnamefont {Polyakov}}, \bibinfo
  {author} {\bibfnamefont {Y.~S.}\ \bibnamefont {Tsyganov}}, \bibinfo {author}
  {\bibfnamefont {A.~N.}\ \bibnamefont {Mezentsev}}, \bibinfo {author}
  {\bibfnamefont {A.~V.}\ \bibnamefont {Yeremin}}, \bibinfo {author}
  {\bibfnamefont {A.~A.}\ \bibnamefont {Voinov}}, \bibinfo {author}
  {\bibfnamefont {E.~A.}\ \bibnamefont {Sokol}}, \bibinfo {author}
  {\bibfnamefont {G.~G.}\ \bibnamefont {Gulbekian}}, \bibinfo {author}
  {\bibfnamefont {S.~L.}\ \bibnamefont {Bogomolov}}, \bibinfo {author}
  {\bibfnamefont {S.}~\bibnamefont {Iliev}}, \bibinfo {author} {\bibfnamefont
  {V.~G.}\ \bibnamefont {Subbotin}}, \bibinfo {author} {\bibfnamefont {A.~M.}\
  \bibnamefont {Sukhov}}, \bibinfo {author} {\bibfnamefont {G.~V.}\
  \bibnamefont {Buklanov}}, \bibinfo {author} {\bibfnamefont {S.~V.}\
  \bibnamefont {Shishkin}}, \bibinfo {author} {\bibfnamefont {V.~I.}\
  \bibnamefont {Chepygin}}, \bibinfo {author} {\bibfnamefont {G.~K.}\
  \bibnamefont {Vostokin}}, \bibinfo {author} {\bibfnamefont {N.~V.}\
  \bibnamefont {Aksenov}}, \bibinfo {author} {\bibfnamefont {M.}~\bibnamefont
  {Hussonnois}}, \bibinfo {author} {\bibfnamefont {K.}~\bibnamefont {Subotic}},
  \bibinfo {author} {\bibfnamefont {V.~I.}\ \bibnamefont {Zagrebaev}}, \bibinfo
  {author} {\bibfnamefont {K.~J.}\ \bibnamefont {Moody}}, \bibinfo {author}
  {\bibfnamefont {J.~B.}\ \bibnamefont {Patin}}, \bibinfo {author}
  {\bibfnamefont {J.~F.}\ \bibnamefont {Wild}}, \bibinfo {author}
  {\bibfnamefont {M.~A.}\ \bibnamefont {Stoyer}}, \bibinfo {author}
  {\bibfnamefont {N.~J.}\ \bibnamefont {Stoyer}}, \bibinfo {author}
  {\bibfnamefont {D.~A.}\ \bibnamefont {Shaughnessy}}, \bibinfo {author}
  {\bibfnamefont {J.~M.}\ \bibnamefont {Kenneally}}, \bibinfo {author}
  {\bibfnamefont {P.~A.}\ \bibnamefont {Wilk}}, \bibinfo {author}
  {\bibfnamefont {R.~W.}\ \bibnamefont {Lougheed}}, \bibinfo {author}
  {\bibfnamefont {H.~W.}\ \bibnamefont {Gäggeler}}, \bibinfo {author}
  {\bibfnamefont {D.}~\bibnamefont {Schumann}}, \bibinfo {author}
  {\bibfnamefont {H.}~\bibnamefont {Bruchertseifer}},\ and\ \bibinfo {author}
  {\bibfnamefont {R.}~\bibnamefont {Eichler}},\ }\href
  {https://doi.org/10.1103/PhysRevC.72.034611} {\bibfield  {journal} {\bibinfo
  {journal} {Physical Review C}\ }\textbf {\bibinfo {volume} {72}},\ \bibinfo
  {pages} {034611} (\bibinfo {year} {2005})},\ \bibinfo {note}
  {pRC}\BibitemShut {NoStop}%
\bibitem [{\citenamefont {Oganessian}\ \emph
  {et~al.}(2006{\natexlab{b}})\citenamefont {Oganessian}, \citenamefont
  {Utyonkov}, \citenamefont {Lobanov}, \citenamefont {Abdullin}, \citenamefont
  {Polyakov}, \citenamefont {Sagaidak}, \citenamefont {Shirokovsky},
  \citenamefont {Tsyganov}, \citenamefont {Voinov}, \citenamefont {Gulbekian},
  \citenamefont {Bogomolov}, \citenamefont {Gikal}, \citenamefont {Mezentsev},
  \citenamefont {Iliev}, \citenamefont {Subbotin}, \citenamefont {Sukhov},
  \citenamefont {Subotic}, \citenamefont {Zagrebaev}, \citenamefont {Vostokin},
  \citenamefont {Itkis}, \citenamefont {Moody}, \citenamefont {Patin},
  \citenamefont {Shaughnessy}, \citenamefont {Stoyer}, \citenamefont {Stoyer},
  \citenamefont {Wilk}, \citenamefont {Kenneally}, \citenamefont {Landrum},
  \citenamefont {Wild},\ and\ \citenamefont {Lougheed}}]{RN475}%
  \BibitemOpen
  \bibfield  {author} {\bibinfo {author} {\bibfnamefont {Y.~T.}\ \bibnamefont
  {Oganessian}}, \bibinfo {author} {\bibfnamefont {V.~K.}\ \bibnamefont
  {Utyonkov}}, \bibinfo {author} {\bibfnamefont {Y.~V.}\ \bibnamefont
  {Lobanov}}, \bibinfo {author} {\bibfnamefont {F.~S.}\ \bibnamefont
  {Abdullin}}, \bibinfo {author} {\bibfnamefont {A.~N.}\ \bibnamefont
  {Polyakov}}, \bibinfo {author} {\bibfnamefont {R.~N.}\ \bibnamefont
  {Sagaidak}}, \bibinfo {author} {\bibfnamefont {I.~V.}\ \bibnamefont
  {Shirokovsky}}, \bibinfo {author} {\bibfnamefont {Y.~S.}\ \bibnamefont
  {Tsyganov}}, \bibinfo {author} {\bibfnamefont {A.~A.}\ \bibnamefont
  {Voinov}}, \bibinfo {author} {\bibfnamefont {G.~G.}\ \bibnamefont
  {Gulbekian}}, \bibinfo {author} {\bibfnamefont {S.~L.}\ \bibnamefont
  {Bogomolov}}, \bibinfo {author} {\bibfnamefont {B.~N.}\ \bibnamefont
  {Gikal}}, \bibinfo {author} {\bibfnamefont {A.~N.}\ \bibnamefont
  {Mezentsev}}, \bibinfo {author} {\bibfnamefont {S.}~\bibnamefont {Iliev}},
  \bibinfo {author} {\bibfnamefont {V.~G.}\ \bibnamefont {Subbotin}}, \bibinfo
  {author} {\bibfnamefont {A.~M.}\ \bibnamefont {Sukhov}}, \bibinfo {author}
  {\bibfnamefont {K.}~\bibnamefont {Subotic}}, \bibinfo {author} {\bibfnamefont
  {V.~I.}\ \bibnamefont {Zagrebaev}}, \bibinfo {author} {\bibfnamefont {G.~K.}\
  \bibnamefont {Vostokin}}, \bibinfo {author} {\bibfnamefont {M.~G.}\
  \bibnamefont {Itkis}}, \bibinfo {author} {\bibfnamefont {K.~J.}\ \bibnamefont
  {Moody}}, \bibinfo {author} {\bibfnamefont {J.~B.}\ \bibnamefont {Patin}},
  \bibinfo {author} {\bibfnamefont {D.~A.}\ \bibnamefont {Shaughnessy}},
  \bibinfo {author} {\bibfnamefont {M.~A.}\ \bibnamefont {Stoyer}}, \bibinfo
  {author} {\bibfnamefont {N.~J.}\ \bibnamefont {Stoyer}}, \bibinfo {author}
  {\bibfnamefont {P.~A.}\ \bibnamefont {Wilk}}, \bibinfo {author}
  {\bibfnamefont {J.~M.}\ \bibnamefont {Kenneally}}, \bibinfo {author}
  {\bibfnamefont {J.~H.}\ \bibnamefont {Landrum}}, \bibinfo {author}
  {\bibfnamefont {J.~F.}\ \bibnamefont {Wild}},\ and\ \bibinfo {author}
  {\bibfnamefont {R.~W.}\ \bibnamefont {Lougheed}},\ }\href
  {https://doi.org/10.1103/PhysRevC.74.044602} {\bibfield  {journal} {\bibinfo
  {journal} {Physical Review C}\ }\textbf {\bibinfo {volume} {74}},\ \bibinfo
  {pages} {044602} (\bibinfo {year} {2006}{\natexlab{b}})},\ \bibinfo {note}
  {pRC}\BibitemShut {NoStop}%
\bibitem [{\citenamefont {Oganessian}\ \emph {et~al.}(2011)\citenamefont
  {Oganessian}, \citenamefont {Abdullin}, \citenamefont {Bailey}, \citenamefont
  {Benker}, \citenamefont {Bennett}, \citenamefont {Dmitriev}, \citenamefont
  {Ezold}, \citenamefont {Hamilton}, \citenamefont {Henderson}, \citenamefont
  {Itkis}, \citenamefont {Lobanov}, \citenamefont {Mezentsev}, \citenamefont
  {Moody}, \citenamefont {Nelson}, \citenamefont {Polyakov}, \citenamefont
  {Porter}, \citenamefont {Ramayya}, \citenamefont {Riley}, \citenamefont
  {Roberto}, \citenamefont {Ryabinin}, \citenamefont {Rykaczewski},
  \citenamefont {Sagaidak}, \citenamefont {Shaughnessy}, \citenamefont
  {Shirokovsky}, \citenamefont {Stoyer}, \citenamefont {Subbotin},
  \citenamefont {Sudowe}, \citenamefont {Sukhov}, \citenamefont {Taylor},
  \citenamefont {Tsyganov}, \citenamefont {Utyonkov}, \citenamefont {Voinov},
  \citenamefont {Vostokin},\ and\ \citenamefont {Wilk}}]{RN476}%
  \BibitemOpen
  \bibfield  {author} {\bibinfo {author} {\bibfnamefont {Y.~T.}\ \bibnamefont
  {Oganessian}}, \bibinfo {author} {\bibfnamefont {F.~S.}\ \bibnamefont
  {Abdullin}}, \bibinfo {author} {\bibfnamefont {P.~D.}\ \bibnamefont
  {Bailey}}, \bibinfo {author} {\bibfnamefont {D.~E.}\ \bibnamefont {Benker}},
  \bibinfo {author} {\bibfnamefont {M.~E.}\ \bibnamefont {Bennett}}, \bibinfo
  {author} {\bibfnamefont {S.~N.}\ \bibnamefont {Dmitriev}}, \bibinfo {author}
  {\bibfnamefont {J.~G.}\ \bibnamefont {Ezold}}, \bibinfo {author}
  {\bibfnamefont {J.~H.}\ \bibnamefont {Hamilton}}, \bibinfo {author}
  {\bibfnamefont {R.~A.}\ \bibnamefont {Henderson}}, \bibinfo {author}
  {\bibfnamefont {M.~G.}\ \bibnamefont {Itkis}}, \bibinfo {author}
  {\bibfnamefont {Y.~V.}\ \bibnamefont {Lobanov}}, \bibinfo {author}
  {\bibfnamefont {A.~N.}\ \bibnamefont {Mezentsev}}, \bibinfo {author}
  {\bibfnamefont {K.~J.}\ \bibnamefont {Moody}}, \bibinfo {author}
  {\bibfnamefont {S.~L.}\ \bibnamefont {Nelson}}, \bibinfo {author}
  {\bibfnamefont {A.~N.}\ \bibnamefont {Polyakov}}, \bibinfo {author}
  {\bibfnamefont {C.~E.}\ \bibnamefont {Porter}}, \bibinfo {author}
  {\bibfnamefont {A.~V.}\ \bibnamefont {Ramayya}}, \bibinfo {author}
  {\bibfnamefont {F.~D.}\ \bibnamefont {Riley}}, \bibinfo {author}
  {\bibfnamefont {J.~B.}\ \bibnamefont {Roberto}}, \bibinfo {author}
  {\bibfnamefont {M.~A.}\ \bibnamefont {Ryabinin}}, \bibinfo {author}
  {\bibfnamefont {K.~P.}\ \bibnamefont {Rykaczewski}}, \bibinfo {author}
  {\bibfnamefont {R.~N.}\ \bibnamefont {Sagaidak}}, \bibinfo {author}
  {\bibfnamefont {D.~A.}\ \bibnamefont {Shaughnessy}}, \bibinfo {author}
  {\bibfnamefont {I.~V.}\ \bibnamefont {Shirokovsky}}, \bibinfo {author}
  {\bibfnamefont {M.~A.}\ \bibnamefont {Stoyer}}, \bibinfo {author}
  {\bibfnamefont {V.~G.}\ \bibnamefont {Subbotin}}, \bibinfo {author}
  {\bibfnamefont {R.}~\bibnamefont {Sudowe}}, \bibinfo {author} {\bibfnamefont
  {A.~M.}\ \bibnamefont {Sukhov}}, \bibinfo {author} {\bibfnamefont
  {R.}~\bibnamefont {Taylor}}, \bibinfo {author} {\bibfnamefont {Y.~S.}\
  \bibnamefont {Tsyganov}}, \bibinfo {author} {\bibfnamefont {V.~K.}\
  \bibnamefont {Utyonkov}}, \bibinfo {author} {\bibfnamefont {A.~A.}\
  \bibnamefont {Voinov}}, \bibinfo {author} {\bibfnamefont {G.~K.}\
  \bibnamefont {Vostokin}},\ and\ \bibinfo {author} {\bibfnamefont {P.~A.}\
  \bibnamefont {Wilk}},\ }\href {https://doi.org/10.1103/PhysRevC.83.054315}
  {\bibfield  {journal} {\bibinfo  {journal} {Physical Review C}\ }\textbf
  {\bibinfo {volume} {83}},\ \bibinfo {pages} {054315} (\bibinfo {year}
  {2011})},\ \bibinfo {note} {pRC}\BibitemShut {NoStop}%
\bibitem [{\citenamefont {Oganessian}\ \emph {et~al.}(2013)\citenamefont
  {Oganessian}, \citenamefont {Abdullin}, \citenamefont {Alexander},
  \citenamefont {Binder}, \citenamefont {Boll}, \citenamefont {Dmitriev},
  \citenamefont {Ezold}, \citenamefont {Felker}, \citenamefont {Gostic},
  \citenamefont {Grzywacz}, \citenamefont {Hamilton}, \citenamefont
  {Henderson}, \citenamefont {Itkis}, \citenamefont {Miernik}, \citenamefont
  {Miller}, \citenamefont {Moody}, \citenamefont {Polyakov}, \citenamefont
  {Ramayya}, \citenamefont {Roberto}, \citenamefont {Ryabinin}, \citenamefont
  {Rykaczewski}, \citenamefont {Sagaidak}, \citenamefont {Shaughnessy},
  \citenamefont {Shirokovsky}, \citenamefont {Shumeiko}, \citenamefont
  {Stoyer}, \citenamefont {Stoyer}, \citenamefont {Subbotin}, \citenamefont
  {Sukhov}, \citenamefont {Tsyganov}, \citenamefont {Utyonkov}, \citenamefont
  {Voinov},\ and\ \citenamefont {Vostokin}}]{RN477}%
  \BibitemOpen
  \bibfield  {author} {\bibinfo {author} {\bibfnamefont {Y.~T.}\ \bibnamefont
  {Oganessian}}, \bibinfo {author} {\bibfnamefont {F.~S.}\ \bibnamefont
  {Abdullin}}, \bibinfo {author} {\bibfnamefont {C.}~\bibnamefont {Alexander}},
  \bibinfo {author} {\bibfnamefont {J.}~\bibnamefont {Binder}}, \bibinfo
  {author} {\bibfnamefont {R.~A.}\ \bibnamefont {Boll}}, \bibinfo {author}
  {\bibfnamefont {S.~N.}\ \bibnamefont {Dmitriev}}, \bibinfo {author}
  {\bibfnamefont {J.}~\bibnamefont {Ezold}}, \bibinfo {author} {\bibfnamefont
  {K.}~\bibnamefont {Felker}}, \bibinfo {author} {\bibfnamefont {J.~M.}\
  \bibnamefont {Gostic}}, \bibinfo {author} {\bibfnamefont {R.~K.}\
  \bibnamefont {Grzywacz}}, \bibinfo {author} {\bibfnamefont {J.~H.}\
  \bibnamefont {Hamilton}}, \bibinfo {author} {\bibfnamefont {R.~A.}\
  \bibnamefont {Henderson}}, \bibinfo {author} {\bibfnamefont {M.~G.}\
  \bibnamefont {Itkis}}, \bibinfo {author} {\bibfnamefont {K.}~\bibnamefont
  {Miernik}}, \bibinfo {author} {\bibfnamefont {D.}~\bibnamefont {Miller}},
  \bibinfo {author} {\bibfnamefont {K.~J.}\ \bibnamefont {Moody}}, \bibinfo
  {author} {\bibfnamefont {A.~N.}\ \bibnamefont {Polyakov}}, \bibinfo {author}
  {\bibfnamefont {A.~V.}\ \bibnamefont {Ramayya}}, \bibinfo {author}
  {\bibfnamefont {J.~B.}\ \bibnamefont {Roberto}}, \bibinfo {author}
  {\bibfnamefont {M.~A.}\ \bibnamefont {Ryabinin}}, \bibinfo {author}
  {\bibfnamefont {K.~P.}\ \bibnamefont {Rykaczewski}}, \bibinfo {author}
  {\bibfnamefont {R.~N.}\ \bibnamefont {Sagaidak}}, \bibinfo {author}
  {\bibfnamefont {D.~A.}\ \bibnamefont {Shaughnessy}}, \bibinfo {author}
  {\bibfnamefont {I.~V.}\ \bibnamefont {Shirokovsky}}, \bibinfo {author}
  {\bibfnamefont {M.~V.}\ \bibnamefont {Shumeiko}}, \bibinfo {author}
  {\bibfnamefont {M.~A.}\ \bibnamefont {Stoyer}}, \bibinfo {author}
  {\bibfnamefont {N.~J.}\ \bibnamefont {Stoyer}}, \bibinfo {author}
  {\bibfnamefont {V.~G.}\ \bibnamefont {Subbotin}}, \bibinfo {author}
  {\bibfnamefont {A.~M.}\ \bibnamefont {Sukhov}}, \bibinfo {author}
  {\bibfnamefont {Y.~S.}\ \bibnamefont {Tsyganov}}, \bibinfo {author}
  {\bibfnamefont {V.~K.}\ \bibnamefont {Utyonkov}}, \bibinfo {author}
  {\bibfnamefont {A.~A.}\ \bibnamefont {Voinov}},\ and\ \bibinfo {author}
  {\bibfnamefont {G.~K.}\ \bibnamefont {Vostokin}},\ }\href
  {https://doi.org/10.1103/PhysRevC.87.054621} {\bibfield  {journal} {\bibinfo
  {journal} {Physical Review C}\ }\textbf {\bibinfo {volume} {87}},\ \bibinfo
  {pages} {054621} (\bibinfo {year} {2013})},\ \bibinfo {note}
  {pRC}\BibitemShut {NoStop}%
\bibitem [{\citenamefont {Gates}\ \emph {et~al.}(2011)\citenamefont {Gates},
  \citenamefont {Düllmann}, \citenamefont {Schädel}, \citenamefont
  {Yakushev}, \citenamefont {Türler}, \citenamefont {Eberhardt}, \citenamefont
  {Kratz}, \citenamefont {Ackermann}, \citenamefont {Andersson}, \citenamefont
  {Block}, \citenamefont {Brüchle}, \citenamefont {Dvorak}, \citenamefont
  {Essel}, \citenamefont {Ellison}, \citenamefont {Even}, \citenamefont
  {Forsberg}, \citenamefont {Gellanki}, \citenamefont {Gorshkov}, \citenamefont
  {Graeger}, \citenamefont {Gregorich}, \citenamefont {Hartmann}, \citenamefont
  {Herzberg}, \citenamefont {Heßberger}, \citenamefont {Hild}, \citenamefont
  {Hübner}, \citenamefont {Jäger}, \citenamefont {Khuyagbaatar},
  \citenamefont {Kindler}, \citenamefont {Krier}, \citenamefont {Kurz},
  \citenamefont {Lahiri}, \citenamefont {Liebe}, \citenamefont {Lommel},
  \citenamefont {Maiti}, \citenamefont {Nitsche}, \citenamefont {Omtvedt},
  \citenamefont {Parr}, \citenamefont {Rudolph}, \citenamefont {Runke},
  \citenamefont {Schaffner}, \citenamefont {Schausten}, \citenamefont
  {Schimpf}, \citenamefont {Semchenkov}, \citenamefont {Steiner}, \citenamefont
  {Thörle-Pospiech}, \citenamefont {Uusitalo}, \citenamefont {Wegrzecki},\
  and\ \citenamefont {Wiehl}}]{RN478}%
  \BibitemOpen
  \bibfield  {author} {\bibinfo {author} {\bibfnamefont {J.~M.}\ \bibnamefont
  {Gates}}, \bibinfo {author} {\bibfnamefont {C.~E.}\ \bibnamefont
  {Düllmann}}, \bibinfo {author} {\bibfnamefont {M.}~\bibnamefont {Schädel}},
  \bibinfo {author} {\bibfnamefont {A.}~\bibnamefont {Yakushev}}, \bibinfo
  {author} {\bibfnamefont {A.}~\bibnamefont {Türler}}, \bibinfo {author}
  {\bibfnamefont {K.}~\bibnamefont {Eberhardt}}, \bibinfo {author}
  {\bibfnamefont {J.~V.}\ \bibnamefont {Kratz}}, \bibinfo {author}
  {\bibfnamefont {D.}~\bibnamefont {Ackermann}}, \bibinfo {author}
  {\bibfnamefont {L.~L.}\ \bibnamefont {Andersson}}, \bibinfo {author}
  {\bibfnamefont {M.}~\bibnamefont {Block}}, \bibinfo {author} {\bibfnamefont
  {W.}~\bibnamefont {Brüchle}}, \bibinfo {author} {\bibfnamefont
  {J.}~\bibnamefont {Dvorak}}, \bibinfo {author} {\bibfnamefont {H.~G.}\
  \bibnamefont {Essel}}, \bibinfo {author} {\bibfnamefont {P.~A.}\ \bibnamefont
  {Ellison}}, \bibinfo {author} {\bibfnamefont {J.}~\bibnamefont {Even}},
  \bibinfo {author} {\bibfnamefont {U.}~\bibnamefont {Forsberg}}, \bibinfo
  {author} {\bibfnamefont {J.}~\bibnamefont {Gellanki}}, \bibinfo {author}
  {\bibfnamefont {A.}~\bibnamefont {Gorshkov}}, \bibinfo {author}
  {\bibfnamefont {R.}~\bibnamefont {Graeger}}, \bibinfo {author} {\bibfnamefont
  {K.~E.}\ \bibnamefont {Gregorich}}, \bibinfo {author} {\bibfnamefont
  {W.}~\bibnamefont {Hartmann}}, \bibinfo {author} {\bibfnamefont {R.~D.}\
  \bibnamefont {Herzberg}}, \bibinfo {author} {\bibfnamefont {F.~P.}\
  \bibnamefont {Heßberger}}, \bibinfo {author} {\bibfnamefont
  {D.}~\bibnamefont {Hild}}, \bibinfo {author} {\bibfnamefont {A.}~\bibnamefont
  {Hübner}}, \bibinfo {author} {\bibfnamefont {E.}~\bibnamefont {Jäger}},
  \bibinfo {author} {\bibfnamefont {J.}~\bibnamefont {Khuyagbaatar}}, \bibinfo
  {author} {\bibfnamefont {B.}~\bibnamefont {Kindler}}, \bibinfo {author}
  {\bibfnamefont {J.}~\bibnamefont {Krier}}, \bibinfo {author} {\bibfnamefont
  {N.}~\bibnamefont {Kurz}}, \bibinfo {author} {\bibfnamefont {S.}~\bibnamefont
  {Lahiri}}, \bibinfo {author} {\bibfnamefont {D.}~\bibnamefont {Liebe}},
  \bibinfo {author} {\bibfnamefont {B.}~\bibnamefont {Lommel}}, \bibinfo
  {author} {\bibfnamefont {M.}~\bibnamefont {Maiti}}, \bibinfo {author}
  {\bibfnamefont {H.}~\bibnamefont {Nitsche}}, \bibinfo {author} {\bibfnamefont
  {J.~P.}\ \bibnamefont {Omtvedt}}, \bibinfo {author} {\bibfnamefont
  {E.}~\bibnamefont {Parr}}, \bibinfo {author} {\bibfnamefont {D.}~\bibnamefont
  {Rudolph}}, \bibinfo {author} {\bibfnamefont {J.}~\bibnamefont {Runke}},
  \bibinfo {author} {\bibfnamefont {H.}~\bibnamefont {Schaffner}}, \bibinfo
  {author} {\bibfnamefont {B.}~\bibnamefont {Schausten}}, \bibinfo {author}
  {\bibfnamefont {E.}~\bibnamefont {Schimpf}}, \bibinfo {author} {\bibfnamefont
  {A.}~\bibnamefont {Semchenkov}}, \bibinfo {author} {\bibfnamefont
  {J.}~\bibnamefont {Steiner}}, \bibinfo {author} {\bibfnamefont
  {P.}~\bibnamefont {Thörle-Pospiech}}, \bibinfo {author} {\bibfnamefont
  {J.}~\bibnamefont {Uusitalo}}, \bibinfo {author} {\bibfnamefont
  {M.}~\bibnamefont {Wegrzecki}},\ and\ \bibinfo {author} {\bibfnamefont
  {N.}~\bibnamefont {Wiehl}},\ }\href
  {https://doi.org/10.1103/PhysRevC.83.054618} {\bibfield  {journal} {\bibinfo
  {journal} {Physical Review C}\ }\textbf {\bibinfo {volume} {83}},\ \bibinfo
  {pages} {054618} (\bibinfo {year} {2011})},\ \bibinfo {note}
  {pRC}\BibitemShut {NoStop}%
\bibitem [{\citenamefont {Oganessian}\ \emph
  {et~al.}(2012{\natexlab{a}})\citenamefont {Oganessian}, \citenamefont
  {Abdullin}, \citenamefont {Alexander}, \citenamefont {Binder}, \citenamefont
  {Boll}, \citenamefont {Dmitriev}, \citenamefont {Ezold}, \citenamefont
  {Felker}, \citenamefont {Gostic}, \citenamefont {Grzywacz}, \citenamefont
  {Hamilton}, \citenamefont {Henderson}, \citenamefont {Itkis}, \citenamefont
  {Miernik}, \citenamefont {Miller}, \citenamefont {Moody}, \citenamefont
  {Polyakov}, \citenamefont {Ramayya}, \citenamefont {Roberto}, \citenamefont
  {Ryabinin}, \citenamefont {Rykaczewski}, \citenamefont {Sagaidak},
  \citenamefont {Shaughnessy}, \citenamefont {Shirokovsky}, \citenamefont
  {Shumeiko}, \citenamefont {Stoyer}, \citenamefont {Stoyer}, \citenamefont
  {Subbotin}, \citenamefont {Sukhov}, \citenamefont {Tsyganov}, \citenamefont
  {Utyonkov}, \citenamefont {Voinov},\ and\ \citenamefont {Vostokin}}]{RN479}%
  \BibitemOpen
  \bibfield  {author} {\bibinfo {author} {\bibfnamefont {Y.~T.}\ \bibnamefont
  {Oganessian}}, \bibinfo {author} {\bibfnamefont {F.~S.}\ \bibnamefont
  {Abdullin}}, \bibinfo {author} {\bibfnamefont {C.}~\bibnamefont {Alexander}},
  \bibinfo {author} {\bibfnamefont {J.}~\bibnamefont {Binder}}, \bibinfo
  {author} {\bibfnamefont {R.~A.}\ \bibnamefont {Boll}}, \bibinfo {author}
  {\bibfnamefont {S.~N.}\ \bibnamefont {Dmitriev}}, \bibinfo {author}
  {\bibfnamefont {J.}~\bibnamefont {Ezold}}, \bibinfo {author} {\bibfnamefont
  {K.}~\bibnamefont {Felker}}, \bibinfo {author} {\bibfnamefont {J.~M.}\
  \bibnamefont {Gostic}}, \bibinfo {author} {\bibfnamefont {R.~K.}\
  \bibnamefont {Grzywacz}}, \bibinfo {author} {\bibfnamefont {J.~H.}\
  \bibnamefont {Hamilton}}, \bibinfo {author} {\bibfnamefont {R.~A.}\
  \bibnamefont {Henderson}}, \bibinfo {author} {\bibfnamefont {M.~G.}\
  \bibnamefont {Itkis}}, \bibinfo {author} {\bibfnamefont {K.}~\bibnamefont
  {Miernik}}, \bibinfo {author} {\bibfnamefont {D.}~\bibnamefont {Miller}},
  \bibinfo {author} {\bibfnamefont {K.~J.}\ \bibnamefont {Moody}}, \bibinfo
  {author} {\bibfnamefont {A.~N.}\ \bibnamefont {Polyakov}}, \bibinfo {author}
  {\bibfnamefont {A.~V.}\ \bibnamefont {Ramayya}}, \bibinfo {author}
  {\bibfnamefont {J.~B.}\ \bibnamefont {Roberto}}, \bibinfo {author}
  {\bibfnamefont {M.~A.}\ \bibnamefont {Ryabinin}}, \bibinfo {author}
  {\bibfnamefont {K.~P.}\ \bibnamefont {Rykaczewski}}, \bibinfo {author}
  {\bibfnamefont {R.~N.}\ \bibnamefont {Sagaidak}}, \bibinfo {author}
  {\bibfnamefont {D.~A.}\ \bibnamefont {Shaughnessy}}, \bibinfo {author}
  {\bibfnamefont {I.~V.}\ \bibnamefont {Shirokovsky}}, \bibinfo {author}
  {\bibfnamefont {M.~V.}\ \bibnamefont {Shumeiko}}, \bibinfo {author}
  {\bibfnamefont {M.~A.}\ \bibnamefont {Stoyer}}, \bibinfo {author}
  {\bibfnamefont {N.~J.}\ \bibnamefont {Stoyer}}, \bibinfo {author}
  {\bibfnamefont {V.~G.}\ \bibnamefont {Subbotin}}, \bibinfo {author}
  {\bibfnamefont {A.~M.}\ \bibnamefont {Sukhov}}, \bibinfo {author}
  {\bibfnamefont {Y.~S.}\ \bibnamefont {Tsyganov}}, \bibinfo {author}
  {\bibfnamefont {V.~K.}\ \bibnamefont {Utyonkov}}, \bibinfo {author}
  {\bibfnamefont {A.~A.}\ \bibnamefont {Voinov}},\ and\ \bibinfo {author}
  {\bibfnamefont {G.~K.}\ \bibnamefont {Vostokin}},\ }\href
  {https://doi.org/10.1103/PhysRevLett.109.162501} {\bibfield  {journal}
  {\bibinfo  {journal} {Physical Review Letters}\ }\textbf {\bibinfo {volume}
  {109}},\ \bibinfo {pages} {162501} (\bibinfo {year} {2012}{\natexlab{a}})},\
  \bibinfo {note} {pRL}\BibitemShut {NoStop}%
\bibitem [{\citenamefont {Ellison}\ \emph {et~al.}(2010)\citenamefont
  {Ellison}, \citenamefont {Gregorich}, \citenamefont {Berryman}, \citenamefont
  {Bleuel}, \citenamefont {Clark}, \citenamefont {Dragojević}, \citenamefont
  {Dvorak}, \citenamefont {Fallon}, \citenamefont {Fineman-Sotomayor},
  \citenamefont {Gates}, \citenamefont {Gothe}, \citenamefont {Lee},
  \citenamefont {Loveland}, \citenamefont {McLaughlin}, \citenamefont
  {Paschalis}, \citenamefont {Petri}, \citenamefont {Qian}, \citenamefont
  {Stavsetra}, \citenamefont {Wiedeking},\ and\ \citenamefont
  {Nitsche}}]{RN480}%
  \BibitemOpen
  \bibfield  {author} {\bibinfo {author} {\bibfnamefont {P.~A.}\ \bibnamefont
  {Ellison}}, \bibinfo {author} {\bibfnamefont {K.~E.}\ \bibnamefont
  {Gregorich}}, \bibinfo {author} {\bibfnamefont {J.~S.}\ \bibnamefont
  {Berryman}}, \bibinfo {author} {\bibfnamefont {D.~L.}\ \bibnamefont
  {Bleuel}}, \bibinfo {author} {\bibfnamefont {R.~M.}\ \bibnamefont {Clark}},
  \bibinfo {author} {\bibfnamefont {I.}~\bibnamefont {Dragojević}}, \bibinfo
  {author} {\bibfnamefont {J.}~\bibnamefont {Dvorak}}, \bibinfo {author}
  {\bibfnamefont {P.}~\bibnamefont {Fallon}}, \bibinfo {author} {\bibfnamefont
  {C.}~\bibnamefont {Fineman-Sotomayor}}, \bibinfo {author} {\bibfnamefont
  {J.~M.}\ \bibnamefont {Gates}}, \bibinfo {author} {\bibfnamefont {O.~R.}\
  \bibnamefont {Gothe}}, \bibinfo {author} {\bibfnamefont {I.~Y.}\ \bibnamefont
  {Lee}}, \bibinfo {author} {\bibfnamefont {W.~D.}\ \bibnamefont {Loveland}},
  \bibinfo {author} {\bibfnamefont {J.~P.}\ \bibnamefont {McLaughlin}},
  \bibinfo {author} {\bibfnamefont {S.}~\bibnamefont {Paschalis}}, \bibinfo
  {author} {\bibfnamefont {M.}~\bibnamefont {Petri}}, \bibinfo {author}
  {\bibfnamefont {J.}~\bibnamefont {Qian}}, \bibinfo {author} {\bibfnamefont
  {L.}~\bibnamefont {Stavsetra}}, \bibinfo {author} {\bibfnamefont
  {M.}~\bibnamefont {Wiedeking}},\ and\ \bibinfo {author} {\bibfnamefont
  {H.}~\bibnamefont {Nitsche}},\ }\href
  {https://doi.org/10.1103/PhysRevLett.105.182701} {\bibfield  {journal}
  {\bibinfo  {journal} {Physical Review Letters}\ }\textbf {\bibinfo {volume}
  {105}},\ \bibinfo {pages} {182701} (\bibinfo {year} {2010})},\ \bibinfo
  {note} {pRL}\BibitemShut {NoStop}%
\bibitem [{\citenamefont {Stavsetra}\ \emph {et~al.}(2009)\citenamefont
  {Stavsetra}, \citenamefont {Gregorich}, \citenamefont {Dvorak}, \citenamefont
  {Ellison}, \citenamefont {Dragojević}, \citenamefont {Garcia},\ and\
  \citenamefont {Nitsche}}]{RN481}%
  \BibitemOpen
  \bibfield  {author} {\bibinfo {author} {\bibfnamefont {L.}~\bibnamefont
  {Stavsetra}}, \bibinfo {author} {\bibfnamefont {K.~E.}\ \bibnamefont
  {Gregorich}}, \bibinfo {author} {\bibfnamefont {J.}~\bibnamefont {Dvorak}},
  \bibinfo {author} {\bibfnamefont {P.~A.}\ \bibnamefont {Ellison}}, \bibinfo
  {author} {\bibfnamefont {I.}~\bibnamefont {Dragojević}}, \bibinfo {author}
  {\bibfnamefont {M.~A.}\ \bibnamefont {Garcia}},\ and\ \bibinfo {author}
  {\bibfnamefont {H.}~\bibnamefont {Nitsche}},\ }\href
  {https://doi.org/10.1103/PhysRevLett.103.132502} {\bibfield  {journal}
  {\bibinfo  {journal} {Physical Review Letters}\ }\textbf {\bibinfo {volume}
  {103}},\ \bibinfo {pages} {132502} (\bibinfo {year} {2009})},\ \bibinfo
  {note} {pRL}\BibitemShut {NoStop}%
\bibitem [{\citenamefont {Düllmann}\ \emph {et~al.}(2010)\citenamefont
  {Düllmann}, \citenamefont {Schädel}, \citenamefont {Yakushev},
  \citenamefont {Türler}, \citenamefont {Eberhardt}, \citenamefont {Kratz},
  \citenamefont {Ackermann}, \citenamefont {Andersson}, \citenamefont {Block},
  \citenamefont {Brüchle}, \citenamefont {Dvorak}, \citenamefont {Essel},
  \citenamefont {Ellison}, \citenamefont {Even}, \citenamefont {Gates},
  \citenamefont {Gorshkov}, \citenamefont {Graeger}, \citenamefont {Gregorich},
  \citenamefont {Hartmann}, \citenamefont {Herzberg}, \citenamefont
  {Heßberger}, \citenamefont {Hild}, \citenamefont {Hübner}, \citenamefont
  {Jäger}, \citenamefont {Khuyagbaatar}, \citenamefont {Kindler},
  \citenamefont {Krier}, \citenamefont {Kurz}, \citenamefont {Lahiri},
  \citenamefont {Liebe}, \citenamefont {Lommel}, \citenamefont {Maiti},
  \citenamefont {Nitsche}, \citenamefont {Omtvedt}, \citenamefont {Parr},
  \citenamefont {Rudolph}, \citenamefont {Runke}, \citenamefont {Schausten},
  \citenamefont {Schimpf}, \citenamefont {Semchenkov}, \citenamefont {Steiner},
  \citenamefont {Thörle-Pospiech}, \citenamefont {Uusitalo}, \citenamefont
  {Wegrzecki},\ and\ \citenamefont {Wiehl}}]{RN482}%
  \BibitemOpen
  \bibfield  {author} {\bibinfo {author} {\bibfnamefont {C.~E.}\ \bibnamefont
  {Düllmann}}, \bibinfo {author} {\bibfnamefont {M.}~\bibnamefont {Schädel}},
  \bibinfo {author} {\bibfnamefont {A.}~\bibnamefont {Yakushev}}, \bibinfo
  {author} {\bibfnamefont {A.}~\bibnamefont {Türler}}, \bibinfo {author}
  {\bibfnamefont {K.}~\bibnamefont {Eberhardt}}, \bibinfo {author}
  {\bibfnamefont {J.~V.}\ \bibnamefont {Kratz}}, \bibinfo {author}
  {\bibfnamefont {D.}~\bibnamefont {Ackermann}}, \bibinfo {author}
  {\bibfnamefont {L.~L.}\ \bibnamefont {Andersson}}, \bibinfo {author}
  {\bibfnamefont {M.}~\bibnamefont {Block}}, \bibinfo {author} {\bibfnamefont
  {W.}~\bibnamefont {Brüchle}}, \bibinfo {author} {\bibfnamefont
  {J.}~\bibnamefont {Dvorak}}, \bibinfo {author} {\bibfnamefont {H.~G.}\
  \bibnamefont {Essel}}, \bibinfo {author} {\bibfnamefont {P.~A.}\ \bibnamefont
  {Ellison}}, \bibinfo {author} {\bibfnamefont {J.}~\bibnamefont {Even}},
  \bibinfo {author} {\bibfnamefont {J.~M.}\ \bibnamefont {Gates}}, \bibinfo
  {author} {\bibfnamefont {A.}~\bibnamefont {Gorshkov}}, \bibinfo {author}
  {\bibfnamefont {R.}~\bibnamefont {Graeger}}, \bibinfo {author} {\bibfnamefont
  {K.~E.}\ \bibnamefont {Gregorich}}, \bibinfo {author} {\bibfnamefont
  {W.}~\bibnamefont {Hartmann}}, \bibinfo {author} {\bibfnamefont {R.~D.}\
  \bibnamefont {Herzberg}}, \bibinfo {author} {\bibfnamefont {F.~P.}\
  \bibnamefont {Heßberger}}, \bibinfo {author} {\bibfnamefont
  {D.}~\bibnamefont {Hild}}, \bibinfo {author} {\bibfnamefont {A.}~\bibnamefont
  {Hübner}}, \bibinfo {author} {\bibfnamefont {E.}~\bibnamefont {Jäger}},
  \bibinfo {author} {\bibfnamefont {J.}~\bibnamefont {Khuyagbaatar}}, \bibinfo
  {author} {\bibfnamefont {B.}~\bibnamefont {Kindler}}, \bibinfo {author}
  {\bibfnamefont {J.}~\bibnamefont {Krier}}, \bibinfo {author} {\bibfnamefont
  {N.}~\bibnamefont {Kurz}}, \bibinfo {author} {\bibfnamefont {S.}~\bibnamefont
  {Lahiri}}, \bibinfo {author} {\bibfnamefont {D.}~\bibnamefont {Liebe}},
  \bibinfo {author} {\bibfnamefont {B.}~\bibnamefont {Lommel}}, \bibinfo
  {author} {\bibfnamefont {M.}~\bibnamefont {Maiti}}, \bibinfo {author}
  {\bibfnamefont {H.}~\bibnamefont {Nitsche}}, \bibinfo {author} {\bibfnamefont
  {J.~P.}\ \bibnamefont {Omtvedt}}, \bibinfo {author} {\bibfnamefont
  {E.}~\bibnamefont {Parr}}, \bibinfo {author} {\bibfnamefont {D.}~\bibnamefont
  {Rudolph}}, \bibinfo {author} {\bibfnamefont {J.}~\bibnamefont {Runke}},
  \bibinfo {author} {\bibfnamefont {B.}~\bibnamefont {Schausten}}, \bibinfo
  {author} {\bibfnamefont {E.}~\bibnamefont {Schimpf}}, \bibinfo {author}
  {\bibfnamefont {A.}~\bibnamefont {Semchenkov}}, \bibinfo {author}
  {\bibfnamefont {J.}~\bibnamefont {Steiner}}, \bibinfo {author} {\bibfnamefont
  {P.}~\bibnamefont {Thörle-Pospiech}}, \bibinfo {author} {\bibfnamefont
  {J.}~\bibnamefont {Uusitalo}}, \bibinfo {author} {\bibfnamefont
  {M.}~\bibnamefont {Wegrzecki}},\ and\ \bibinfo {author} {\bibfnamefont
  {N.}~\bibnamefont {Wiehl}},\ }\href
  {https://doi.org/10.1103/PhysRevLett.104.252701} {\bibfield  {journal}
  {\bibinfo  {journal} {Physical Review Letters}\ }\textbf {\bibinfo {volume}
  {104}},\ \bibinfo {pages} {252701} (\bibinfo {year} {2010})},\ \bibinfo
  {note} {pRL}\BibitemShut {NoStop}%
\bibitem [{\citenamefont {Hofmann}\ \emph {et~al.}(2007)\citenamefont
  {Hofmann}, \citenamefont {Ackermann}, \citenamefont {Antalic}, \citenamefont
  {Burkhard}, \citenamefont {Comas}, \citenamefont {Dressler}, \citenamefont
  {Gan}, \citenamefont {Heinz}, \citenamefont {Heredia}, \citenamefont
  {Heßberger}, \citenamefont {Khuyagbaatar}, \citenamefont {Kindler},
  \citenamefont {Kojouharov}, \citenamefont {Kuusiniemi}, \citenamefont
  {Leino}, \citenamefont {Lommel}, \citenamefont {Mann}, \citenamefont
  {Münzenberg}, \citenamefont {Nishio}, \citenamefont {Popeko}, \citenamefont
  {Saro}, \citenamefont {Schött}, \citenamefont {Streicher}, \citenamefont
  {Sulignano}, \citenamefont {Uusitalo}, \citenamefont {Venhart},\ and\
  \citenamefont {Yeremin}}]{RN483}%
  \BibitemOpen
  \bibfield  {author} {\bibinfo {author} {\bibfnamefont {S.}~\bibnamefont
  {Hofmann}}, \bibinfo {author} {\bibfnamefont {D.}~\bibnamefont {Ackermann}},
  \bibinfo {author} {\bibfnamefont {S.}~\bibnamefont {Antalic}}, \bibinfo
  {author} {\bibfnamefont {H.~G.}\ \bibnamefont {Burkhard}}, \bibinfo {author}
  {\bibfnamefont {V.~F.}\ \bibnamefont {Comas}}, \bibinfo {author}
  {\bibfnamefont {R.}~\bibnamefont {Dressler}}, \bibinfo {author}
  {\bibfnamefont {Z.}~\bibnamefont {Gan}}, \bibinfo {author} {\bibfnamefont
  {S.}~\bibnamefont {Heinz}}, \bibinfo {author} {\bibfnamefont {J.~A.}\
  \bibnamefont {Heredia}}, \bibinfo {author} {\bibfnamefont {F.~P.}\
  \bibnamefont {Heßberger}}, \bibinfo {author} {\bibfnamefont
  {J.}~\bibnamefont {Khuyagbaatar}}, \bibinfo {author} {\bibfnamefont
  {B.}~\bibnamefont {Kindler}}, \bibinfo {author} {\bibfnamefont
  {I.}~\bibnamefont {Kojouharov}}, \bibinfo {author} {\bibfnamefont
  {P.}~\bibnamefont {Kuusiniemi}}, \bibinfo {author} {\bibfnamefont
  {M.}~\bibnamefont {Leino}}, \bibinfo {author} {\bibfnamefont
  {B.}~\bibnamefont {Lommel}}, \bibinfo {author} {\bibfnamefont
  {R.}~\bibnamefont {Mann}}, \bibinfo {author} {\bibfnamefont {G.}~\bibnamefont
  {Münzenberg}}, \bibinfo {author} {\bibfnamefont {K.}~\bibnamefont {Nishio}},
  \bibinfo {author} {\bibfnamefont {A.~G.}\ \bibnamefont {Popeko}}, \bibinfo
  {author} {\bibfnamefont {S.}~\bibnamefont {Saro}}, \bibinfo {author}
  {\bibfnamefont {H.~J.}\ \bibnamefont {Schött}}, \bibinfo {author}
  {\bibfnamefont {B.}~\bibnamefont {Streicher}}, \bibinfo {author}
  {\bibfnamefont {B.}~\bibnamefont {Sulignano}}, \bibinfo {author}
  {\bibfnamefont {J.}~\bibnamefont {Uusitalo}}, \bibinfo {author}
  {\bibfnamefont {M.}~\bibnamefont {Venhart}},\ and\ \bibinfo {author}
  {\bibfnamefont {A.~V.}\ \bibnamefont {Yeremin}},\ }\href
  {https://doi.org/10.1140/epja/i2007-10373-x} {\bibfield  {journal} {\bibinfo
  {journal} {The European Physical Journal A}\ }\textbf {\bibinfo {volume}
  {32}},\ \bibinfo {pages} {251–260} (\bibinfo {year} {2007})}\BibitemShut
  {NoStop}%
\bibitem [{\citenamefont {Utyonkov}\ \emph {et~al.}(2015)\citenamefont
  {Utyonkov}, \citenamefont {Brewer}, \citenamefont {Oganessian}, \citenamefont
  {Rykaczewski}, \citenamefont {Abdullin}, \citenamefont {Dmitriev},
  \citenamefont {Grzywacz}, \citenamefont {Itkis}, \citenamefont {Miernik},
  \citenamefont {Polyakov}, \citenamefont {Roberto}, \citenamefont {Sagaidak},
  \citenamefont {Shirokovsky}, \citenamefont {Shumeiko}, \citenamefont
  {Tsyganov}, \citenamefont {Voinov}, \citenamefont {Subbotin}, \citenamefont
  {Sukhov}, \citenamefont {Sabel'nikov}, \citenamefont {Vostokin},
  \citenamefont {Hamilton}, \citenamefont {Stoyer},\ and\ \citenamefont
  {Strauss}}]{RN484}%
  \BibitemOpen
  \bibfield  {author} {\bibinfo {author} {\bibfnamefont {V.~K.}\ \bibnamefont
  {Utyonkov}}, \bibinfo {author} {\bibfnamefont {N.~T.}\ \bibnamefont
  {Brewer}}, \bibinfo {author} {\bibfnamefont {Y.~T.}\ \bibnamefont
  {Oganessian}}, \bibinfo {author} {\bibfnamefont {K.~P.}\ \bibnamefont
  {Rykaczewski}}, \bibinfo {author} {\bibfnamefont {F.~S.}\ \bibnamefont
  {Abdullin}}, \bibinfo {author} {\bibfnamefont {S.~N.}\ \bibnamefont
  {Dmitriev}}, \bibinfo {author} {\bibfnamefont {R.~K.}\ \bibnamefont
  {Grzywacz}}, \bibinfo {author} {\bibfnamefont {M.~G.}\ \bibnamefont {Itkis}},
  \bibinfo {author} {\bibfnamefont {K.}~\bibnamefont {Miernik}}, \bibinfo
  {author} {\bibfnamefont {A.~N.}\ \bibnamefont {Polyakov}}, \bibinfo {author}
  {\bibfnamefont {J.~B.}\ \bibnamefont {Roberto}}, \bibinfo {author}
  {\bibfnamefont {R.~N.}\ \bibnamefont {Sagaidak}}, \bibinfo {author}
  {\bibfnamefont {I.~V.}\ \bibnamefont {Shirokovsky}}, \bibinfo {author}
  {\bibfnamefont {M.~V.}\ \bibnamefont {Shumeiko}}, \bibinfo {author}
  {\bibfnamefont {Y.~S.}\ \bibnamefont {Tsyganov}}, \bibinfo {author}
  {\bibfnamefont {A.~A.}\ \bibnamefont {Voinov}}, \bibinfo {author}
  {\bibfnamefont {V.~G.}\ \bibnamefont {Subbotin}}, \bibinfo {author}
  {\bibfnamefont {A.~M.}\ \bibnamefont {Sukhov}}, \bibinfo {author}
  {\bibfnamefont {A.~V.}\ \bibnamefont {Sabel'nikov}}, \bibinfo {author}
  {\bibfnamefont {G.~K.}\ \bibnamefont {Vostokin}}, \bibinfo {author}
  {\bibfnamefont {J.~H.}\ \bibnamefont {Hamilton}}, \bibinfo {author}
  {\bibfnamefont {M.~A.}\ \bibnamefont {Stoyer}},\ and\ \bibinfo {author}
  {\bibfnamefont {S.~Y.}\ \bibnamefont {Strauss}},\ }\href
  {https://doi.org/10.1103/PhysRevC.92.034609} {\bibfield  {journal} {\bibinfo
  {journal} {Physical Review C}\ }\textbf {\bibinfo {volume} {92}},\ \bibinfo
  {pages} {034609} (\bibinfo {year} {2015})},\ \bibinfo {note}
  {pRC}\BibitemShut {NoStop}%
\bibitem [{\citenamefont {Hofmann}\ \emph {et~al.}(2012)\citenamefont
  {Hofmann}, \citenamefont {Heinz}, \citenamefont {Mann}, \citenamefont
  {Maurer}, \citenamefont {Khuyagbaatar}, \citenamefont {Ackermann},
  \citenamefont {Antalic}, \citenamefont {Barth}, \citenamefont {Block},
  \citenamefont {Burkhard}, \citenamefont {Comas}, \citenamefont {Dahl},
  \citenamefont {Eberhardt}, \citenamefont {Gostic}, \citenamefont {Henderson},
  \citenamefont {Heredia}, \citenamefont {Heßberger}, \citenamefont
  {Kenneally}, \citenamefont {Kindler}, \citenamefont {Kojouharov},
  \citenamefont {Kratz}, \citenamefont {Lang}, \citenamefont {Leino},
  \citenamefont {Lommel}, \citenamefont {Moody}, \citenamefont {Münzenberg},
  \citenamefont {Nelson}, \citenamefont {Nishio}, \citenamefont {Popeko},
  \citenamefont {Runke}, \citenamefont {Saro}, \citenamefont {Shaughnessy},
  \citenamefont {Stoyer}, \citenamefont {Thörle-Pospiech}, \citenamefont
  {Tinschert}, \citenamefont {Trautmann}, \citenamefont {Uusitalo},
  \citenamefont {Wilk},\ and\ \citenamefont {Yeremin}}]{RN485}%
  \BibitemOpen
  \bibfield  {author} {\bibinfo {author} {\bibfnamefont {S.}~\bibnamefont
  {Hofmann}}, \bibinfo {author} {\bibfnamefont {S.}~\bibnamefont {Heinz}},
  \bibinfo {author} {\bibfnamefont {R.}~\bibnamefont {Mann}}, \bibinfo {author}
  {\bibfnamefont {J.}~\bibnamefont {Maurer}}, \bibinfo {author} {\bibfnamefont
  {J.}~\bibnamefont {Khuyagbaatar}}, \bibinfo {author} {\bibfnamefont
  {D.}~\bibnamefont {Ackermann}}, \bibinfo {author} {\bibfnamefont
  {S.}~\bibnamefont {Antalic}}, \bibinfo {author} {\bibfnamefont
  {W.}~\bibnamefont {Barth}}, \bibinfo {author} {\bibfnamefont
  {M.}~\bibnamefont {Block}}, \bibinfo {author} {\bibfnamefont {H.~G.}\
  \bibnamefont {Burkhard}}, \bibinfo {author} {\bibfnamefont {V.~F.}\
  \bibnamefont {Comas}}, \bibinfo {author} {\bibfnamefont {L.}~\bibnamefont
  {Dahl}}, \bibinfo {author} {\bibfnamefont {K.}~\bibnamefont {Eberhardt}},
  \bibinfo {author} {\bibfnamefont {J.}~\bibnamefont {Gostic}}, \bibinfo
  {author} {\bibfnamefont {R.~A.}\ \bibnamefont {Henderson}}, \bibinfo {author}
  {\bibfnamefont {J.~A.}\ \bibnamefont {Heredia}}, \bibinfo {author}
  {\bibfnamefont {F.~P.}\ \bibnamefont {Heßberger}}, \bibinfo {author}
  {\bibfnamefont {J.~M.}\ \bibnamefont {Kenneally}}, \bibinfo {author}
  {\bibfnamefont {B.}~\bibnamefont {Kindler}}, \bibinfo {author} {\bibfnamefont
  {I.}~\bibnamefont {Kojouharov}}, \bibinfo {author} {\bibfnamefont {J.~V.}\
  \bibnamefont {Kratz}}, \bibinfo {author} {\bibfnamefont {R.}~\bibnamefont
  {Lang}}, \bibinfo {author} {\bibfnamefont {M.}~\bibnamefont {Leino}},
  \bibinfo {author} {\bibfnamefont {B.}~\bibnamefont {Lommel}}, \bibinfo
  {author} {\bibfnamefont {K.~J.}\ \bibnamefont {Moody}}, \bibinfo {author}
  {\bibfnamefont {G.}~\bibnamefont {Münzenberg}}, \bibinfo {author}
  {\bibfnamefont {S.~L.}\ \bibnamefont {Nelson}}, \bibinfo {author}
  {\bibfnamefont {K.}~\bibnamefont {Nishio}}, \bibinfo {author} {\bibfnamefont
  {A.~G.}\ \bibnamefont {Popeko}}, \bibinfo {author} {\bibfnamefont
  {J.}~\bibnamefont {Runke}}, \bibinfo {author} {\bibfnamefont
  {S.}~\bibnamefont {Saro}}, \bibinfo {author} {\bibfnamefont {D.~A.}\
  \bibnamefont {Shaughnessy}}, \bibinfo {author} {\bibfnamefont {M.~A.}\
  \bibnamefont {Stoyer}}, \bibinfo {author} {\bibfnamefont {P.}~\bibnamefont
  {Thörle-Pospiech}}, \bibinfo {author} {\bibfnamefont {K.}~\bibnamefont
  {Tinschert}}, \bibinfo {author} {\bibfnamefont {N.}~\bibnamefont
  {Trautmann}}, \bibinfo {author} {\bibfnamefont {J.}~\bibnamefont {Uusitalo}},
  \bibinfo {author} {\bibfnamefont {P.~A.}\ \bibnamefont {Wilk}},\ and\
  \bibinfo {author} {\bibfnamefont {A.~V.}\ \bibnamefont {Yeremin}},\ }\href
  {https://doi.org/10.1140/epja/i2012-12062-1} {\bibfield  {journal} {\bibinfo
  {journal} {The European Physical Journal A}\ }\textbf {\bibinfo {volume}
  {48}},\ \bibinfo {pages} {62} (\bibinfo {year} {2012})}\BibitemShut {NoStop}%
\bibitem [{\citenamefont {Oganessian}\ \emph
  {et~al.}(2004{\natexlab{c}})\citenamefont {Oganessian}, \citenamefont
  {Utyonkov}, \citenamefont {Lobanov}, \citenamefont {Abdullin}, \citenamefont
  {Polyakov}, \citenamefont {Shirokovsky}, \citenamefont {Tsyganov},
  \citenamefont {Gulbekian}, \citenamefont {Bogomolov}, \citenamefont {Gikal},
  \citenamefont {Mezentsev}, \citenamefont {Iliev}, \citenamefont {Subbotin},
  \citenamefont {Sukhov}, \citenamefont {Voinov}, \citenamefont {Buklanov},
  \citenamefont {Subotic}, \citenamefont {Zagrebaev}, \citenamefont {Itkis},
  \citenamefont {Patin}, \citenamefont {Moody}, \citenamefont {Wild},
  \citenamefont {Stoyer}, \citenamefont {Stoyer}, \citenamefont {Shaughnessy},
  \citenamefont {Kenneally},\ and\ \citenamefont {Lougheed}}]{RN486}%
  \BibitemOpen
  \bibfield  {author} {\bibinfo {author} {\bibfnamefont {Y.~T.}\ \bibnamefont
  {Oganessian}}, \bibinfo {author} {\bibfnamefont {V.~K.}\ \bibnamefont
  {Utyonkov}}, \bibinfo {author} {\bibfnamefont {Y.~V.}\ \bibnamefont
  {Lobanov}}, \bibinfo {author} {\bibfnamefont {F.~S.}\ \bibnamefont
  {Abdullin}}, \bibinfo {author} {\bibfnamefont {A.~N.}\ \bibnamefont
  {Polyakov}}, \bibinfo {author} {\bibfnamefont {I.~V.}\ \bibnamefont
  {Shirokovsky}}, \bibinfo {author} {\bibfnamefont {Y.~S.}\ \bibnamefont
  {Tsyganov}}, \bibinfo {author} {\bibfnamefont {G.~G.}\ \bibnamefont
  {Gulbekian}}, \bibinfo {author} {\bibfnamefont {S.~L.}\ \bibnamefont
  {Bogomolov}}, \bibinfo {author} {\bibfnamefont {B.~N.}\ \bibnamefont
  {Gikal}}, \bibinfo {author} {\bibfnamefont {A.~N.}\ \bibnamefont
  {Mezentsev}}, \bibinfo {author} {\bibfnamefont {S.}~\bibnamefont {Iliev}},
  \bibinfo {author} {\bibfnamefont {V.~G.}\ \bibnamefont {Subbotin}}, \bibinfo
  {author} {\bibfnamefont {A.~M.}\ \bibnamefont {Sukhov}}, \bibinfo {author}
  {\bibfnamefont {A.~A.}\ \bibnamefont {Voinov}}, \bibinfo {author}
  {\bibfnamefont {G.~V.}\ \bibnamefont {Buklanov}}, \bibinfo {author}
  {\bibfnamefont {K.}~\bibnamefont {Subotic}}, \bibinfo {author} {\bibfnamefont
  {V.~I.}\ \bibnamefont {Zagrebaev}}, \bibinfo {author} {\bibfnamefont {M.~G.}\
  \bibnamefont {Itkis}}, \bibinfo {author} {\bibfnamefont {J.~B.}\ \bibnamefont
  {Patin}}, \bibinfo {author} {\bibfnamefont {K.~J.}\ \bibnamefont {Moody}},
  \bibinfo {author} {\bibfnamefont {J.~F.}\ \bibnamefont {Wild}}, \bibinfo
  {author} {\bibfnamefont {M.~A.}\ \bibnamefont {Stoyer}}, \bibinfo {author}
  {\bibfnamefont {N.~J.}\ \bibnamefont {Stoyer}}, \bibinfo {author}
  {\bibfnamefont {D.~A.}\ \bibnamefont {Shaughnessy}}, \bibinfo {author}
  {\bibfnamefont {J.~M.}\ \bibnamefont {Kenneally}},\ and\ \bibinfo {author}
  {\bibfnamefont {R.~W.}\ \bibnamefont {Lougheed}},\ }\href
  {https://doi.org/10.1103/PhysRevC.69.054607} {\bibfield  {journal} {\bibinfo
  {journal} {Physical Review C}\ }\textbf {\bibinfo {volume} {69}},\ \bibinfo
  {pages} {054607} (\bibinfo {year} {2004}{\natexlab{c}})},\ \bibinfo {note}
  {pRC}\BibitemShut {NoStop}%
\bibitem [{\citenamefont {Oganessian}\ \emph
  {et~al.}(2012{\natexlab{b}})\citenamefont {Oganessian}, \citenamefont
  {Abdullin}, \citenamefont {Dmitriev}, \citenamefont {Gostic}, \citenamefont
  {Hamilton}, \citenamefont {Henderson}, \citenamefont {Itkis}, \citenamefont
  {Moody}, \citenamefont {Polyakov}, \citenamefont {Ramayya}, \citenamefont
  {Roberto}, \citenamefont {Rykaczewski}, \citenamefont {Sagaidak},
  \citenamefont {Shaughnessy}, \citenamefont {Shirokovsky}, \citenamefont
  {Stoyer}, \citenamefont {Subbotin}, \citenamefont {Sukhov}, \citenamefont
  {Tsyganov}, \citenamefont {Utyonkov}, \citenamefont {Voinov},\ and\
  \citenamefont {Vostokin}}]{RN487}%
  \BibitemOpen
  \bibfield  {author} {\bibinfo {author} {\bibfnamefont {Y.~T.}\ \bibnamefont
  {Oganessian}}, \bibinfo {author} {\bibfnamefont {F.~S.}\ \bibnamefont
  {Abdullin}}, \bibinfo {author} {\bibfnamefont {S.~N.}\ \bibnamefont
  {Dmitriev}}, \bibinfo {author} {\bibfnamefont {J.~M.}\ \bibnamefont
  {Gostic}}, \bibinfo {author} {\bibfnamefont {J.~H.}\ \bibnamefont
  {Hamilton}}, \bibinfo {author} {\bibfnamefont {R.~A.}\ \bibnamefont
  {Henderson}}, \bibinfo {author} {\bibfnamefont {M.~G.}\ \bibnamefont
  {Itkis}}, \bibinfo {author} {\bibfnamefont {K.~J.}\ \bibnamefont {Moody}},
  \bibinfo {author} {\bibfnamefont {A.~N.}\ \bibnamefont {Polyakov}}, \bibinfo
  {author} {\bibfnamefont {A.~V.}\ \bibnamefont {Ramayya}}, \bibinfo {author}
  {\bibfnamefont {J.~B.}\ \bibnamefont {Roberto}}, \bibinfo {author}
  {\bibfnamefont {K.~P.}\ \bibnamefont {Rykaczewski}}, \bibinfo {author}
  {\bibfnamefont {R.~N.}\ \bibnamefont {Sagaidak}}, \bibinfo {author}
  {\bibfnamefont {D.~A.}\ \bibnamefont {Shaughnessy}}, \bibinfo {author}
  {\bibfnamefont {I.~V.}\ \bibnamefont {Shirokovsky}}, \bibinfo {author}
  {\bibfnamefont {M.~A.}\ \bibnamefont {Stoyer}}, \bibinfo {author}
  {\bibfnamefont {V.~G.}\ \bibnamefont {Subbotin}}, \bibinfo {author}
  {\bibfnamefont {A.~M.}\ \bibnamefont {Sukhov}}, \bibinfo {author}
  {\bibfnamefont {Y.~S.}\ \bibnamefont {Tsyganov}}, \bibinfo {author}
  {\bibfnamefont {V.~K.}\ \bibnamefont {Utyonkov}}, \bibinfo {author}
  {\bibfnamefont {A.~A.}\ \bibnamefont {Voinov}},\ and\ \bibinfo {author}
  {\bibfnamefont {G.~K.}\ \bibnamefont {Vostokin}},\ }\href
  {https://doi.org/10.1103/PhysRevLett.108.022502} {\bibfield  {journal}
  {\bibinfo  {journal} {Physical Review Letters}\ }\textbf {\bibinfo {volume}
  {108}},\ \bibinfo {pages} {022502} (\bibinfo {year} {2012}{\natexlab{b}})},\
  \bibinfo {note} {pRL}\BibitemShut {NoStop}%
\bibitem [{\citenamefont {Shen}\ \emph {et~al.}(1987)\citenamefont {Shen},
  \citenamefont {Albinski}, \citenamefont {Gobbi}, \citenamefont {Gralla},
  \citenamefont {Hildenbrand}, \citenamefont {Herrmann}, \citenamefont
  {Kuzminski}, \citenamefont {Müller}, \citenamefont {Stelzer}, \citenamefont
  {Tke}, \citenamefont {Back}, \citenamefont {Bjrnholm},\ and\ \citenamefont
  {Srensen}}]{RN561}%
  \BibitemOpen
  \bibfield  {author} {\bibinfo {author} {\bibfnamefont {W.~Q.}\ \bibnamefont
  {Shen}}, \bibinfo {author} {\bibfnamefont {J.}~\bibnamefont {Albinski}},
  \bibinfo {author} {\bibfnamefont {A.}~\bibnamefont {Gobbi}}, \bibinfo
  {author} {\bibfnamefont {S.}~\bibnamefont {Gralla}}, \bibinfo {author}
  {\bibfnamefont {K.~D.}\ \bibnamefont {Hildenbrand}}, \bibinfo {author}
  {\bibfnamefont {N.}~\bibnamefont {Herrmann}}, \bibinfo {author}
  {\bibfnamefont {J.}~\bibnamefont {Kuzminski}}, \bibinfo {author}
  {\bibfnamefont {W.~F.~J.}\ \bibnamefont {Müller}}, \bibinfo {author}
  {\bibfnamefont {H.}~\bibnamefont {Stelzer}}, \bibinfo {author} {\bibfnamefont
  {J.}~\bibnamefont {Tke}}, \bibinfo {author} {\bibfnamefont {B.~B.}\
  \bibnamefont {Back}}, \bibinfo {author} {\bibfnamefont {S.}~\bibnamefont
  {Bjrnholm}},\ and\ \bibinfo {author} {\bibfnamefont {S.~P.}\ \bibnamefont
  {Srensen}},\ }\href {https://doi.org/10.1103/PhysRevC.36.115} {\bibfield
  {journal} {\bibinfo  {journal} {Physical Review C}\ }\textbf {\bibinfo
  {volume} {36}},\ \bibinfo {pages} {115–142} (\bibinfo {year} {1987})},\
  \bibinfo {note} {pRC}\BibitemShut {NoStop}%
\bibitem [{\citenamefont {Oganessian}\ \emph
  {et~al.}(2022{\natexlab{a}})\citenamefont {Oganessian}, \citenamefont
  {Utyonkov}, \citenamefont {Kovrizhnykh}, \citenamefont {Abdullin},
  \citenamefont {Dmitriev}, \citenamefont {Ibadullayev}, \citenamefont {Itkis},
  \citenamefont {Kuznetsov}, \citenamefont {Petrushkin}, \citenamefont
  {Podshibiakin}, \citenamefont {Polyakov}, \citenamefont {Popeko},
  \citenamefont {Sagaidak}, \citenamefont {Schlattauer}, \citenamefont
  {Shirokovski}, \citenamefont {Shubin}, \citenamefont {Shumeiko},
  \citenamefont {Solovyev}, \citenamefont {Tsyganov}, \citenamefont {Voinov},
  \citenamefont {Subbotin}, \citenamefont {Bodrov}, \citenamefont
  {Sabel'nikov}, \citenamefont {Khalkin}, \citenamefont {Zlokazov},
  \citenamefont {Rykaczewski}, \citenamefont {King}, \citenamefont {Roberto},
  \citenamefont {Brewer}, \citenamefont {Grzywacz}, \citenamefont {Gan},
  \citenamefont {Zhang}, \citenamefont {Huang},\ and\ \citenamefont
  {Yang}}]{RN565}%
  \BibitemOpen
  \bibfield  {author} {\bibinfo {author} {\bibfnamefont {Y.~T.}\ \bibnamefont
  {Oganessian}}, \bibinfo {author} {\bibfnamefont {V.~K.}\ \bibnamefont
  {Utyonkov}}, \bibinfo {author} {\bibfnamefont {N.~D.}\ \bibnamefont
  {Kovrizhnykh}}, \bibinfo {author} {\bibfnamefont {F.~S.}\ \bibnamefont
  {Abdullin}}, \bibinfo {author} {\bibfnamefont {S.~N.}\ \bibnamefont
  {Dmitriev}}, \bibinfo {author} {\bibfnamefont {D.}~\bibnamefont
  {Ibadullayev}}, \bibinfo {author} {\bibfnamefont {M.~G.}\ \bibnamefont
  {Itkis}}, \bibinfo {author} {\bibfnamefont {D.~A.}\ \bibnamefont
  {Kuznetsov}}, \bibinfo {author} {\bibfnamefont {O.~V.}\ \bibnamefont
  {Petrushkin}}, \bibinfo {author} {\bibfnamefont {A.~V.}\ \bibnamefont
  {Podshibiakin}}, \bibinfo {author} {\bibfnamefont {A.~N.}\ \bibnamefont
  {Polyakov}}, \bibinfo {author} {\bibfnamefont {A.~G.}\ \bibnamefont
  {Popeko}}, \bibinfo {author} {\bibfnamefont {R.~N.}\ \bibnamefont
  {Sagaidak}}, \bibinfo {author} {\bibfnamefont {L.}~\bibnamefont
  {Schlattauer}}, \bibinfo {author} {\bibfnamefont {I.~V.}\ \bibnamefont
  {Shirokovski}}, \bibinfo {author} {\bibfnamefont {V.~D.}\ \bibnamefont
  {Shubin}}, \bibinfo {author} {\bibfnamefont {M.~V.}\ \bibnamefont
  {Shumeiko}}, \bibinfo {author} {\bibfnamefont {D.~I.}\ \bibnamefont
  {Solovyev}}, \bibinfo {author} {\bibfnamefont {Y.~S.}\ \bibnamefont
  {Tsyganov}}, \bibinfo {author} {\bibfnamefont {A.~A.}\ \bibnamefont
  {Voinov}}, \bibinfo {author} {\bibfnamefont {V.~G.}\ \bibnamefont
  {Subbotin}}, \bibinfo {author} {\bibfnamefont {A.~Y.}\ \bibnamefont
  {Bodrov}}, \bibinfo {author} {\bibfnamefont {A.~V.}\ \bibnamefont
  {Sabel'nikov}}, \bibinfo {author} {\bibfnamefont {A.~V.}\ \bibnamefont
  {Khalkin}}, \bibinfo {author} {\bibfnamefont {V.~B.}\ \bibnamefont
  {Zlokazov}}, \bibinfo {author} {\bibfnamefont {K.~P.}\ \bibnamefont
  {Rykaczewski}}, \bibinfo {author} {\bibfnamefont {T.~T.}\ \bibnamefont
  {King}}, \bibinfo {author} {\bibfnamefont {J.~B.}\ \bibnamefont {Roberto}},
  \bibinfo {author} {\bibfnamefont {N.~T.}\ \bibnamefont {Brewer}}, \bibinfo
  {author} {\bibfnamefont {R.~K.}\ \bibnamefont {Grzywacz}}, \bibinfo {author}
  {\bibfnamefont {Z.~G.}\ \bibnamefont {Gan}}, \bibinfo {author} {\bibfnamefont
  {Z.~Y.}\ \bibnamefont {Zhang}}, \bibinfo {author} {\bibfnamefont {M.~H.}\
  \bibnamefont {Huang}},\ and\ \bibinfo {author} {\bibfnamefont {H.~B.}\
  \bibnamefont {Yang}},\ }\href {https://doi.org/10.1103/PhysRevC.106.L031301}
  {\bibfield  {journal} {\bibinfo  {journal} {Physical Review C}\ }\textbf
  {\bibinfo {volume} {106}},\ \bibinfo {pages} {L031301} (\bibinfo {year}
  {2022}{\natexlab{a}})},\ \bibinfo {note} {pRC}\BibitemShut {NoStop}%
\bibitem [{\citenamefont {Oganessian}\ \emph
  {et~al.}(2022{\natexlab{b}})\citenamefont {Oganessian}, \citenamefont
  {Utyonkov}, \citenamefont {Ibadullayev}, \citenamefont {Abdullin},
  \citenamefont {Dmitriev}, \citenamefont {Itkis}, \citenamefont {Karpov},
  \citenamefont {Kovrizhnykh}, \citenamefont {Kuznetsov}, \citenamefont
  {Petrushkin}, \citenamefont {Podshibiakin}, \citenamefont {Polyakov},
  \citenamefont {Popeko}, \citenamefont {Sagaidak}, \citenamefont
  {Schlattauer}, \citenamefont {Shubin}, \citenamefont {Shumeiko},
  \citenamefont {Solovyev}, \citenamefont {Tsyganov}, \citenamefont {Voinov},
  \citenamefont {Subbotin}, \citenamefont {Bodrov}, \citenamefont
  {Sabel'nikov}, \citenamefont {Lindner}, \citenamefont {Rykaczewski},
  \citenamefont {King}, \citenamefont {Roberto}, \citenamefont {Brewer},
  \citenamefont {Grzywacz}, \citenamefont {Gan}, \citenamefont {Zhang},
  \citenamefont {Huang},\ and\ \citenamefont {Yang}}]{RN566}%
  \BibitemOpen
  \bibfield  {author} {\bibinfo {author} {\bibfnamefont {Y.~T.}\ \bibnamefont
  {Oganessian}}, \bibinfo {author} {\bibfnamefont {V.~K.}\ \bibnamefont
  {Utyonkov}}, \bibinfo {author} {\bibfnamefont {D.}~\bibnamefont
  {Ibadullayev}}, \bibinfo {author} {\bibfnamefont {F.~S.}\ \bibnamefont
  {Abdullin}}, \bibinfo {author} {\bibfnamefont {S.~N.}\ \bibnamefont
  {Dmitriev}}, \bibinfo {author} {\bibfnamefont {M.~G.}\ \bibnamefont {Itkis}},
  \bibinfo {author} {\bibfnamefont {A.~V.}\ \bibnamefont {Karpov}}, \bibinfo
  {author} {\bibfnamefont {N.~D.}\ \bibnamefont {Kovrizhnykh}}, \bibinfo
  {author} {\bibfnamefont {D.~A.}\ \bibnamefont {Kuznetsov}}, \bibinfo {author}
  {\bibfnamefont {O.~V.}\ \bibnamefont {Petrushkin}}, \bibinfo {author}
  {\bibfnamefont {A.~V.}\ \bibnamefont {Podshibiakin}}, \bibinfo {author}
  {\bibfnamefont {A.~N.}\ \bibnamefont {Polyakov}}, \bibinfo {author}
  {\bibfnamefont {A.~G.}\ \bibnamefont {Popeko}}, \bibinfo {author}
  {\bibfnamefont {R.~N.}\ \bibnamefont {Sagaidak}}, \bibinfo {author}
  {\bibfnamefont {L.}~\bibnamefont {Schlattauer}}, \bibinfo {author}
  {\bibfnamefont {V.~D.}\ \bibnamefont {Shubin}}, \bibinfo {author}
  {\bibfnamefont {M.~V.}\ \bibnamefont {Shumeiko}}, \bibinfo {author}
  {\bibfnamefont {D.~I.}\ \bibnamefont {Solovyev}}, \bibinfo {author}
  {\bibfnamefont {Y.~S.}\ \bibnamefont {Tsyganov}}, \bibinfo {author}
  {\bibfnamefont {A.~A.}\ \bibnamefont {Voinov}}, \bibinfo {author}
  {\bibfnamefont {V.~G.}\ \bibnamefont {Subbotin}}, \bibinfo {author}
  {\bibfnamefont {A.~Y.}\ \bibnamefont {Bodrov}}, \bibinfo {author}
  {\bibfnamefont {A.~V.}\ \bibnamefont {Sabel'nikov}}, \bibinfo {author}
  {\bibfnamefont {A.}~\bibnamefont {Lindner}}, \bibinfo {author} {\bibfnamefont
  {K.~P.}\ \bibnamefont {Rykaczewski}}, \bibinfo {author} {\bibfnamefont
  {T.~T.}\ \bibnamefont {King}}, \bibinfo {author} {\bibfnamefont {J.~B.}\
  \bibnamefont {Roberto}}, \bibinfo {author} {\bibfnamefont {N.~T.}\
  \bibnamefont {Brewer}}, \bibinfo {author} {\bibfnamefont {R.~K.}\
  \bibnamefont {Grzywacz}}, \bibinfo {author} {\bibfnamefont {Z.~G.}\
  \bibnamefont {Gan}}, \bibinfo {author} {\bibfnamefont {Z.~Y.}\ \bibnamefont
  {Zhang}}, \bibinfo {author} {\bibfnamefont {M.~H.}\ \bibnamefont {Huang}},\
  and\ \bibinfo {author} {\bibfnamefont {H.~B.}\ \bibnamefont {Yang}},\ }\href
  {https://doi.org/10.1103/PhysRevC.106.024612} {\bibfield  {journal} {\bibinfo
   {journal} {Physical Review C}\ }\textbf {\bibinfo {volume} {106}},\ \bibinfo
  {pages} {024612} (\bibinfo {year} {2022}{\natexlab{b}})},\ \bibinfo {note}
  {pRC}\BibitemShut {NoStop}%
\bibitem [{\citenamefont {Oganessian}\ \emph {et~al.}(2026)\citenamefont
  {Oganessian}, \citenamefont {Utyonkov}, \citenamefont {Solovyev},
  \citenamefont {Abdullin}, \citenamefont {Dmitriev}, \citenamefont
  {Ibadullayev}, \citenamefont {Itkis}, \citenamefont {Kovrizhnykh},
  \citenamefont {Kuznetsov}, \citenamefont {Petrushkin}, \citenamefont
  {Podshibiakin}, \citenamefont {Polyakov}, \citenamefont {Popeko},
  \citenamefont {Sagaidak}, \citenamefont {Schlattauer}, \citenamefont
  {Shubin}, \citenamefont {Shumeiko}, \citenamefont {Tsyganov}, \citenamefont
  {Voinov}, \citenamefont {Subbotin}, \citenamefont {Sabelnikov}, \citenamefont
  {Abdusamadzoda}, \citenamefont {Bodrov}, \citenamefont {Voronyuk},
  \citenamefont {Bozhikov}, \citenamefont {Aksenov}, \citenamefont {Khalkin},
  \citenamefont {Gan}, \citenamefont {Zhang}, \citenamefont {Huang},
  \citenamefont {Yang}, \citenamefont {Wang}, \citenamefont {Zhang},\ and\
  \citenamefont {Huang}}]{RN595}%
  \BibitemOpen
  \bibfield  {author} {\bibinfo {author} {\bibfnamefont {Y.~T.}\ \bibnamefont
  {Oganessian}}, \bibinfo {author} {\bibfnamefont {V.~K.}\ \bibnamefont
  {Utyonkov}}, \bibinfo {author} {\bibfnamefont {D.~I.}\ \bibnamefont
  {Solovyev}}, \bibinfo {author} {\bibfnamefont {F.~S.}\ \bibnamefont
  {Abdullin}}, \bibinfo {author} {\bibfnamefont {S.~N.}\ \bibnamefont
  {Dmitriev}}, \bibinfo {author} {\bibfnamefont {D.}~\bibnamefont
  {Ibadullayev}}, \bibinfo {author} {\bibfnamefont {M.~G.}\ \bibnamefont
  {Itkis}}, \bibinfo {author} {\bibfnamefont {N.~D.}\ \bibnamefont
  {Kovrizhnykh}}, \bibinfo {author} {\bibfnamefont {D.~A.}\ \bibnamefont
  {Kuznetsov}}, \bibinfo {author} {\bibfnamefont {O.~V.}\ \bibnamefont
  {Petrushkin}}, \bibinfo {author} {\bibfnamefont {A.~V.}\ \bibnamefont
  {Podshibiakin}}, \bibinfo {author} {\bibfnamefont {A.~N.}\ \bibnamefont
  {Polyakov}}, \bibinfo {author} {\bibfnamefont {A.~G.}\ \bibnamefont
  {Popeko}}, \bibinfo {author} {\bibfnamefont {R.~N.}\ \bibnamefont
  {Sagaidak}}, \bibinfo {author} {\bibfnamefont {L.}~\bibnamefont
  {Schlattauer}}, \bibinfo {author} {\bibfnamefont {V.~D.}\ \bibnamefont
  {Shubin}}, \bibinfo {author} {\bibfnamefont {M.~V.}\ \bibnamefont
  {Shumeiko}}, \bibinfo {author} {\bibfnamefont {Y.~S.}\ \bibnamefont
  {Tsyganov}}, \bibinfo {author} {\bibfnamefont {A.~A.}\ \bibnamefont
  {Voinov}}, \bibinfo {author} {\bibfnamefont {V.~G.}\ \bibnamefont
  {Subbotin}}, \bibinfo {author} {\bibfnamefont {A.~V.}\ \bibnamefont
  {Sabelnikov}}, \bibinfo {author} {\bibfnamefont {D.}~\bibnamefont
  {Abdusamadzoda}}, \bibinfo {author} {\bibfnamefont {A.~Y.}\ \bibnamefont
  {Bodrov}}, \bibinfo {author} {\bibfnamefont {M.~G.}\ \bibnamefont
  {Voronyuk}}, \bibinfo {author} {\bibfnamefont {G.~A.}\ \bibnamefont
  {Bozhikov}}, \bibinfo {author} {\bibfnamefont {N.~V.}\ \bibnamefont
  {Aksenov}}, \bibinfo {author} {\bibfnamefont {A.~V.}\ \bibnamefont
  {Khalkin}}, \bibinfo {author} {\bibfnamefont {Z.~G.}\ \bibnamefont {Gan}},
  \bibinfo {author} {\bibfnamefont {Z.~Y.}\ \bibnamefont {Zhang}}, \bibinfo
  {author} {\bibfnamefont {M.~H.}\ \bibnamefont {Huang}}, \bibinfo {author}
  {\bibfnamefont {H.~B.}\ \bibnamefont {Yang}}, \bibinfo {author}
  {\bibfnamefont {J.~G.}\ \bibnamefont {Wang}}, \bibinfo {author}
  {\bibfnamefont {M.~M.}\ \bibnamefont {Zhang}},\ and\ \bibinfo {author}
  {\bibfnamefont {X.~Y.}\ \bibnamefont {Huang}},\ }\href
  {https://doi.org/10.1103/j5r8-9dhx} {\bibfield  {journal} {\bibinfo
  {journal} {Physical Review C}\ }\textbf {\bibinfo {volume} {113}},\ \bibinfo
  {pages} {014614} (\bibinfo {year} {2026})},\ \bibinfo {note}
  {pRC}\BibitemShut {NoStop}%
\bibitem [{\citenamefont {Wong}(1973)}]{RN494}%
  \BibitemOpen
  \bibfield  {author} {\bibinfo {author} {\bibfnamefont {C.~Y.}\ \bibnamefont
  {Wong}},\ }\href {https://doi.org/10.1103/PhysRevLett.31.766} {\bibfield
  {journal} {\bibinfo  {journal} {Physical Review Letters}\ }\textbf {\bibinfo
  {volume} {31}},\ \bibinfo {pages} {766–769} (\bibinfo {year} {1973})},\
  \bibinfo {note} {pRL}\BibitemShut {NoStop}%
\bibitem [{\citenamefont {Lü}\ \emph {et~al.}(2016)\citenamefont {Lü},
  \citenamefont {Marchix}, \citenamefont {Abe},\ and\ \citenamefont
  {Boilley}}]{RN602}%
  \BibitemOpen
  \bibfield  {author} {\bibinfo {author} {\bibfnamefont {H.}~\bibnamefont
  {Lü}}, \bibinfo {author} {\bibfnamefont {A.}~\bibnamefont {Marchix}},
  \bibinfo {author} {\bibfnamefont {Y.}~\bibnamefont {Abe}},\ and\ \bibinfo
  {author} {\bibfnamefont {D.}~\bibnamefont {Boilley}},\ }\href
  {https://doi.org/https://doi.org/10.1016/j.cpc.2015.12.003} {\bibfield
  {journal} {\bibinfo  {journal} {Computer Physics Communications}\ }\textbf
  {\bibinfo {volume} {200}},\ \bibinfo {pages} {381–399} (\bibinfo {year}
  {2016})}\BibitemShut {NoStop}%
\bibitem [{\citenamefont {Zubov}\ \emph {et~al.}(2002)\citenamefont {Zubov},
  \citenamefont {Adamian}, \citenamefont {Antonenko}, \citenamefont {Ivanova},\
  and\ \citenamefont {Scheid}}]{RN465}%
  \BibitemOpen
  \bibfield  {author} {\bibinfo {author} {\bibfnamefont {A.~S.}\ \bibnamefont
  {Zubov}}, \bibinfo {author} {\bibfnamefont {G.~G.}\ \bibnamefont {Adamian}},
  \bibinfo {author} {\bibfnamefont {N.~V.}\ \bibnamefont {Antonenko}}, \bibinfo
  {author} {\bibfnamefont {S.~P.}\ \bibnamefont {Ivanova}},\ and\ \bibinfo
  {author} {\bibfnamefont {W.}~\bibnamefont {Scheid}},\ }\href
  {https://doi.org/10.1103/PhysRevC.65.024308} {\bibfield  {journal} {\bibinfo
  {journal} {Physical Review C}\ }\textbf {\bibinfo {volume} {65}},\ \bibinfo
  {pages} {024308} (\bibinfo {year} {2002})},\ \bibinfo {note}
  {pRC}\BibitemShut {NoStop}%
\bibitem [{\citenamefont {Itkis}\ \emph {et~al.}(2006)\citenamefont {Itkis},
  \citenamefont {Beghini}, \citenamefont {Behera}, \citenamefont {Bogachev},
  \citenamefont {Bouchat}, \citenamefont {Corradi}, \citenamefont {Dorvaux},
  \citenamefont {Fioretto}, \citenamefont {Hanappe}, \citenamefont {Itkis},
  \citenamefont {Jandel}, \citenamefont {Kliman}, \citenamefont {Knyazheva},
  \citenamefont {Kondratiev}, \citenamefont {Kozulin}, \citenamefont {Krupa},
  \citenamefont {Latina}, \citenamefont {Materna}, \citenamefont {Montagnoli},
  \citenamefont {Oganessian}, \citenamefont {Pokrovsky}, \citenamefont
  {Prokhorova}, \citenamefont {Rowley}, \citenamefont {Rusanov}, \citenamefont
  {Sagaidak}, \citenamefont {Scarlassara}, \citenamefont {Schmitt},
  \citenamefont {Stefanini}, \citenamefont {Stuttge}, \citenamefont {Szilner},\
  and\ \citenamefont {Trotta}}]{RN588}%
  \BibitemOpen
  \bibfield  {author} {\bibinfo {author} {\bibfnamefont {M.~G.}\ \bibnamefont
  {Itkis}}, \bibinfo {author} {\bibfnamefont {S.}~\bibnamefont {Beghini}},
  \bibinfo {author} {\bibfnamefont {B.~R.}\ \bibnamefont {Behera}}, \bibinfo
  {author} {\bibfnamefont {A.~A.}\ \bibnamefont {Bogachev}}, \bibinfo {author}
  {\bibfnamefont {V.}~\bibnamefont {Bouchat}}, \bibinfo {author} {\bibfnamefont
  {L.}~\bibnamefont {Corradi}}, \bibinfo {author} {\bibfnamefont
  {O.}~\bibnamefont {Dorvaux}}, \bibinfo {author} {\bibfnamefont
  {E.}~\bibnamefont {Fioretto}}, \bibinfo {author} {\bibfnamefont
  {F.}~\bibnamefont {Hanappe}}, \bibinfo {author} {\bibfnamefont {I.~M.}\
  \bibnamefont {Itkis}}, \bibinfo {author} {\bibfnamefont {M.}~\bibnamefont
  {Jandel}}, \bibinfo {author} {\bibfnamefont {J.}~\bibnamefont {Kliman}},
  \bibinfo {author} {\bibfnamefont {G.~N.}\ \bibnamefont {Knyazheva}}, \bibinfo
  {author} {\bibfnamefont {N.~A.}\ \bibnamefont {Kondratiev}}, \bibinfo
  {author} {\bibfnamefont {E.~M.}\ \bibnamefont {Kozulin}}, \bibinfo {author}
  {\bibfnamefont {L.}~\bibnamefont {Krupa}}, \bibinfo {author} {\bibfnamefont
  {A.}~\bibnamefont {Latina}}, \bibinfo {author} {\bibfnamefont
  {T.}~\bibnamefont {Materna}}, \bibinfo {author} {\bibfnamefont
  {G.}~\bibnamefont {Montagnoli}}, \bibinfo {author} {\bibfnamefont {Y.~T.}\
  \bibnamefont {Oganessian}}, \bibinfo {author} {\bibfnamefont {I.~V.}\
  \bibnamefont {Pokrovsky}}, \bibinfo {author} {\bibfnamefont {E.~V.}\
  \bibnamefont {Prokhorova}}, \bibinfo {author} {\bibfnamefont
  {N.}~\bibnamefont {Rowley}}, \bibinfo {author} {\bibfnamefont {A.~Y.}\
  \bibnamefont {Rusanov}}, \bibinfo {author} {\bibfnamefont {R.~N.}\
  \bibnamefont {Sagaidak}}, \bibinfo {author} {\bibfnamefont {F.}~\bibnamefont
  {Scarlassara}}, \bibinfo {author} {\bibfnamefont {C.}~\bibnamefont
  {Schmitt}}, \bibinfo {author} {\bibfnamefont {A.~M.}\ \bibnamefont
  {Stefanini}}, \bibinfo {author} {\bibfnamefont {L.}~\bibnamefont {Stuttge}},
  \bibinfo {author} {\bibfnamefont {S.}~\bibnamefont {Szilner}},\ and\ \bibinfo
  {author} {\bibfnamefont {M.}~\bibnamefont {Trotta}},\ }\href
  {https://doi.org/10.1063/1.2338383} {\bibfield  {journal} {\bibinfo
  {journal} {AIP Conference Proceedings}\ }\textbf {\bibinfo {volume} {853}},\
  \bibinfo {pages} {231–238} (\bibinfo {year} {2006})}\BibitemShut {NoStop}%
\bibitem [{\citenamefont {Naik}\ \emph {et~al.}(2007)\citenamefont {Naik},
  \citenamefont {Loveland}, \citenamefont {Sprunger}, \citenamefont
  {Vinodkumar}, \citenamefont {Peterson}, \citenamefont {Jiang}, \citenamefont
  {Zhu}, \citenamefont {Tang}, \citenamefont {Moore},\ and\ \citenamefont
  {Chowdhury}}]{RN585}%
  \BibitemOpen
  \bibfield  {author} {\bibinfo {author} {\bibfnamefont {R.~S.}\ \bibnamefont
  {Naik}}, \bibinfo {author} {\bibfnamefont {W.}~\bibnamefont {Loveland}},
  \bibinfo {author} {\bibfnamefont {P.~H.}\ \bibnamefont {Sprunger}}, \bibinfo
  {author} {\bibfnamefont {A.~M.}\ \bibnamefont {Vinodkumar}}, \bibinfo
  {author} {\bibfnamefont {D.}~\bibnamefont {Peterson}}, \bibinfo {author}
  {\bibfnamefont {C.~L.}\ \bibnamefont {Jiang}}, \bibinfo {author}
  {\bibfnamefont {S.}~\bibnamefont {Zhu}}, \bibinfo {author} {\bibfnamefont
  {X.}~\bibnamefont {Tang}}, \bibinfo {author} {\bibfnamefont {E.~F.}\
  \bibnamefont {Moore}},\ and\ \bibinfo {author} {\bibfnamefont
  {P.}~\bibnamefont {Chowdhury}},\ }\href
  {https://doi.org/10.1103/PhysRevC.76.054604} {\bibfield  {journal} {\bibinfo
  {journal} {Physical Review C}\ }\textbf {\bibinfo {volume} {76}},\ \bibinfo
  {pages} {054604} (\bibinfo {year} {2007})},\ \bibinfo {note}
  {pRC}\BibitemShut {NoStop}%
\bibitem [{\citenamefont {Nishio}\ \emph {et~al.}(2012)\citenamefont {Nishio},
  \citenamefont {Mitsuoka}, \citenamefont {Nishinaka}, \citenamefont {Makii},
  \citenamefont {Wakabayashi}, \citenamefont {Ikezoe}, \citenamefont {Hirose},
  \citenamefont {Ohtsuki}, \citenamefont {Aritomo},\ and\ \citenamefont
  {Hofmann}}]{RN560}%
  \BibitemOpen
  \bibfield  {author} {\bibinfo {author} {\bibfnamefont {K.}~\bibnamefont
  {Nishio}}, \bibinfo {author} {\bibfnamefont {S.}~\bibnamefont {Mitsuoka}},
  \bibinfo {author} {\bibfnamefont {I.}~\bibnamefont {Nishinaka}}, \bibinfo
  {author} {\bibfnamefont {H.}~\bibnamefont {Makii}}, \bibinfo {author}
  {\bibfnamefont {Y.}~\bibnamefont {Wakabayashi}}, \bibinfo {author}
  {\bibfnamefont {H.}~\bibnamefont {Ikezoe}}, \bibinfo {author} {\bibfnamefont
  {K.}~\bibnamefont {Hirose}}, \bibinfo {author} {\bibfnamefont
  {T.}~\bibnamefont {Ohtsuki}}, \bibinfo {author} {\bibfnamefont
  {Y.}~\bibnamefont {Aritomo}},\ and\ \bibinfo {author} {\bibfnamefont
  {S.}~\bibnamefont {Hofmann}},\ }\href
  {https://doi.org/10.1103/PhysRevC.86.034608} {\bibfield  {journal} {\bibinfo
  {journal} {Physical Review C}\ }\textbf {\bibinfo {volume} {86}},\ \bibinfo
  {pages} {034608} (\bibinfo {year} {2012})},\ \bibinfo {note}
  {pRC}\BibitemShut {NoStop}%
\bibitem [{\citenamefont {Siwek-WilczyŃSka}\ \emph {et~al.}(2007)\citenamefont
  {Siwek-WilczyŃSka}, \citenamefont {Skwira-Chalot},\ and\ \citenamefont
  {WilczyŃSki}}]{RN583}%
  \BibitemOpen
  \bibfield  {author} {\bibinfo {author} {\bibfnamefont {K.}~\bibnamefont
  {Siwek-WilczyŃSka}}, \bibinfo {author} {\bibfnamefont {I.}~\bibnamefont
  {Skwira-Chalot}},\ and\ \bibinfo {author} {\bibfnamefont {J.}~\bibnamefont
  {WilczyŃSki}},\ }\href {https://doi.org/10.1142/S0218301307005910}
  {\bibfield  {journal} {\bibinfo  {journal} {International Journal of Modern
  Physics E}\ }\textbf {\bibinfo {volume} {16}},\ \bibinfo {pages} {483–490}
  (\bibinfo {year} {2007})}\BibitemShut {NoStop}%
\bibitem [{\citenamefont {Świątecki}\ \emph {et~al.}(2005)\citenamefont
  {Świątecki}, \citenamefont {Siwek-Wilczyńska},\ and\ \citenamefont
  {Wilczyński}}]{RN606}%
  \BibitemOpen
  \bibfield  {author} {\bibinfo {author} {\bibfnamefont {W.~J.}\ \bibnamefont
  {Świątecki}}, \bibinfo {author} {\bibfnamefont {K.}~\bibnamefont
  {Siwek-Wilczyńska}},\ and\ \bibinfo {author} {\bibfnamefont
  {J.}~\bibnamefont {Wilczyński}},\ }\href
  {https://doi.org/10.1103/PhysRevC.71.014602} {\bibfield  {journal} {\bibinfo
  {journal} {Physical Review C}\ }\textbf {\bibinfo {volume} {71}},\ \bibinfo
  {pages} {014602} (\bibinfo {year} {2005})},\ \bibinfo {note}
  {pRC}\BibitemShut {NoStop}%
\bibitem [{\citenamefont {Feng}\ \emph {et~al.}(2007)\citenamefont {Feng},
  \citenamefont {Jin}, \citenamefont {Li},\ and\ \citenamefont
  {Scheid}}]{RN607}%
  \BibitemOpen
  \bibfield  {author} {\bibinfo {author} {\bibfnamefont {Z.-Q.}\ \bibnamefont
  {Feng}}, \bibinfo {author} {\bibfnamefont {G.-M.}\ \bibnamefont {Jin}},
  \bibinfo {author} {\bibfnamefont {J.-Q.}\ \bibnamefont {Li}},\ and\ \bibinfo
  {author} {\bibfnamefont {W.}~\bibnamefont {Scheid}},\ }\href
  {https://doi.org/10.1103/PhysRevC.76.044606} {\bibfield  {journal} {\bibinfo
  {journal} {Physical Review C}\ }\textbf {\bibinfo {volume} {76}},\ \bibinfo
  {pages} {044606} (\bibinfo {year} {2007})},\ \bibinfo {note}
  {pRC}\BibitemShut {NoStop}%
\bibitem [{\citenamefont {Loveland}(2015)}]{RN274}%
  \BibitemOpen
  \bibfield  {author} {\bibinfo {author} {\bibfnamefont {W.}~\bibnamefont
  {Loveland}},\ }\href {https://doi.org/10.1140/epja/i2015-15120-2} {\bibfield
  {journal} {\bibinfo  {journal} {The European Physical Journal A}\ }\textbf
  {\bibinfo {volume} {51}},\ \bibinfo {pages} {120} (\bibinfo {year}
  {2015})}\BibitemShut {NoStop}%
\bibitem [{\citenamefont {Blocki}\ and\ \citenamefont
  {Świątecki}(1981)}]{RN499}%
  \BibitemOpen
  \bibfield  {author} {\bibinfo {author} {\bibfnamefont {J.}~\bibnamefont
  {Blocki}}\ and\ \bibinfo {author} {\bibfnamefont {W.~J.}\ \bibnamefont
  {Świątecki}},\ }\href
  {https://doi.org/https://doi.org/10.1016/0003-4916(81)90268-2} {\bibfield
  {journal} {\bibinfo  {journal} {Annals of Physics}\ }\textbf {\bibinfo
  {volume} {132}},\ \bibinfo {pages} {53–65} (\bibinfo {year}
  {1981})}\BibitemShut {NoStop}%
\bibitem [{\citenamefont {Rumin}\ \emph {et~al.}(2001)\citenamefont {Rumin},
  \citenamefont {Hagino},\ and\ \citenamefont {Takigawa}}]{RN609}%
  \BibitemOpen
  \bibfield  {author} {\bibinfo {author} {\bibfnamefont {T.}~\bibnamefont
  {Rumin}}, \bibinfo {author} {\bibfnamefont {K.}~\bibnamefont {Hagino}},\ and\
  \bibinfo {author} {\bibfnamefont {N.}~\bibnamefont {Takigawa}},\ }\href
  {https://doi.org/10.1103/PhysRevC.63.044603} {\bibfield  {journal} {\bibinfo
  {journal} {Physical Review C}\ }\textbf {\bibinfo {volume} {63}},\ \bibinfo
  {pages} {044603} (\bibinfo {year} {2001})},\ \bibinfo {note}
  {pRC}\BibitemShut {NoStop}%
\bibitem [{\citenamefont {Umar}\ and\ \citenamefont {Oberacker}(2006)}]{RN610}%
  \BibitemOpen
  \bibfield  {author} {\bibinfo {author} {\bibfnamefont {A.~S.}\ \bibnamefont
  {Umar}}\ and\ \bibinfo {author} {\bibfnamefont {V.~E.}\ \bibnamefont
  {Oberacker}},\ }\href {https://doi.org/10.1103/PhysRevC.74.024606} {\bibfield
   {journal} {\bibinfo  {journal} {Physical Review C}\ }\textbf {\bibinfo
  {volume} {74}},\ \bibinfo {pages} {024606} (\bibinfo {year} {2006})},\
  \bibinfo {note} {pRC}\BibitemShut {NoStop}%
\bibitem [{\citenamefont {Möller}\ \emph {et~al.}(2009)\citenamefont
  {Möller}, \citenamefont {Sierk}, \citenamefont {Ichikawa}, \citenamefont
  {Iwamoto}, \citenamefont {Bengtsson}, \citenamefont {Uhrenholt},\ and\
  \citenamefont {Åberg}}]{RN586}%
  \BibitemOpen
  \bibfield  {author} {\bibinfo {author} {\bibfnamefont {P.}~\bibnamefont
  {Möller}}, \bibinfo {author} {\bibfnamefont {A.~J.}\ \bibnamefont {Sierk}},
  \bibinfo {author} {\bibfnamefont {T.}~\bibnamefont {Ichikawa}}, \bibinfo
  {author} {\bibfnamefont {A.}~\bibnamefont {Iwamoto}}, \bibinfo {author}
  {\bibfnamefont {R.}~\bibnamefont {Bengtsson}}, \bibinfo {author}
  {\bibfnamefont {H.}~\bibnamefont {Uhrenholt}},\ and\ \bibinfo {author}
  {\bibfnamefont {S.}~\bibnamefont {Åberg}},\ }\href
  {https://doi.org/10.1103/PhysRevC.79.064304} {\bibfield  {journal} {\bibinfo
  {journal} {Physical Review C}\ }\textbf {\bibinfo {volume} {79}},\ \bibinfo
  {pages} {064304} (\bibinfo {year} {2009})},\ \bibinfo {note}
  {pRC}\BibitemShut {NoStop}%
\bibitem [{\citenamefont {Möller}\ \emph {et~al.}(2016)\citenamefont
  {Möller}, \citenamefont {Sierk}, \citenamefont {Ichikawa},\ and\
  \citenamefont {Sagawa}}]{RN500}%
  \BibitemOpen
  \bibfield  {author} {\bibinfo {author} {\bibfnamefont {P.}~\bibnamefont
  {Möller}}, \bibinfo {author} {\bibfnamefont {A.~J.}\ \bibnamefont {Sierk}},
  \bibinfo {author} {\bibfnamefont {T.}~\bibnamefont {Ichikawa}},\ and\
  \bibinfo {author} {\bibfnamefont {H.}~\bibnamefont {Sagawa}},\ }\href
  {https://doi.org/https://doi.org/10.1016/j.adt.2015.10.002} {\bibfield
  {journal} {\bibinfo  {journal} {Atomic Data and Nuclear Data Tables}\
  }\textbf {\bibinfo {volume} {109-110}},\ \bibinfo {pages} {1–204} (\bibinfo
  {year} {2016})}\BibitemShut {NoStop}%
\bibitem [{\citenamefont {Jackson}(1956)}]{RN503}%
  \BibitemOpen
  \bibfield  {author} {\bibinfo {author} {\bibfnamefont {J.~D.}\ \bibnamefont
  {Jackson}},\ }\href {https://doi.org/10.1139/p56-087} {\bibfield  {journal}
  {\bibinfo  {journal} {Canadian Journal of Physics}\ }\textbf {\bibinfo
  {volume} {34}},\ \bibinfo {pages} {767–779} (\bibinfo {year}
  {1956})}\BibitemShut {NoStop}%
\bibitem [{\citenamefont {Boilley}\ \emph {et~al.}(2011)\citenamefont
  {Boilley}, \citenamefont {Lü}, \citenamefont {Shen}, \citenamefont {Abe},\
  and\ \citenamefont {Giraud}}]{RN611}%
  \BibitemOpen
  \bibfield  {author} {\bibinfo {author} {\bibfnamefont {D.}~\bibnamefont
  {Boilley}}, \bibinfo {author} {\bibfnamefont {H.}~\bibnamefont {Lü}},
  \bibinfo {author} {\bibfnamefont {C.}~\bibnamefont {Shen}}, \bibinfo {author}
  {\bibfnamefont {Y.}~\bibnamefont {Abe}},\ and\ \bibinfo {author}
  {\bibfnamefont {B.~G.}\ \bibnamefont {Giraud}},\ }\href
  {https://doi.org/10.1103/PhysRevC.84.054608} {\bibfield  {journal} {\bibinfo
  {journal} {Physical Review C}\ }\textbf {\bibinfo {volume} {84}},\ \bibinfo
  {pages} {054608} (\bibinfo {year} {2011})},\ \bibinfo {note}
  {pRC}\BibitemShut {NoStop}%
\bibitem [{\citenamefont {Oberacker}\ \emph {et~al.}(2014)\citenamefont
  {Oberacker}, \citenamefont {Umar},\ and\ \citenamefont {Simenel}}]{RN612}%
  \BibitemOpen
  \bibfield  {author} {\bibinfo {author} {\bibfnamefont {V.~E.}\ \bibnamefont
  {Oberacker}}, \bibinfo {author} {\bibfnamefont {A.~S.}\ \bibnamefont
  {Umar}},\ and\ \bibinfo {author} {\bibfnamefont {C.}~\bibnamefont
  {Simenel}},\ }\href {https://doi.org/10.1103/PhysRevC.90.054605} {\bibfield
  {journal} {\bibinfo  {journal} {Physical Review C}\ }\textbf {\bibinfo
  {volume} {90}},\ \bibinfo {pages} {054605} (\bibinfo {year} {2014})},\
  \bibinfo {note} {pRC}\BibitemShut {NoStop}%
\bibitem [{\citenamefont {Simenel}\ \emph {et~al.}(2017)\citenamefont
  {Simenel}, \citenamefont {Umar}, \citenamefont {Godbey}, \citenamefont
  {Dasgupta},\ and\ \citenamefont {Hinde}}]{RN613}%
  \BibitemOpen
  \bibfield  {author} {\bibinfo {author} {\bibfnamefont {C.}~\bibnamefont
  {Simenel}}, \bibinfo {author} {\bibfnamefont {A.~S.}\ \bibnamefont {Umar}},
  \bibinfo {author} {\bibfnamefont {K.}~\bibnamefont {Godbey}}, \bibinfo
  {author} {\bibfnamefont {M.}~\bibnamefont {Dasgupta}},\ and\ \bibinfo
  {author} {\bibfnamefont {D.~J.}\ \bibnamefont {Hinde}},\ }\href
  {https://doi.org/10.1103/PhysRevC.95.031601} {\bibfield  {journal} {\bibinfo
  {journal} {Physical Review C}\ }\textbf {\bibinfo {volume} {95}},\ \bibinfo
  {pages} {031601} (\bibinfo {year} {2017})},\ \bibinfo {note}
  {pRC}\BibitemShut {NoStop}%
\bibitem [{\citenamefont {Guo}\ \emph {et~al.}(2017)\citenamefont {Guo},
  \citenamefont {Gao}, \citenamefont {Li},\ and\ \citenamefont
  {Zhang}}]{RN614}%
  \BibitemOpen
  \bibfield  {author} {\bibinfo {author} {\bibfnamefont {S.~Q.}\ \bibnamefont
  {Guo}}, \bibinfo {author} {\bibfnamefont {Y.}~\bibnamefont {Gao}}, \bibinfo
  {author} {\bibfnamefont {J.~Q.}\ \bibnamefont {Li}},\ and\ \bibinfo {author}
  {\bibfnamefont {H.~F.}\ \bibnamefont {Zhang}},\ }\href
  {https://doi.org/10.1103/PhysRevC.96.044622} {\bibfield  {journal} {\bibinfo
  {journal} {Physical Review C}\ }\textbf {\bibinfo {volume} {96}},\ \bibinfo
  {pages} {044622} (\bibinfo {year} {2017})},\ \bibinfo {note}
  {pRC}\BibitemShut {NoStop}%
\bibitem [{\citenamefont {Nasirov}\ \emph
  {et~al.}(2011{\natexlab{b}})\citenamefont {Nasirov}, \citenamefont
  {Giardina}, \citenamefont {Mandaglio}, \citenamefont {Manganaro},\ and\
  \citenamefont {Scheid}}]{RN608}%
  \BibitemOpen
  \bibfield  {author} {\bibinfo {author} {\bibfnamefont {A.}~\bibnamefont
  {Nasirov}}, \bibinfo {author} {\bibfnamefont {G.}~\bibnamefont {Giardina}},
  \bibinfo {author} {\bibfnamefont {G.}~\bibnamefont {Mandaglio}}, \bibinfo
  {author} {\bibfnamefont {M.}~\bibnamefont {Manganaro}},\ and\ \bibinfo
  {author} {\bibfnamefont {W.}~\bibnamefont {Scheid}},\ }\href
  {https://doi.org/10.1088/1742-6596/282/1/012010} {\bibfield  {journal}
  {\bibinfo  {journal} {Journal of Physics: Conference Series}\ }\textbf
  {\bibinfo {volume} {282}},\ \bibinfo {pages} {012010} (\bibinfo {year}
  {2011}{\natexlab{b}})}\BibitemShut {NoStop}%
\bibitem [{\citenamefont {Khuyagbaatar}\ \emph {et~al.}(2020)\citenamefont
  {Khuyagbaatar}, \citenamefont {Yakushev}, \citenamefont {Düllmann},
  \citenamefont {Ackermann}, \citenamefont {Andersson}, \citenamefont {Asai},
  \citenamefont {Block}, \citenamefont {Boll}, \citenamefont {Brand},
  \citenamefont {Cox}, \citenamefont {Dasgupta}, \citenamefont {Derkx},
  \citenamefont {Di~Nitto}, \citenamefont {Eberhardt}, \citenamefont {Even},
  \citenamefont {Evers}, \citenamefont {Fahlander}, \citenamefont {Forsberg},
  \citenamefont {Gates}, \citenamefont {Gharibyan}, \citenamefont {Golubev},
  \citenamefont {Gregorich}, \citenamefont {Hamilton}, \citenamefont
  {Hartmann}, \citenamefont {Herzberg}, \citenamefont {Heßberger},
  \citenamefont {Hinde}, \citenamefont {Hoffmann}, \citenamefont {Hollinger},
  \citenamefont {Hübner}, \citenamefont {Jäger}, \citenamefont {Kindler},
  \citenamefont {Kratz}, \citenamefont {Krier}, \citenamefont {Kurz},
  \citenamefont {Laatiaoui}, \citenamefont {Lahiri}, \citenamefont {Lang},
  \citenamefont {Lommel}, \citenamefont {Maiti}, \citenamefont {Miernik},
  \citenamefont {Minami}, \citenamefont {Mistry}, \citenamefont {Mokry},
  \citenamefont {Nitsche}, \citenamefont {Omtvedt}, \citenamefont {Pang},
  \citenamefont {Papadakis}, \citenamefont {Renisch}, \citenamefont {Roberto},
  \citenamefont {Rudolph}, \citenamefont {Runke}, \citenamefont {Rykaczewski},
  \citenamefont {Sarmiento}, \citenamefont {Schädel}, \citenamefont
  {Schausten}, \citenamefont {Semchenkov}, \citenamefont {Shaughnessy},
  \citenamefont {Steinegger}, \citenamefont {Steiner}, \citenamefont
  {Tereshatov}, \citenamefont {Thörle-Pospiech}, \citenamefont {Tinschert},
  \citenamefont {Torres De~Heidenreich}, \citenamefont {Trautmann},
  \citenamefont {Türler}, \citenamefont {Uusitalo}, \citenamefont {Wegrzecki},
  \citenamefont {Wiehl}, \citenamefont {Van~Cleve},\ and\ \citenamefont
  {Yakusheva}}]{RN396}%
  \BibitemOpen
  \bibfield  {author} {\bibinfo {author} {\bibfnamefont {J.}~\bibnamefont
  {Khuyagbaatar}}, \bibinfo {author} {\bibfnamefont {A.}~\bibnamefont
  {Yakushev}}, \bibinfo {author} {\bibfnamefont {C.~E.}\ \bibnamefont
  {Düllmann}}, \bibinfo {author} {\bibfnamefont {D.}~\bibnamefont
  {Ackermann}}, \bibinfo {author} {\bibfnamefont {L.~L.}\ \bibnamefont
  {Andersson}}, \bibinfo {author} {\bibfnamefont {M.}~\bibnamefont {Asai}},
  \bibinfo {author} {\bibfnamefont {M.}~\bibnamefont {Block}}, \bibinfo
  {author} {\bibfnamefont {R.~A.}\ \bibnamefont {Boll}}, \bibinfo {author}
  {\bibfnamefont {H.}~\bibnamefont {Brand}}, \bibinfo {author} {\bibfnamefont
  {D.~M.}\ \bibnamefont {Cox}}, \bibinfo {author} {\bibfnamefont
  {M.}~\bibnamefont {Dasgupta}}, \bibinfo {author} {\bibfnamefont
  {X.}~\bibnamefont {Derkx}}, \bibinfo {author} {\bibfnamefont
  {A.}~\bibnamefont {Di~Nitto}}, \bibinfo {author} {\bibfnamefont
  {K.}~\bibnamefont {Eberhardt}}, \bibinfo {author} {\bibfnamefont
  {J.}~\bibnamefont {Even}}, \bibinfo {author} {\bibfnamefont {M.}~\bibnamefont
  {Evers}}, \bibinfo {author} {\bibfnamefont {C.}~\bibnamefont {Fahlander}},
  \bibinfo {author} {\bibfnamefont {U.}~\bibnamefont {Forsberg}}, \bibinfo
  {author} {\bibfnamefont {J.~M.}\ \bibnamefont {Gates}}, \bibinfo {author}
  {\bibfnamefont {N.}~\bibnamefont {Gharibyan}}, \bibinfo {author}
  {\bibfnamefont {P.}~\bibnamefont {Golubev}}, \bibinfo {author} {\bibfnamefont
  {K.~E.}\ \bibnamefont {Gregorich}}, \bibinfo {author} {\bibfnamefont {J.~H.}\
  \bibnamefont {Hamilton}}, \bibinfo {author} {\bibfnamefont {W.}~\bibnamefont
  {Hartmann}}, \bibinfo {author} {\bibfnamefont {R.~D.}\ \bibnamefont
  {Herzberg}}, \bibinfo {author} {\bibfnamefont {F.~P.}\ \bibnamefont
  {Heßberger}}, \bibinfo {author} {\bibfnamefont {D.~J.}\ \bibnamefont
  {Hinde}}, \bibinfo {author} {\bibfnamefont {J.}~\bibnamefont {Hoffmann}},
  \bibinfo {author} {\bibfnamefont {R.}~\bibnamefont {Hollinger}}, \bibinfo
  {author} {\bibfnamefont {A.}~\bibnamefont {Hübner}}, \bibinfo {author}
  {\bibfnamefont {E.}~\bibnamefont {Jäger}}, \bibinfo {author} {\bibfnamefont
  {B.}~\bibnamefont {Kindler}}, \bibinfo {author} {\bibfnamefont {J.~V.}\
  \bibnamefont {Kratz}}, \bibinfo {author} {\bibfnamefont {J.}~\bibnamefont
  {Krier}}, \bibinfo {author} {\bibfnamefont {N.}~\bibnamefont {Kurz}},
  \bibinfo {author} {\bibfnamefont {M.}~\bibnamefont {Laatiaoui}}, \bibinfo
  {author} {\bibfnamefont {S.}~\bibnamefont {Lahiri}}, \bibinfo {author}
  {\bibfnamefont {R.}~\bibnamefont {Lang}}, \bibinfo {author} {\bibfnamefont
  {B.}~\bibnamefont {Lommel}}, \bibinfo {author} {\bibfnamefont
  {M.}~\bibnamefont {Maiti}}, \bibinfo {author} {\bibfnamefont
  {K.}~\bibnamefont {Miernik}}, \bibinfo {author} {\bibfnamefont
  {S.}~\bibnamefont {Minami}}, \bibinfo {author} {\bibfnamefont {A.~K.}\
  \bibnamefont {Mistry}}, \bibinfo {author} {\bibfnamefont {C.}~\bibnamefont
  {Mokry}}, \bibinfo {author} {\bibfnamefont {H.}~\bibnamefont {Nitsche}},
  \bibinfo {author} {\bibfnamefont {J.~P.}\ \bibnamefont {Omtvedt}}, \bibinfo
  {author} {\bibfnamefont {G.~K.}\ \bibnamefont {Pang}}, \bibinfo {author}
  {\bibfnamefont {P.}~\bibnamefont {Papadakis}}, \bibinfo {author}
  {\bibfnamefont {D.}~\bibnamefont {Renisch}}, \bibinfo {author} {\bibfnamefont
  {J.~B.}\ \bibnamefont {Roberto}}, \bibinfo {author} {\bibfnamefont
  {D.}~\bibnamefont {Rudolph}}, \bibinfo {author} {\bibfnamefont
  {J.}~\bibnamefont {Runke}}, \bibinfo {author} {\bibfnamefont {K.~P.}\
  \bibnamefont {Rykaczewski}}, \bibinfo {author} {\bibfnamefont {L.~G.}\
  \bibnamefont {Sarmiento}}, \bibinfo {author} {\bibfnamefont {M.}~\bibnamefont
  {Schädel}}, \bibinfo {author} {\bibfnamefont {B.}~\bibnamefont {Schausten}},
  \bibinfo {author} {\bibfnamefont {A.}~\bibnamefont {Semchenkov}}, \bibinfo
  {author} {\bibfnamefont {D.~A.}\ \bibnamefont {Shaughnessy}}, \bibinfo
  {author} {\bibfnamefont {P.}~\bibnamefont {Steinegger}}, \bibinfo {author}
  {\bibfnamefont {J.}~\bibnamefont {Steiner}}, \bibinfo {author} {\bibfnamefont
  {E.~E.}\ \bibnamefont {Tereshatov}}, \bibinfo {author} {\bibfnamefont
  {P.}~\bibnamefont {Thörle-Pospiech}}, \bibinfo {author} {\bibfnamefont
  {K.}~\bibnamefont {Tinschert}}, \bibinfo {author} {\bibfnamefont
  {T.}~\bibnamefont {Torres De~Heidenreich}}, \bibinfo {author} {\bibfnamefont
  {N.}~\bibnamefont {Trautmann}}, \bibinfo {author} {\bibfnamefont
  {A.}~\bibnamefont {Türler}}, \bibinfo {author} {\bibfnamefont
  {J.}~\bibnamefont {Uusitalo}}, \bibinfo {author} {\bibfnamefont
  {M.}~\bibnamefont {Wegrzecki}}, \bibinfo {author} {\bibfnamefont
  {N.}~\bibnamefont {Wiehl}}, \bibinfo {author} {\bibfnamefont {S.~M.}\
  \bibnamefont {Van~Cleve}},\ and\ \bibinfo {author} {\bibfnamefont
  {V.}~\bibnamefont {Yakusheva}},\ }\href
  {https://doi.org/10.1103/PhysRevC.102.064602} {\bibfield  {journal} {\bibinfo
   {journal} {Physical Review C}\ }\textbf {\bibinfo {volume} {102}},\ \bibinfo
  {pages} {064602} (\bibinfo {year} {2020})},\ \bibinfo {note}
  {pRC}\BibitemShut {NoStop}%
\end{thebibliography}%


%

\end{document}